\documentclass[11pt,a4paper]{article}
\usepackage[T1]{fontenc}
\usepackage{lmodern}
\usepackage[width=161mm,height=242mm,headheight=14pt,headsep=5mm,footskip=10mm]{geometry}
\usepackage{amsmath,amssymb,amsthm,booktabs,array,microtype}
\ifdefined\pdfinfoomitdate\pdfinfoomitdate=1\relax\fi

\usepackage{tikz}
\tikzset{every picture/.style={line join=round}}
\usepackage{fancyhdr}
\usepackage{enumitem}
\usepackage[unicode,colorlinks=true,linkcolor=navy,citecolor=navy,urlcolor=navy]{hyperref}
\usepackage{bookmark}
\definecolor{navy}{RGB}{25,62,94}
\definecolor{sea}{RGB}{0,106,110}
\definecolor{ochre}{RGB}{158,79,14}
\hypersetup{pdftitle={Schmidt rank and the attainment of maximal Bell violations},pdfauthor={Yang-Guang Yang and Chen Qian},
 pdfsubject={Quantum information theory and Bell inequalities},pdfkeywords={quantum nonlocality, Bell inequalities, self-testing, Hilbert space dimension}}
\setlist{itemsep=.25em,topsep=.4em}
\allowdisplaybreaks[2]
\newtheorem{theorem}{Theorem}[section]
\newtheorem{lemma}[theorem]{Lemma}
\newtheorem{proposition}[theorem]{Proposition}
\newtheorem{corollary}[theorem]{Corollary}
\numberwithin{equation}{section}
\newcommand{\C}{\mathbb C}
\newcommand{\R}{\mathbb R}

\newcommand{\ac}[2]{\{#1,#2\}}
\newcommand{\tr}{\operatorname{Tr}}

\newcommand{\eps}{\varepsilon}
\newcommand{\dist}{\operatorname{dist}}

\newcommand{\arx}[1]{\href{https://arxiv.org/abs/#1}{arXiv:#1}}
\newcommand{\qf}{Q_{\mathrm{fin}}}
\newcommand{\qs}{Q_{\mathrm{sp}}}
\newcommand{\qc}{Q_{\mathrm{com}}}
\title{\LARGE\bfseries Schmidt rank and the attainment\\[2pt]of maximal Bell violations}
\author{\href{https://orcid.org/0000-0001-9236-7544}{\color{black}Yang-Guang Yang}%
\thanks{\textit{Email}\enspace\href{mailto:yangyangguang1991@gmail.com}{\texttt{yangyangguang1991@gmail.com}}}%
\qquad Chen Qian\textsuperscript{1,}\thanks{\textit{Email}\enspace\href{mailto:qianchen@baqis.ac.cn}{\texttt{qianchen@baqis.ac.cn}}}\\[.32em]
{\small\textsuperscript{1}Beijing Academy of Quantum Information Sciences, Beijing 100193, China}}
\date{}

\ifdefined\pdfglyphtounicode
  \begingroup
  \def\mapdelim#1#2{%
    \pdfglyphtounicode{#1big}{#2}\pdfglyphtounicode{#1Big}{#2}%
    \pdfglyphtounicode{#1bigg}{#2}\pdfglyphtounicode{#1Bigg}{#2}}
  \mapdelim{parenleft}{0028}\mapdelim{parenright}{0029}
  \mapdelim{bracketleft}{005B}\mapdelim{bracketright}{005D}
  \mapdelim{braceleft}{007B}\mapdelim{braceright}{007D}
  \mapdelim{floorleft}{230A}\mapdelim{floorright}{230B}
  \mapdelim{radical}{221A}\pdfglyphtounicode{vextendsingle}{007C}
  \pdfglyphtounicode{parenlefttp}{239B}\pdfglyphtounicode{parenrighttp}{239E}
  \pdfglyphtounicode{parenleftex}{239C}\pdfglyphtounicode{parenrightex}{239F}
  \pdfglyphtounicode{parenleftbt}{239D}\pdfglyphtounicode{parenrightbt}{23A0}
  \pdfglyphtounicode{bracketlefttp}{23A1}\pdfglyphtounicode{bracketrighttp}{23A4}
  \pdfglyphtounicode{bracketleftex}{23A2}\pdfglyphtounicode{bracketrightex}{23A5}
  \pdfglyphtounicode{bracketleftbt}{23A3}\pdfglyphtounicode{bracketrightbt}{23A6}
  \pdfglyphtounicode{bracelefttp}{23A7}\pdfglyphtounicode{bracerighttp}{23AB}
  \pdfglyphtounicode{braceleftmid}{23A8}\pdfglyphtounicode{bracerightmid}{23AC}
  \pdfglyphtounicode{braceleftbt}{23A9}\pdfglyphtounicode{bracerightbt}{23AD}
  \pdfglyphtounicode{braceex}{23AA}
  \pdfglyphtounicode{summationtext}{2211}\pdfglyphtounicode{summationdisplay}{2211}
  \pdfglyphtounicode{producttext}{220F}\pdfglyphtounicode{productdisplay}{220F}
  \pdfglyphtounicode{circleplustext}{2295}\pdfglyphtounicode{circleplusdisplay}{2295}
  \pdfglyphtounicode{hatwide}{0302}\pdfglyphtounicode{hatwidest}{0302}
  \pdfglyphtounicode{tildewider}{0303}
  \endgroup
\fi

\begin{document}
\maketitle
\thispagestyle{plain}

\begin{abstract}
We construct two binary-output Bell inequalities with integer
coefficients, local maximum zero and quantum supremum one. In both cases,
finite-dimensional strategies approach the supremum and commuting-operator
strategies attain it. The $3\times4$ inequality combines two tests that
share one of Alice's measurements. Each test alone admits a two-qubit
maximizer. Their weighted sum attains its maximum in the spatial
tensor-product model, but only in infinite dimension. Up to local
isometries, every pure spatial maximizer contains a fixed state of
infinite Schmidt rank as a tensor factor. For the $11\times12$ inequality,
no normal spatial state attains the supremum. Over pure strategies of
Schmidt rank at most $D$, the least deficits from one are
$\Theta((4/5)^{D/2})$ and $\Theta(D^{-4})$, respectively, as $D\to\infty$.

For every integer $r\ge3$, we construct binary-output facets that
self-test $r$ maximally entangled qubit pairs with $O(r^2)$ settings per
party. A second family of facets has two-qubit maximizers and maximizing
faces that project onto synchronous binary correlation sets. For the grid
inequalities of Zambrini Cruzeiro and Gisin with $n+1$ outcomes for Alice,
we determine the quantum maximum for $n\ge2$. We then require the behavior
to be local after deletion of any one of Bob's settings. Under this
constraint, we compute the common quantum and nonsignalling maximum for
$n\ge3$. At $n=2$, the constrained commuting-operator maximum is strictly
below the constrained nonsignalling maximum.
\end{abstract}

\begingroup
\makeatletter
\renewcommand*\l@section[2]{\vskip .27em\@dottedtocline{1}{0em}{1.75em}{#1}{#2}}
\makeatother
\tableofcontents
\endgroup
\clearpage
\section{Introduction}\label{sec:intro}

How much entanglement is needed to attain the supremum of a Bell
functional? A bound on the score alone leaves two questions open.
There may be no state that attains the bound in the tensor-product
model. Even when such a state exists, the loss incurred by restricting
its Schmidt rank depends on how the measurements act on its Schmidt
subspaces. We study both questions for explicit Bell inequalities.

The original Bell test and its CHSH and Clauser--Horne formulations
separate local from quantum predictions \cite{Bell,CHSH,CH}.
For CHSH, the quantum bound of Cirel'son \cite{cirelson} is attained
with two qubits. More generally, when a binary test contains only
correlators, the vector representation and a Clifford construction
give a finite-dimensional optimizer \cite{cirelson,Slofstra,PVClifford}.
Marginal terms change the problem. The three-setting facet now
called $I_{3322}$ goes back to Froissart \cite{froissart}.
For subsequent classifications and the notation used here, see
\cite{pitowsky,sliwa,CG}. P\'al and V\'ertesi \cite{pv3322} found
violations that increase with the dimension of their strategies.
Recent analyses of this inequality distinguish the limit of finite
strategies from a strategy attaining that limit on a Hilbert tensor
product \cite{pauwels,i1,i2}.

A second line of work concerns the sets of correlations themselves.
Slofstra \cite{SlofstraNC} proved nonclosure using linear-system games.
Coladangelo and Stark \cite{cs} constructed a correlation realizable
in infinite but not finite dimension. Beigi \cite{beigi} obtained
separations with binary answers. Projection sums give a different
obstruction. Dykema, Paulsen and Prakash \cite{DPP} proved nonclosure
for five binary measurements per party, and Musat and R{\o}rdam
\cite{MR} identified a family of tracial moments governed by rationality
of a scalar. Specifying a correlation fixes every probability. To
deduce a rank obstruction from a single score one must control
\emph{all} strategies approaching its supporting hyperplane.

\subsection{Two mechanisms for a rank constraint}

For a score $F$ with finite-dimensional supremum $q$, write
$\Delta_D(F)$ for $q$ minus the best score on a pure state of
Schmidt rank at most $D$. The dependence on the Bell test can be
seen in two integer probability tables. Both have local maximum zero.
The finite-dimensional, normal spatial and commuting suprema are one
in each case. Yet their deficits satisfy
\[
 \Delta_D(J)=\Theta\big((4/5)^{D/2}\big),\qquad
 \Delta_D(J^{\rm pair}_5)=\Theta(D^{-4}).
\]
Here $J$ is the $3\times4$ table of Theorem~\ref{main} and
$J^{\rm pair}_5$ is the $11\times12$ table of Theorem~\ref{t:int}.
In the first case a normal spatial maximizer exists. In the second
case none exists.

\paragraph{Successive pairings.}
Suppose two Bell tests share one of Alice's measurements. A qubit pair
suffices to maximize either test in isolation. Can one pair maximize
both? In Section~\ref{sec:phase} the common measurement divides the
Schmidt amplitudes into two lists. Each test requires a pairing
between the lists with a prescribed ratio. One test also allows
unpaired vectors in one sector. Alternating the pairings forces a
geometric tail.

Shifted pairings occur in \cite{cs,beigi}. Nielsen
\cite[Lemma~23 and Theorem~25]{nielsen} extracted an infinite geometric
state from an exact multiset decomposition in the Coladangelo--Stark
construction. In our problem a single binary score controls the
error in the two pairing relations. Lemma~\ref{lists} gives an
$O(\sqrt{\delta})$ estimate in the Euclidean norm of the Schmidt
amplitudes at deficit $\delta$. The resulting contraction determines
both the geometric factor and an additional two-qubit factor at
equality. It also gives a lower bound that matches the order of
the finite truncation error. Varying a single marginal coefficient
moves the optimum between deterministic, two-qubit and infinite-rank
strategies (Theorem~\ref{phase}).

\paragraph{Integer traces.}
If matching projections on the two sides act identically on a pure
state, each commutes with the corresponding reduced density operator.
Every positive eigenvalue of a density operator has finite multiplicity.
A sum of projections equal to $tI$ on an eigenspace of dimension $k$
therefore forces $kt$ to be an integer. This is the obstruction behind
the arithmetic examples \cite{DPP,MR,KRS,KRS2003,Samoilenko2004}.

At nonzero deficit the projections need not preserve these subspaces.
Lemma~\ref{lem:trace} retains the distance from $kt$ to the nearest
integer while controlling the failure of invariance. It applies to
arbitrary strategies. For the five-input score it relates the least
deficit to the best approximation of $t$ by rationals of denominator
at most $D$. The second construction uses only $t^2$ in its coefficients,
so $t=\sqrt5$ yields an integer table. Section~\ref{sec:arith} compares
the two estimates with the signed game of \cite{DPP} and the dimension
law for synchronous correlations in \cite{douglask5}.

\subsection{Compatibility and the structure of the maximizing set}

The proofs have a common starting point. If a score is split into
tests, each test may have many optimal realizations. The restrictions
of the realizations to their shared measurements determine which
optima can coexist. This question already has content for classical
strategies. One distribution on Alice's answer strings must serve
all of Bob's inputs \cite{pironio}. If an input is removed the
distribution may change.

Sections~\ref{sec:settings} and~\ref{sec:grid} start from the sharp
setting bound $A^X-X(A-1)$ of \cite{zhang,zg} for $X$ measurements
with $A$ outcomes on Alice's side. The existence of quantum behaviors
requiring all these Bob settings is known
\cite{mathlab,brox,delfin,formalbell,levin}. We give explicit deletion
models with the common mixing weight $(14A^X+1)^{-1}$.
For the grid inequality of \cite{zg} we then optimize the
\emph{same} score with and without the deletion constraints.
The unconstrained maximum tends to $1/2$ as $n$ grows, whereas the
constrained maximum is asymptotic to $2/(5n)$. The case $n=2$ has
a strict separation between the constrained commuting and
nonsignalling optima.

Section~\ref{sec:glue} gives the operator version of the compatibility
test. Two blocks can be joined in the commuting model exactly when
their states agree on the common measurement algebra. A dual formula
uses a self-adjoint polynomial in the shared measurements.
Section~\ref{sec:finite} constructs facets in the full probability
space that force a Clifford system. We determine the minimum real
and complex dimensions and count the inequivalent facets in this
family. Table~\ref{tab:regimes} compares the rank requirements.

\begin{table}[htbp]
\centering
\small
\begin{tabular}{@{}lrrl@{}}
\toprule
Binary experiment & Local & Quantum & Smallest attaining pure Schmidt rank\\
\midrule
$3r(r-1)\times 7e$ & $11e$ & $13e$ & $2^r$ over $\C$ (Theorem~\ref{thm:main})\\
$3\times 4$ & $0$ & $1$ & Infinite (Theorem~\ref{main})\\
$5\times 5$ & $0$ & $h(t)^2$ & Reduced denominator if $t\in\mathbb Q$\\
$11\times12$, $t=\sqrt5$ & $0$ & $1$ & No spatial maximizer (Theorem~\ref{t:int})\\
$(3k+4)\times16k$ & $0$ & $k$ & Two (Theorem~\ref{th:facet})\\
\bottomrule
\end{tabular}
\caption{The first row uses sign coordinates with $r\ge3$ and $e=r(2r-3)$. The other rows use probability scores. In the third row $2\le t\le3$ and $h(t)=\dist(t,\mathbb Z)$. Irrational $t$ precludes spatial attainment. The final row uses $k\ge2$. In every row the three quantum suprema agree.}
\label{tab:regimes}
\end{table}

Section~\ref{sec:face} asks a converse question. How complicated can
the set of maximizing behaviors be when a qubit pair suffices to
attain the optimum? We construct a facet whose maximizing face
projects onto the entire synchronous binary correlation set.
In particular the projection transports a separation of correlation
models due to Gao, Yu and Zhi \cite{GYZ}. We also lift the moment
curve of Musat and R{\o}rdam \cite{MR} to this face and estimate the
dimension needed to approximate its points.

The appendices treat two related problems. Appendix~\ref{sec:quintic}
gives a multipartite example in which fifth-degree terms cancel
between two tests. Appendix~\ref{sec:time} considers successive
measurements of a single system under the L\"uders rule. Its dimension
formula concerns that temporal experiment alone.

\subsection{Models and conventions}\label{sec:setup}
A behavior is a family of conditional probabilities $p(a,b\mid x,y)$.
It is nonsignalling if each answer marginal is independent of the
other party's input. Local behaviors are convex combinations of
deterministic answer lists. We work in the full affine space of
nonsignalling coordinates, including the one-site marginals. A facet
is a supporting face of the local polytope of codimension one in this
space. We specify separately which Bell inequalities define facets.

For a measurement with two outcomes let $P$ denote the effect of the designated event. The associated sign observable is $2P-I$ unless an output relabeling is specified. A reflection is a self-adjoint unitary. Juxtaposition across parties denotes the product of commuting operators, and we suppress tensor identities. We use $L(F)$ for the local maximum and write
\[
 L(F)\le\qf(F)=\qs(F)\le\qc(F)
\]
for the finite-dimensional tensor-product, normal spatial and
commuting-operator suprema. In the spatial model the state is a density
operator on a Hilbert tensor product. To approximate the resulting
behavior, first truncate its spectral decomposition and then the
Schmidt expansions of the finitely many vectors retained. Renormalize
and compress all effects to the spans of the retained local vectors.
This proves the equality of the first two quantum suprema. Attainment in the
spatial model need not imply attainment in finite dimension. In the commuting model
both parties act on one Hilbert space and every cross-party
commutator vanishes. Weak-* compactness of the state space of the
universal measurement $C^*$-algebra gives a maximum. The GNS
construction realizes it as a vector state \cite{NPA}.

For binary effects, a contraction $A=2P-I$ dilates to the reflection
\[
 \begin{pmatrix} A&\sqrt{I-A^2}\\ \sqrt{I-A^2}&-A\end{pmatrix}.
\]
Use an initialized local ancillary qubit for each input. All observed single-site and cross-site probabilities are preserved, as are cross-party commutations and the Schmidt coefficients of a pure state. The analogous dilation for general finite outcomes is given in Section~\ref{sec:grid}. Within a party we never assume that different settings commute.

Throughout, a rank bound $D$ refers to the Schmidt rank of a pure
state. Compression to its two local supports gives a realization in
local dimensions at most $D$ if effects are allowed. Mixing strategies
of rank at most $D$ cannot improve an unconstrained linear optimum.
With deletion constraints, we impose locality on the resulting behavior
and allow its individual components to violate those constraints.
When discussing the cost of reproducing a behavior we specify the local
dimensions directly. Write $\Phi_d=d^{-1/2}\sum_{j=1}^d |j,j\rangle$.
A state self-test extracts a specified tensor factor by local isometries
from every optimal spatial strategy. Statements about pure maximizers
alone are explicitly restricted to pure states. For measurements we
specify their action on the supports of the reduced states.

When a reference lists both a journal article and a preprint,
all internal numbering for that source follows the cited
preprint version.

\section{How many settings can be indispensable?}\label{sec:settings}

Suppose Alice has $X$ settings, each with $A$ outcomes, and Bob has $B$ outcomes at every setting. Throughout this section $X,A,B$ are integers at least two. Put
\[
 K=A^X-X(A-1).
\]
The argument uses two earlier results. Pironio
\cite[Lemma~5]{pironio} characterizes locality by a common law on
Alice's answer strings. Applying Helly's theorem \cite{helly} to
these laws gives the equal-outcome bound of Zambrini Cruzeiro and
Gisin \cite[Theorem~1]{zg}. Zhang \cite[Theorem~1]{zhang} treats
unequal outcome counts $a_x$, for which the bound is
$\prod_x a_x-\sum_x(a_x-1)$.

To recall the argument, fix a nonsignalling behavior. The laws on
Alice's $A^X$ strings with the prescribed one-coordinate marginals
lie in an affine space of dimension at most $K-1$. The constant and
the $X(A-1)$ nondefault event indicators are linearly independent,
as one sees by varying one letter at a time. For each Bob input $y$,
retain the laws admitting a coupling to his answer that reproduces
all joint probabilities at $y$. This is a compact convex set, being
a projection of a polytope. A law in the intersection gives a local
model by sampling Bob's answers independently conditional on Alice's
string. Conversely a local model gives such a law. If the intersection
is empty, some $K$ or fewer sets already have empty intersection.
See also the one-sided formulation of \cite{one_sided}.

The existence assertion of the next theorem is known
\cite{mathlab,brox,delfin,formalbell,levin}. We give a direct
choice of the mixture and of the probability masses for each deletion.

\begin{theorem}[A quantitative realization of quantum sharpness]\label{thm}
For every $X,A,B\ge2$ there exists a finite-dimensional quantum behavior with $X,K$ settings and $A,B$ outcomes, respectively, which is nonlocal but is local after deleting any single Bob setting. The behavior can have strictly positive rational entries and a pure realization in local dimension $A^X+2$.
\end{theorem}

Zambrini Cruzeiro and Gisin posed the quantum question in
\cite[Sections~2.2 and 11]{zg}. It also appears in \cite{lts}.
MathLab \cite{mathlab} gives rational deletion models, groups the
classical flags by Alice's answer string and obtains full support by
adding noise. The note posted by Brox \cite{brox} gives a rational weight using cofactors.
Delfin and Li \cite{delfin} and the Formal Research repository
\cite{formalbell} provide Lean developments of the existence statement.
The geometric argument, also proposed by Levin \cite{levin}, starts
from a quantum violation of a facet involving every Bob setting. Deleting one setting maps the facet onto
a set of full affine dimension in the smaller behavior space.
Indeed, the kernel of the deletion map contains a direction on which the
facet normal is nonzero. The image of a relative interior point of the
facet is therefore interior to the smaller local polytope. Mixing this
point with a quantum violator in sufficiently small proportion works for
all deletions at once.

Below we use the inequalities in Eqs.~(69) and (88) of \cite{zg}.
We take $\epsilon=(14A^X+1)^{-1}$ and write down the law for each
deletion directly on Alice's strings. This choice gives strictly positive joint probabilities
without a separate noise term.
We first use a single designated Bob event and finally split the
complement into the other $B-1$ outcomes.

\subsection{A common positive background}
Let $N=A^X$, $\epsilon=1/(14N+1)$ and $\alpha\in\{0,\ldots,A-1\}^X$. In both constructions the Bell expression is written
\[
 \sum_y g_y(p)\le h(p),\qquad g_y(p)=\langle d_y(\alpha)b_y\rangle .
\]
Here $d_y$ is a constant plus a sum of single-coordinate functions, and $b_y$ indicates Bob's event one. The bracket is evaluated by linearity on the observable marginal and joint probabilities, even when there is no joint law for the Alice answers. Thus $g_y$ is well defined on every nonsignalling behavior, and $h$ is affine in Alice marginals. For a deterministic Alice string, $\sum_y(d_y(\alpha))_+=h(\alpha)$. Write $L$ for the tight local behavior with uniform $\alpha$ and Bob response $l_y(\alpha)$ equal to $1,0,1/2$ according as $d_y$ is positive, negative, zero. We give a two-qubit behavior $Q$ with excess $1/5$ and take
\[
 P=(1-\epsilon)L+\epsilon Q .
\]
This is a pure quantum realization by coherent direct sum of $\sqrt{\epsilon}\,|\Phi_2\rangle$ with $\sqrt{(1-\epsilon)/N}\sum_\alpha|\alpha,\alpha\rangle$, using block diagonal effects. Here $|\Phi_2\rangle=(|00\rangle+|11\rangle)/\sqrt2$. Write $Z=\operatorname{diag}(1,-1)$ and $S=\left(\begin{smallmatrix}0&1\\1&0\end{smallmatrix}\right)$. Only real matrices are used, with $\langle U\otimes V\rangle=\operatorname{Tr}(UV^{\mathsf T})/2$ in this qubit state.

\paragraph{Deletion protocol.}
Fix the omitted setting $D$. Work first with signed masses $w_\alpha$ of total one and Alice marginals those of $Q$. For each $y\ne D$ seek signed masses $t_{\alpha y}$ whose sums at every coordinate value $\alpha_i=a$ are $Q(a,1|i,y)$. Impose $t_{\alpha y}=w_\alpha$ when $d_y>0$ and $t_{\alpha y}=0$ when $d_y<0$. At ties the masses can be adjusted. We will have
\[
 |w_\alpha|<14,\qquad |t_{\alpha y}|<7,\quad |w_\alpha-t_{\alpha y}|<7
 \quad\text{at ties},
\]
with the first bound holding everywhere. It follows that
\[
 W_\alpha=\epsilon(14+w_\alpha)>0,\qquad
 T_{\alpha y}=\epsilon(14l_y(\alpha)+t_{\alpha y})\in[0,W_\alpha].
\]
Use $W$ as the probability of $\alpha$, and conditionally output one with probability $T_{\alpha y}/W_\alpha$. Sampling all the remaining Bob answers independently given $\alpha$ gives a single local model for the entire deletion. Its marginals and joint probabilities agree with $P$ by summation. In particular the weights can be converted to weights on deterministic functions by multiplying the conditional probabilities. The signed arrays alone are never used as physical strategies.

\subsection{At least three Alice settings}
Index coordinates cyclically by $1,\ldots,X$. Form one line $L_i$ free at $i$ and fixing the other coordinates to zero except for a one at the predecessor of $i$. For $i\ne j$ at least one of their predecessors lies outside $\{i,j\}$, as a cyclic permutation of length $X\ge3$ has no invariant two-element set. The two lines prescribe different values at that coordinate. Hence the lines are disjoint. Complete the partition by singleton cells. There are $K$ cells. For each cell $C$ denote its fixed positions by $J_C$ and prescribed values by $c_j$. Use
\[
 d_C=1-\sum_{j\in J_C} {\bf1}_{\alpha_j\ne c_j},\qquad h=1.
\]
Exactly one cell contributes positively on every string, proving validity.

\paragraph{Two-qubit violation.}
Freeze coordinates $3,\ldots,X$ to the values on $L_1$. On the first coordinate use the two effects for outcomes $0,1$ given by $(I\pm Z)/2$, with plus for zero. On the second take $(I+S)/2$ for outcome one and its complement for zero. Other outcomes have zero effect in this component. The active square meets $L_1$ along the side $\alpha_2=0$. The two remaining corners $(a,1)$ lie in distinct cells $C_a$ fixing both coordinates. Indeed no other line varies coordinate one and a line varying coordinate two through either corner would intersect $L_1$. Bob answers one on $L_1$, uses
\[
 B_{C_a}=\tfrac12(I+((-1)^a3 Z+4S)/5)
\]
as his event-one effect on these two cells, and answers zero elsewhere. These are projections since $ZS=-SZ$. The line contributes $1/2$ and the two corners each contribute $7/20$, because their effective Alice operators are $((-1)^a Z+S)/2$. Hence the sum is $6/5$.

\paragraph{Masses.}
Set $m_C=g_C(Q)-{\bf1}_{C=D}/5$. These numbers sum to one and $\sum_C |m_C|\le7/5$. Prescribe total signed mass $m_C$ in each cell. This fixes singleton weights. Within $L_i$ choose the mass at its unique string with coordinate $i$ equal to $a$ as
\[
 Q_A(a|i)-\sum_{C\ne L_i:\,c_i=a}m_C .
\]
The masses sum to $m_{L_i}$. Every other cell fixes coordinate $i$, so these choices simultaneously give all Alice marginals. Each $|w_\alpha|\le12/5$.

\paragraph{Ties.}
For a retained cell take the prescribed responses inside and at two or more mismatches. At a tie with the unique mismatch $j$ taking value $a\ne c_j$, prescribe row sum $Q(a,1|j,C)$. The total of these row sums equals $Q_B(1|C)-g_C(Q)=Q_B(1|C)-m_C$. This provides precisely the remaining Bob mass and fixes every specified-coordinate marginal by subtraction. For a singleton there is one string per row. For a line free at $i$, the column sums at free values $u$ must be
\[
 Q(u,1|i,C)-w_{\alpha(C,u)},
\]
where $\alpha(C,u)$ is the point inside the line at $u$. They have the same total as the row sums. Choose one row and one column. Put all other rows entirely in the chosen column and fill the chosen row to match column sums. A column sum has absolute value at most $1+12/5$ and the nonnegative row sums total at most one, by the one-mismatch identity and $g_C(Q)\ge0$. Thus $|t_{\alpha C}|\le22/5$ at ties and $|w_\alpha-t_{\alpha C}|\le34/5<7$ as required.
\subsection{Two Alice settings}
Write a string as $(a,b)$ and put $r_i={\bf1}_{a=i}$, $c_j={\bf1}_{b=j}$ for $i,j>0$, $r=\sum r_i$, $c=\sum c_j$. The $(A-1)^2+1$ settings and functions are
\[
 d_{ij}=r_i-c_j,\qquad d_*=1-r-c,\qquad h=1+(A-2)r-c .
\]
Indeed the sum of positive parts is $(A-1)r-rc+(1-r)(1-c)=h$.

\paragraph{Violation.}
In $Q$ use $r_1=(I+Z)/2$, $c_1=(I+S)/2$, with the complementary effects for zero and all others zero. For Bob take
\[
 B_{11}=\tfrac12(I+(3Z-4S)/5),\qquad
 B_*=\tfrac12(I+(-3Z-4S)/5).
\]
Use $B_{1j}=I$ for $j>1$ and zero for all other settings. The two special terms each give $7/20$ and the $A-2$ terms in the first row each give $1/2$, producing excess $1/5$.

\paragraph{Masses.}
Start with the signed array (in fact positive on this square)
\[
 w_{00}=w_{11}=3/20,\qquad w_{10}=w_{01}=7/20,
\]
zero elsewhere. If $D=*$ keep it. If $D=(i,j)$ add $1/5$ at $(i,j),(0,0)$ and subtract $1/5$ at $(i,0),(0,j)$. Both Alice marginals remain correct. For every retained setting the total mass on its positive cells equals $g_y(Q)$. For $(i,j)$ this mass is $Q_A(i|1)-w_{ij}$, and for $*$ it is $w_{00}$. Each entry has absolute value at most $11/20$ and each row or column has absolute sum at most $9/10$.

\paragraph{Ties.}
For the retained star use $w_{00}$ at the origin and zero on $a,b>0$. At $(a,0)$ for $a>0$ and $(0,b)$ for $b>0$ put $Q(a,1|1,*)$ and $Q(b,1|2,*)$, respectively. These match the required marginals since $g_*(Q)=w_{00}$. For a retained $(i,j)$ put $t_{ib}=w_{ib}$ for $b\ne j$, $t_{aj}=0$ for $a\ne i$, and $t_{ij}=Q(j,1|2,(i,j))$, suppressing the setting subscript. The row at $i$ is correct by the positive mass identity. Fill the remaining rectangle with row sums $Q(a,1|1,(i,j))$ and column sums $Q(b,1|2,(i,j))-w_{ib}$. Their totals agree. Using the same chosen row and column rule as above gives absolute entries at most $1+11/20+1$. This proves the required bounds.

\subsection{Support and further outcomes}
Every Alice value occurs on a tie for every Bob setting. For $X\ge3$ there are at least two fixed positions in each cell. One may mismatch the requested coordinate if necessary, or mismatch a different fixed position. For $X=2$, ties are the two axes excluding the origin for the star, and the cell $(i,j)$ and its complementary rectangle for a pair. Thus the background gives both Bob outcomes positive joint probabilities with every Alice value. For $B>2$ distribute the zero outcome equally over $B-1$ labels, keeping one distinguished label. This is a local stochastic map with deterministic coarse graining back to the binary experiment. It preserves the violation, full support and locality of every deletion. The construction uses only rational entries of effects and rational branch probabilities. This proves Theorem~\ref{thm}. \hfill$\square$

It is the behavior $P$ that satisfies all the deletion constraints.
Its two-qubit component provides the violation. The classical
component permits a different positive local model for each deletion.

\section{Optimizing a grid inequality under deletion constraints}\label{sec:grid}

For $X=2$ and $A=n+1$ the bound in Section~\ref{sec:settings} is
$n^2+1$. Fix the grid inequality of \cite{zg}. We compare the best
violation with the best violation that disappears under every
single deletion. The former tends to $1/2$ and the latter is
asymptotic to $2/(5n)$.

Alice has two measurements $(P_i)_{i=0}^n,(Q_j)_{j=0}^n$,
where $0$ is called the default. Unless specified otherwise, sums and
indices below are active, from $1$ to $n$. Bob has $n^2+1$ binary
yes events $B_{ij},D$. Use juxtaposition for joint probabilities across
parties or for operator products. Set
\[
 R=\sum_iP_i,\quad C=\sum_jQ_j,\quad S=R+C,\quad T=S-I,\qquad
 J=TD-\sum_{ij}\big[P_i(I-B_{ij})+Q_jB_{ij}\big].
\]
This is precisely the negative of (88) in \cite{zg} for $A=n+1$,
$D=I-b_*$, including the marginal and constant terms.
A deterministic Alice pair $(i,j)$ with both entries active forces a
unit loss at $(i,j)$, and otherwise $TD\le0$. Thus $J\le0$ classically,
with equality possible. The facet property is proved in \cite{zg}.
For $n=1$, after the local dilation of Section~\ref{sec:setup}, put
$A=2P_1-I$, $A'=2Q_1-I$, $U=2D-I$ and $V=2B_{11}-I$.
Then $4J+2I=(A+A')U+(A-A')V$ is the CHSH operator
\cite{CHSH}, with quantum bound $2\sqrt2$ \cite{cirelson}.
Its square is $4I-[A,A'][U,V]\le8I$, since both commutators have norm
at most two. For $A=Z$ and $A'=X$ the Pauli matrices, take
$U=(Z+X)/\sqrt2$ and $V=(Z-X)/\sqrt2$. The state
$(|00\rangle+|11\rangle)/\sqrt2$ gives $4\langle J\rangle+2=2\sqrt2$,
so the maximum of $J$ is $(\sqrt2-1)/2$.

\begin{theorem}[Unrestricted grid]\label{first}
For $n\ge2$ put $h=\sqrt{1-1/n}$. The unrestricted quantum maximum is
\[
 q=\frac{h}{1+h}=1-n+\sqrt{n(n-1)}.
\]
The bound holds for commuting operators. It is attained in local dimension
$n$. Every spatial pure maximizer contains a maximally entangled state
of rank $n$ as a tensor factor up to local isometries. A spatial pure state
of Schmidt rank $d<n$ has deficit at least $(n-d)/[44hn^2(1+64nh)]$.
\end{theorem}
\begin{theorem}[Locality after each deletion]\label{second}
Impose the additional condition that after deletion of any one Bob
setting the remaining behavior is local, allowing a different model
for each deletion. For $n\ge3$ the maximum in both the quantum and
nonsignalling classes with this condition is
\[
 \gamma_n=\frac{2n-3}{n(5n-6)}.
\]
For $n=2$ the nonsignalling maximum is $1/6$. The commuting maximum is strictly smaller.
\end{theorem}

\begin{proposition}[A strict gap for $n=2$]\label{prop:n2-gap}
For $n=2$, the maximum of $J$ over commuting quantum behaviors that are local after deletion of any one Bob setting is strictly less than
\[
 b=\frac{4093}{24576}=\frac16-\frac1{8192}<\frac16.
\]
The same strict bound holds for the finite-dimensional and normal spatial suprema.
\end{proposition}

\paragraph{The constrained suprema.}
The approximation argument in Section~\ref{sec:setup} needs one extra
step in the presence of deletion constraints. Let $p$ be a normal
spatial behavior whose deletions are local and let $p_j\to p$ be
finite-dimensional approximants. Write $\pi_s$ for deletion of input
$s$ and $u$ for the uniform product behavior. Each $\pi_s u$ is in
the relative interior of the corresponding local polytope, since it is
a strictly positive mixture of all deterministic behaviors. These
polytopes span their nonsignalling affine spaces. Indeed, starting with
default answers, changing one answer gives the marginal directions and
taking mixed differences of two such changes gives the joint directions.
Choose a common relative ball radius $\rho>0$ about the $\pi_s u$.
Put $\eta_j=\max_s\|\pi_s(p_j-p)\|$ and
$\lambda_j=\eta_j/(\rho+\eta_j)$, taking the balls closed.
For $\eta_j>0$ the deletion of $(1-\lambda_j)p_j+\lambda_j u$ is
\[
 (1-\lambda_j)\pi_s p+
 \lambda_j\left(\pi_s u+\frac{1-\lambda_j}{\lambda_j}\pi_s(p_j-p)\right).
\]
Both terms in the convex combination are local. If $\eta_j=0$ no
correction is needed. The mixtures are finite-dimensional and converge
to $p$. Hence the two tensor-product suprema coincide even with these
constraints. The commuting feasible set is compact, since each
deletion condition is closed in the compact commuting behavior set.

\subsection{A polynomial certificate}\label{subsec:grid-sos}
We may use projections throughout. For a POVM $(F_l)$ the column
$V=(\sqrt{F_l})_l$ is an isometry. Conjugate the coordinate projections
on the added copies (assigning the original space to one outcome) by
the unitary $\left(\begin{smallmatrix}0&V^*\\ V&I-VV^*\end{smallmatrix}\right)$.
Use separate ancillas for different inputs. Their initialized compression
recovers all cross-party probabilities because opposite matrix entries
commute. This dilation preserves Schmidt rank in the spatial model.

The relation $TC=RT$ and its adjoint imply that $T^2$ commutes with
both $R$ and $C$. Also $I-T^2=(R-C)^2$, so $\|T\|\le1$. Introduce
\[
 f(t)=(6t-t^3)/5,\quad H=I-f(T)^2,\quad W=Rf(T)C=(6RC-RCRC)/5.
\]
In particular
\begin{align*}
 25H&=(I-T^2)\big(15I+9(I-T^2)+(I-T^2)^2\big),\\
 W+W^*&=Sf(T),\qquad WW^*=R(I-H),\qquad W^*W=C(I-H).
\end{align*}
Use the reflection $Y_{ij}=2B_{ij}-I$ and put
\begin{align*}
 V_{ij}&=P_i W Q_j,\qquad
 e_{ij}=hY_{ij}P_i-P_i+V_{ij},\qquad
 g_{ij}=hY_{ij}Q_j+Q_j-V_{ij}^*,\\
 \Sigma&=\sum_{ij}(e_{ij}^*e_{ij}+g_{ij}^*g_{ij}),\\
 Z&=\sum_i(P_i-R/n)H(P_i-R/n)+\sum_j(Q_j-C/n)H(Q_j-C/n).
\end{align*}
Write $f=f(T)$ in operator identities. In each cell, the terms
$hY_{ij}(V_{ij}+V_{ij}^*)$ enter the two squares with opposite signs.
Indeed, suppressing the indices on $e,g,V,Y$ gives
\begin{align*}
 &e^*e+g^*g-2h\big[P_i(I-Y)+Q_j(I+Y)\big]\\
 &\qquad=(1-h)^2(P_i+Q_j)-2(V+V^*)+V^*V+VV^* .
\end{align*}
Now $\sum_{ij}V_{ij}=W$ and $\sum_j V_{ij}V_{ij}^*=P_i(I-H)P_i$.
Since $R$ commutes with $H$,
\[
 \sum_i(P_i-R/n)H(P_i-R/n)=\sum_iP_iHP_i-RH/n .
\]
The column identity follows by interchanging $P_i,R,W$ with
$Q_j,C,W^*$. Thus $\sum_{ij}(V_{ij}V_{ij}^*+V_{ij}^*V_{ij})=S-SH/n-Z$.
Consequently
\[
 4hJ+\Sigma+Z=4hTD+S\big(I+n(1-h)^2I-2f-H/n\big).
\]
Here $1+n(1-h)^2=2/(1+h)$. For $d=0,1$ define
\begin{align*}
 L_d(h,t)={}&2h^2-2hd(1+h)t-(1+h)(1-t)/32\\
 &-(1+t)\left[1-(1+h)f(t)-\tfrac12(1-h^2)(1+h)(1-f(t)^2)\right].
\end{align*}
The resulting identity is
\begin{equation}\label{sos}
 4h(qI-J)=\Sigma+Z+\frac{I-T}{16}
 +\frac{2}{1+h}\big[(I-D)L_0(h,T)+D L_1(h,T)\big].
\end{equation}
In particular the cancellation operates in the full algebra, without
any restriction to a proposed optimal state.

\paragraph{Scalar verification.}
Set $z=(10h-7)/3$, $u=(1+t)/2$, $v=1-u$,
$l=(v^3,uv^2,u^2v,u^3)^{\mathsf T}$. On $7/10\le h\le1$, $-1\le t\le1$,
expand
\[
 L_d=\sum_{i=0}^3\binom3i z^i(1-z)^{3-i}
       \sum_{j=0}^7\frac{a^{(d)}_{ij}}{10^5}u^j v^{7-j}
      +(1-d)\frac{l^{\mathsf T}(vG_0+uG_1)l}{100}.
\]
The arrays, with no further binomial factor in $j$, are
{\scriptsize
\[
 a^{(0)}=\begin{pmatrix}
4375&3250&4705&2212&2841&1962&3455&4000\\
31750&175500&442450&550480&440890&430980&249950&52000\\
65125&389750&983875&1165900&824075&843150&516125&106000\\
104500&646000&1622500&1807000&1075500&1197000&795500&166000
\end{pmatrix},
\]
\[
 a^{(1)}=\begin{pmatrix}
325375&1272250&1416705&495212&549841&427962&125455&0\\
400750&1684500&2286450&1283480&747890&424980&131950&0\\
488125&2168750&3313875&2168900&861075&351150&128125&0\\
587500&2725000&4492500&3110000&812500&165000&107500&0
\end{pmatrix}.
\]}
\[
 G_0=\begin{pmatrix}83&-17&-226&-225\\-17&30&20&70\\-226&20&743&644\\-225&70&644&700\end{pmatrix},
\quad
 G_1=\begin{pmatrix}113&-154&-288&-65\\-154&289&492&197\\-288&492&886&306\\-65&197&306&234\end{pmatrix}.
\]
Direct expansion proves the identity. The leading minors are
$(83,2201,223543,8638594)$ and $(113,8941,240046,11393588)$.
Thus both $L_d$ are nonnegative and $L_0$ is strictly positive.
At $t=T$, $u=(R+C)/2$ and $v=(P_0+Q_0)/2$ are positive sums of
projections. Each degree-seven monomial is a square times one of these
factors. The same holds after factoring the two positive Gram matrices.
Since $D$ and $I-D$ commute with Alice's algebra, these factors
also give polynomial squares for the scalar part of \eqref{sos}.
For $Z$, use the displayed factorization of $25H$ and
$I-T^2=(R-C)^2$. Every power of $I-T^2$ there is a square,
and compression by a self-adjoint operator preserves sums of squares.
In particular
$qI-J\ge(I-T)/(64h)$.

For attainment use the maximally entangled vector of rank $n$ and
standard and Fourier bases with zero default projections. Set $D=I$
and use for $Y_{ij}$ the transpose of the sign of $P_i-Q_j$,
choosing either sign on the kernel. The two nonzero eigenvalues
of the difference are $\pm h$. Its trace norm gives loss $(1-h)/n$
per pair. The resulting value is $1-n(1-h)=q$.

\subsection{Schmidt rank and equality conditions}
We now quantify the rank obstruction before imposing the deletion
constraints. Consider a pure spatial strategy after the local
dilations above. Write
$\delta=q-\langle J\rangle$. Merge the defaults into the first
active outcomes and put $D=I$, using the same Bob reflections. The term
$TD$ cannot decrease and added losses are bounded by
$n\langle I-T\rangle$. Thus the new deficit satisfies
$0\le\delta'\le(1+64nh)\delta$. Use the merged $P_i,Q_j$ below.
Now $W=I$, $Z=0$ and
\[
 V_0:=\sum_{ij}\big(\|e_{ij}\psi\|^2+\|g_{ij}\psi\|^2\big)=4h\delta'.
\]
Set $v_i=P_i\psi$, $w_j=Q_j\psi$ and $p_i=\|v_i\|^2$.
Let $F$ denote the projection onto the Alice Schmidt support, with the Bob identity suppressed, and write
$u_i=(I-F)v_i$, $z_j=(I-F)w_j$. With $K_{ji}=hY_{ij}$, summing
$e_{ij}\psi$ over $i$ and $g_{ij}\psi$ over $j$ and projecting yields
$Ku+z$ and $K^*z-u$, respectively. Here $K$ acts between direct
sums indexed by $i$ and $j$. The two cross terms cancel upon expanding
the squared norms, and each projected sum has at most $n$ terms. Hence
\[
 \|u\|^2+\|z\|^2\le\|Ku+z\|^2+\|K^*z-u\|^2\le nV_0.
\]
In the following identities take real parts of all inner products and
abbreviate $e=e_{ij}\psi$, $g=g_{ij}\psi$, $Y=Y_{ij}$.
Direct substitution gives
\begin{align*}
 2(v_i,w_j)&=\|P_iw_j\|^2+\|Q_jv_i\|^2+(v_i,g)-(e,w_j),\\
 Q_j P_i w_j-w_j/n&=Q_j e-g+hYg,\\
 P_i Q_j v_i-v_i/n&=-P_i g+e+hYe .
\end{align*}
Pair the second with $w_j$ in the first and sum over $j$ to get
$p_i-1/n=\sum_j(v_i-w_j+hYw_j,g)$.
For $p_i\le1/n$, the triangle inequality in the direct sum over $j$ gives
\[
 \left(\sum_j\|v_i-w_j+hY_{ij}w_j\|^2\right)^{1/2}
 \le \sqrt{np_i}+1+h\le3.
\]
Cauchy--Schwarz thus bounds $|p_i-1/n|$ by
$3(\sum_j\|g_{ij}\psi\|^2)^{1/2}$.
For $d=\tr F<n$ put $l_i=(1-\tr(FP_iF))_+$ and $L=\sum_i l_i\ge n-d$.
Since $P_i v_i=v_i$,
$\|Fv_i\|^2\le\|FP_i\|^2p_i\le\tr(FP_iF)p_i$.
Thus $l_ip_i\le\|u_i\|^2$ even when the positive part vanishes,
and $\sum_i l_i p_i\le nV_0$. Keeping only positive contributions
to the second sum below and using $\sum_i l_i^2\le L$ gives
\[
 \frac Ln=\sum_i l_i p_i+\sum_i l_i(1/n-p_i)
 \le nV_0+3\sqrt{LV_0}.
\]
In particular $V_0>0$, since $L>0$.
Solving the quadratic inequality in $\sqrt{L/V_0}/n$ gives
$L\le ((3+\sqrt{13})/2)^2n^2V_0\le11n^2V_0$, proving the rank estimate.

At equality the original defaults annihilate $\psi$, and $D\psi=\psi$
by \eqref{sos}. After merging, $(I-F)P_i\psi=(I-F)Q_j\psi=0$.
Taking partial inner products with the Bob Schmidt vectors shows that
$(I-F)P_iF=(I-F)Q_jF=0$. Self-adjointness gives the reverse blocks
as well, so $F$ reduces both measurements. The last two vector identities imply
\[
 P_i Q_j P_i=P_i/n,\qquad Q_j P_i Q_j=Q_j/n
\]
on the support. This uses faithfulness of the reduced density there.
It also means the default projections vanish there and merging has no
effect on the restrictions. Work henceforth on the Alice support.
For $\Delta=P_i-Q_j$ one has
$\Delta^2P_i=h^2 P_i$ and $\Delta^2Q_j=h^2 Q_j$.
Since $\Delta$ vanishes on the common kernel, $M=\Delta^2/h^2$
projects onto the closed span of the two ranges.
Subtracting the zero row equations and then applying $Y_{ij}$ gives
$Y_{ij}\Delta\psi=h M\psi$ and $Y_{ij}M\psi=\Delta\psi/h$.
Taking the partial trace of the commutator of $Y_{ij}$ with
$|M\psi\rangle\langle M\psi|$ gives $M[\rho,\Delta]M=0$,
where $\rho$ is the Alice density. Compress on the left by $P_i$ and
right by $Q_j$ to obtain
$2P_i\rho Q_j=P_i\rho P_iQ_j+P_iQ_j\rho Q_j$.
Summing shows that $\rho$ equals the average of its two pinchings.
Both are orthogonal projections on Hilbert--Schmidt space, so each
fixes $\rho$. Within every positive eigenvalue block, scaled overlaps
$\sqrt n P_i Q_j$ are isometries between the corresponding ranges.
Thus every positive eigenvalue has multiplicity divisible by $n$.
The Schmidt decomposition gives a maximally entangled rank-$n$ factor
up to local isometries. Mutual unbiasedness of measurements does not
in general imply a splitting of the measurements into bases \cite{mum,structure}.

\paragraph{Relation to MUB Bell tests.}
The role of mutually unbiased bases, the relations defining mutually
unbiased measurements and the extraction of a maximally entangled
state are established in \cite{mum,structure}. To compare the
functionals, exchange the two parties in \cite{mum}. The resulting
test has two $n$-outcome Alice measurements and $n^2$ three-outcome
Bob measurements, with effects $E_{ij}^+,E_{ij}^-,E_{ij}^0$, and score
\[
 \mathcal S=\sum_{ij}\langle(E_{ij}^+-E_{ij}^-)(P_i-Q_j)\rangle
       -\frac h2\sum_{ij}\langle E_{ij}^++E_{ij}^-\rangle
 \le nh .
\]
The grid score allows a default outcome for each Alice input and includes one additional binary Bob setting $D$. Even after restricting to $P_0=Q_0=0$, $D=I$ and suppressing the third output in the preceding test, the relation is
\[
 \mathcal S_{\rm bin}=2(J-1+n)-\frac{hn^2}{2}.
\]
Thus the bound $\mathcal S\le nh$ alone gives
$J\le1-n+hn(n+2)/4$, which is weaker than Theorem~\ref{first} when $n>2$. The certificate above proves the bound for the present full functional, including the default events and $D$, and supplies the quantitative rank estimate.

\subsection{Locality after a deletion}\label{subsec:grid-deletion}
This subsection proves Theorem~\ref{second} and Proposition~\ref{prop:n2-gap}. A local model for the remaining
settings consists of a nonnegative table $X$ on predetermined Alice pairs
$(a,b)\in\{0,\ldots,n\}^2$ and a table $0\le Y^s\le X$ of yes masses for
each retained Bob setting $s$. Row and column sums prescribe the two
joint distributions with that event. Conversely sample $X$ and answer
independently conditional on the cell with probabilities $Y^s_{ab}/X_{ab}$
on cells of positive mass.

Symmetrize over independent active label permutations and interchange
of the Alice settings accompanied by transposition and complementation
of the grid answers. This preserves the score and the deletion condition.
Write $g=\langle J\rangle$, $p=\Pr(P_i)=\Pr(Q_j)$,
$r=\Pr(P_a,B_{kl})$ for $a\ne k$, so $\Pr(Q_b,B_{kl})=p-r$
for $b\ne l$ (active indices). Write $\ell$ for the common grid loss.
Deleting $D$ implies $2np-1\le n^2\ell$, since every active cell of
the local model costs at least its mass at its own setting.
Deleting $B_{ab}$ instead requires active mass at least
$\langle TD\rangle=g+n^2\ell$. All other active cells are capped at
$\ell$. Thus $X_{ab}\ge g+\ell$, and summing the caps off row $a$
gives $p\ge g+n\ell$. For $k\ne a$ the other $n^2-2$ active cells contribute at most
$(n^2-2)\ell$. In cells $(a,b)$ and $(k,b)$ a no answer at $B_{kb}$
is counted by the corresponding row and a yes answer by column $b$.
Hence
\[
 g+2\ell\le X_{ab}+X_{kb}
 \le\Pr(P_a,1-B_{kb})+\Pr(P_k,1-B_{kb})+\Pr(Q_b,B_{kb})=p-r+\ell.
\]
For $k\ne a,l\ne b$ the yes mass at $B_{kl}$ in cell $(a,b)$ is
at most the yes mass $r$ in row $a$. Thus
$p-r=\Pr(Q_b,B_{kl})\le p-X_{ab}+r$.
This gives $2r\ge g+\ell$ and hence $2p\ge3(g+\ell)$. Consequently
\[
 2ng+n^2\ell\le1,\qquad 3ng-n(n-3)\ell\le1 .
\]
For $n\ge3$ combine with weights $(n-3)/(2n-3)$ and $n/(2n-3)$.
For $n=2$ the second inequality gives $6g+2\ell\le1$, so $g\le1/6$.

\subsubsection{The nonsignalling endpoint for $n=2$}
Here is a rational attaining behavior and all its deletion models.
Give each Alice measurement the marginal law $(1/2,1/4,1/4)$ in the order $0,1,2$, and every Bob yes event probability $1/2$.
Write $\bar k=3-k$ for an active label. For a grid event $B_{kl}$ prescribe
\[
 \begin{aligned}
 \big(\Pr(P_0,B_{kl}),\Pr(P_k,B_{kl}),\Pr(P_{\bar k},B_{kl})\big)
       &=\frac1{12}(2,3,1),\\
 \big(\Pr(Q_0,B_{kl}),\Pr(Q_l,B_{kl}),\Pr(Q_{\bar l},B_{kl})\big)
       &=\frac1{12}(4,0,2).
 \end{aligned}
\]
For $D$ prescribe $\Pr(P_a,D)=\Pr(Q_a,D)=1/6$ for $a=0,1,2$.
The complementary Bob probabilities are obtained by subtraction from the Alice marginals. They are nonnegative, and the displayed marginals are consistent, so this defines a nonsignalling behavior. Its grid losses vanish and $\langle TD\rangle=1/6$.

In all following tables the rows and columns are ordered $0,1,2$.
For deletion of $D$ take
\[
 12X^{(D)}=\begin{pmatrix}0&3&3\\3&0&0\\3&0&0\end{pmatrix}.
\]
For each retained $B_{kl}$ use the yes table with entries
$Y^{kl}_{k0}=1/4$, $Y^{kl}_{\bar k0}=1/12$ and
$Y^{kl}_{0\bar l}=1/6$, all other entries being zero.
For deletion of $B_{11}$ take
\[
 12X^{(11)}=\begin{pmatrix}2&1&3\\1&2&0\\3&0&0\end{pmatrix},
 \qquad
 12Y^D=\begin{pmatrix}0&0&2\\0&2&0\\2&0&0\end{pmatrix},
\]
and
\[
 12Y^{12}=\begin{pmatrix}2&0&0\\1&2&0\\1&0&0\end{pmatrix},
 \quad
 12Y^{21}=\begin{pmatrix}0&0&2\\1&0&0\\3&0&0\end{pmatrix},
 \quad
 12Y^{22}=\begin{pmatrix}1&1&0\\0&1&0\\3&0&0\end{pmatrix}.
\]
Every table satisfies $0\le Y\le X$, and its row and column sums are the required joint probabilities. Independent permutations of the active row and column labels give the other three grid deletions. These tables, together with the upper bound, prove the $n=2$ nonsignalling assertion of Theorem~\ref{second}.

\subsubsection{A strict commuting gap for $n=2$}
\begin{proof}[Proof of Proposition~\ref{prop:n2-gap}]
The finite symmetries used above are local input and output relabelings. They preserve $J$ and permute the deletion-locality conditions. Their average has a commuting realization by a finite direct sum. Apply the projection dilation of Section~\ref{subsec:grid-sos}, which preserves all observed probabilities and cross-party commutators, and take a unit state vector $\psi$. Thus $R=P_1+P_2$ and $C=Q_1+Q_2$ are projections, $T=R+C-I$, and the quantities $p,\ell,g$ defined above obey
\begin{equation}\label{eq:n2-deletion-bounds}
 4p-1\le4\ell,\qquad 2p\ge3(g+\ell),\qquad
 6g+2\ell\le1,\qquad \ell\ge0 .
\end{equation}

First, equality at $g=1/6$ is impossible. It forces $\ell=0$ and $p=1/4$. Since each grid-loss summand is nonnegative,
\[
 (I-B_{ij})P_i\psi=0,\qquad B_{ij}Q_j\psi=0 .
\]
It follows that $\langle P_i\psi,Q_j\psi\rangle=0$ for every $i,j$. Hence
\[
 \|T\psi\|^2=1-4p+2\operatorname{Re}\langle RC\rangle=0,
\]
so $g=\langle TD\rangle-4\ell=0$, a contradiction.

For an explicit gap, set $\varepsilon=1/8192$ and $b=1/6-\varepsilon$. Suppose that $g\ge b>0$, and put $\delta=1/6-g$. Equation~\eqref{eq:n2-deletion-bounds} gives
\begin{equation}\label{eq:n2-near-endpoint}
 0\le\delta\le\varepsilon,\qquad
 0\le\ell\le3\varepsilon,\qquad
 \frac14-\frac32\varepsilon\le p\le\frac14+3\varepsilon .
\end{equation}
For each grid setting define
\[
 a_{ij}=\|(I-B_{ij})P_i\psi\|^2,\qquad
 c_{ij}=\|B_{ij}Q_j\psi\|^2 .
\]
Cross-party commutation and projectivity give $a_{ij}+c_{ij}=\ell$. Splitting the inner product into the two orthogonal subspaces of $B_{ij}$ gives, on the dilated state vector $\psi$,
\[
 \begin{aligned}
 |\langle P_i\psi,Q_j\psi\rangle|
 &\le
 \|(I-B_{ij})P_i\psi\|\,\|(I-B_{ij})Q_j\psi\|
 +\|B_{ij}P_i\psi\|\,\|B_{ij}Q_j\psi\|\\
 &\le\sqrt p\,(\sqrt{a_{ij}}+\sqrt{c_{ij}})
 \le\sqrt{2p\ell}.
 \end{aligned}
\]
Therefore \eqref{eq:n2-near-endpoint} implies
\begin{equation}\label{eq:n2-T2}
 \begin{aligned}
 \langle T^2\rangle
 &=1-4p+2\operatorname{Re}\langle RC\rangle\\
 &\le1-4p+8\sqrt{2p\ell}\\
 &\le6\varepsilon+8\sqrt{\tfrac32\varepsilon+18\varepsilon^2}.
 \end{aligned}
\end{equation}
For the remaining step, $[T,D]=0$ and $0\le D\le I$ imply $TD\le T_+$, where
$T_+=(T+|T|)/2$. Since $\langle T\rangle=4p-1\le4\ell$,
\[
 g+4\ell=\langle TD\rangle
 \le\frac{\langle T\rangle+\langle|T|\rangle}{2}
 \le2\ell+\frac12\sqrt{\langle T^2\rangle}.
\]
Thus $2g+4\ell\le\sqrt{\langle T^2\rangle}$. Under the present assumption $g\ge b>0$, squaring is legitimate and yields
\[
 4b^2\le4g^2\le\langle T^2\rangle .
\]
The comparison with \eqref{eq:n2-T2} is exact. With
\[
 L=4b^2-6\varepsilon=\frac{16642057}{150994944}>0
\]
one has
\[
 L^2-64\big(\tfrac32\varepsilon+18\varepsilon^2\big)
 =\frac{9385356746833}{22799473113563136}>0.
\]
Consequently $4b^2>6\varepsilon+
8\sqrt{\tfrac32\varepsilon+18\varepsilon^2}$, a contradiction.
Since the constrained commuting maximum is attained, it too is strictly below $b$.
At no point is commutation between Bob's settings $D$ and $B_{ij}$ assumed.
\end{proof}

\subsubsection{The grid tables for $n\ge3$}
Use unnormalized units and write
\[
 M=n-1,\qquad x=1/(2n-3),\qquad b_0=Mx,\qquad N=2n+n^2x .
\]
Our target has score $1$ before division by $N$. The template
$X(L,c,z)$ has all active cells $L$, each nonzero axis cell $c$ and
corner $z$. For $B_{kl}$ the template $Y(L,c,z,s)$ assigns full cell
mass on row $k$ except column $l$, zero on column $l$ except row $k$,
half on the remaining active cells (including $(k,l)$),
$s$ at ordinary $(i,0)$, $c-s$ at ordinary $(0,j)$, and $z/2$ at the corner.
Ordinary here excludes row $k$ and column $l$.
Use $X(x,1,0)$ and $Y(x,1,0,b_0/2)$ for deletion of $D$.
This specifies all grid statistics. Prescribe $D$ mass $N-1$
containing all active Alice events. Then
$\langle TD\rangle=1+n^2x$ and each grid loss is $x$.

To delete $B_{ab}$ add one unit at $(a,b),(0,0)$ and subtract one
at $(a,0),(0,b)$ in $X(x,1,0)$. Give $D$ full mass except at $(0,0)$.
For each retained $(k,l)$ keep the full row and zero column rules and
set $Y_{kl}=x/2$ (cell notation). Use the following assignments in the
remaining active rectangle $i\ne k,j\ne l$.
\begin{itemize}
\item If $k=a$, use zero in column $b$ and $x/2$ elsewhere.
Use $1-Mx/2$ at the corner.
\item If $l=b$, transpose the preceding rule with labels exchanged
and complement the whole table relative to the modified $X$.
\item If $k\ne a,l\ne b$, use $b_{\rm mass}=Mx$ at $(a,b)$,
zero in the rest of row $a$, $x$ in the rest of column $b$ and
$x/2$ elsewhere. Use $1/2$ at the corner.
\end{itemize}
In these rules the column label $b$ is independent of the scalar $Mx$.
Complete the ordinary axes to the original row and column sums.
Explicitly the remaining row targets are $Mx$ and the remaining column
targets are $1$ after subtracting the mass already assigned in
row $k$. When $k=a$ the target in column $b$ is zero because row
$k$ carries one additional unit there.
In the first case the ordinary row axes then have $(M+1)x/2$,
and the ordinary column axes have $1-Mx/2$ apart from the empty axis.
In the second case the row axis at $a$ is empty, the other ordinary
row axes have $Mx/2$, the ordinary column axes have $1-(M+1)x/2$,
and the corner has $Mx/2$.
In the third case the two removed axes get zero, with $(M-1)x/2$
and $1-(M-1)x/2$ on the other ordinary row and column axes.
These are within capacity. Summing with the stated corner entries
also gives the original default marginals. This proves locality for
every deletion.

\subsubsection{Quantum realization of the same marginals}
Use the standard and Fourier bases from the proof of Theorem~\ref{first}, $D=I$ and effects
$B_{kl}=[I+\lambda(P_k-Q_l)^{\mathsf T}]/2$, $\lambda=1+1/(2n)$.
These are effects since $\lambda^2h^2<1$.
Scale the behavior by $2n/(n-1)$. Its pairwise marginals agree with the
formal signed tables
\[
 X(L,c,-1),\quad Y(L,c,-1,s),\qquad
 L=\frac{n+1}{n^2(n-1)},\quad c=\frac1n,\quad
 s=\frac{n-2}{2n(n-1)}
\]
and $D$ always yes. In fact $nL+c=2/(n-1)$,
$nc-1=0$. The ordinary active rows have yes mass
$ML/2+s$ and row $k$ has yes mass $(n-1/2)L+c$.
Substituting the parameters gives $(1+\lambda(\delta_{ik}-1/n))/(n-1)$
in row $i$, as in the trace formula. The columns are complementary, and default
marginals vanish. Add the actual local model
$X(x-L,1-c,1)$ with $Y(x-L,1-c,1,b_0/2-s)$
and $D$ yes off the corner only. Here $x\ge L$ by cross multiplication,
$0\le b_0/2-s\le1-c$ since $1/2\le b_0\le1$ and $0\le s\le1/(2n)$.
The resulting sum divided by $N$ is a convex mixture with the required
marginals. Negative masses were used solely to compare two lists of
probabilities. Since $1/N=\gamma_n$, this proves the assertion for $n\ge3$.

\section{Joining strategies over a common algebra}\label{sec:glue}

The deletion models in Section~\ref{sec:settings} illustrate a
compatibility constraint. One law on Alice's strings must serve
all retained Bob inputs. We now exchange the roles of the parties
and split Alice's measurements into two blocks. In the commuting
model the relevant datum is a state on Bob's measurement algebra.
The observed Bob marginals alone do not specify that state.
The common-state condition is an instance of the extension principle for
amalgamated free products \cite[Theorem~3.2]{DK}. Related uses of amalgamation in
sparse noncommutative optimization appear in \cite{KMP}.
Here the direct construction also gives a dual problem in one polynomial
and an explicit dimension bound for each truncation with at most two
Alice inputs per block.

In this section all measurements are binary. Split Alice's inputs into disjoint nonempty sets $S,T$. Write a real Bell element $F=F_S+F_T$ by assigning each Alice row to its block and distributing the constant and Bob marginals in any fixed way. Let $\mathcal B$ be the universal unital $C^*$-algebra of Bob's $n$ reflections. Write $V(G)$ for the maximum expectation in the commuting model for the inputs of $G$. This notation also applies to expressions containing same-party words.

\begin{proposition}\label{prop:match}
With $h$ ranging over self-adjoint polynomials in Bob's generators,
\begin{equation}\label{eq:transfer}
 V(F)=\inf_h\{ V(F_S+h)+V(F_T-h)\}.
\end{equation}
Real coefficients suffice. If both blocks have at most two inputs, the degree-$d$ truncation of the right side requires only finite-dimensional optimizations. Each block value can be evaluated with Alice dimension at most two and Bob dimension at most
\[
 2\left(1+n\sum_{j=0}^{m-1}(n-1)^j\right),
 \qquad m=\left\lceil \max\{d,2\}/2\right\rceil ,
\]
where the term for $j=0$ is one, including when $n=1$.
\end{proposition}
\begin{proof}
A full strategy gives a pair of block states whose restrictions to $\mathcal B$ coincide. Conversely take two such states and their cyclic representations. In each representation the closed orbit of the state vector under $\mathcal B$ reduces Bob's algebra. Equality of the restrictions identifies the two orbits by an isometry sending $b\psi_S$ to $b\psi_T$ for every $b\in\mathcal B$. Denote this common subspace by $\mathcal K$ and the two complements by $\mathcal H_S,\mathcal H_T$.

On $\mathcal K\oplus\mathcal H_S\oplus\mathcal H_T$ use the three corresponding Bob representations. The reflection for an Alice input in $S$ acts as before on $\mathcal K\oplus\mathcal H_S$ and as the identity on $\mathcal H_T$. Make the analogous choice for $T$. Every cross-party commutator vanishes. The common vector in $\mathcal K$ recovers both states. No relation between the two Alice blocks is imposed.

To see the dual assertion, first match the expectations of a finite real basis of Hermitian Bob words through degree $d$ (including the imaginary skew parts). For all pairs of block states form the vector of differences of these expectations, together with the sum of the two scores. The resulting set $C$ is compact and convex. Write $b_d$ for the maximum score at difference zero. For $c>b_d$, strictly separate $(0,c)$ from $C$. The coefficient on the score is positive by comparison with $(0,b_d)$, so normalize it to one. The other coefficients specify a polynomial $h$ with block sum strictly below $c$. The converse inequality follows by evaluating on a matched pair. Thus $b_d$ is the degree-$d$ infimum. Compactness of the nested constrained sets gives convergence to the fully matched maximum, since polynomials separate states. Finally the cost is convex in $h$ and invariant under coefficient conjugation for real $F$. Averaging with the conjugate gives the real assertion without imposing any reality condition on the competing states.

For the dimension bound, in a two-input block let $U=A_1A_2$. The central parameter $(U+U^*)/2$ commutes with Bob as well as Alice. On an interior fiber with parameter $c$, $A_1$ and $(A_2-cA_1)/\sqrt{1-c^2}$ are anticommuting reflections, generating $M_2$ with multiplicity. At $c=\pm1$ the identity $(A_2-cA_1)^2=0$ gives $A_2=cA_1$.
Splitting once more over the signs of $A_1$ leaves one-dimensional
Alice representations. The universal algebra is separable, so the cyclic
representation is separable. In its direct integral over the central
parameter, the score is an average of fiber scores, with Bob acting
on the multiplicity space in each fiber. The single-input case follows by splitting into signs.

On one fiber write the state with at most two component vectors on Bob. Let $\mathcal K_j$ be the span of words of length at most $j$ on these components. For every Bob generator $B$ the space $\mathcal K_{m-1}+B\mathcal K_{m-1}$ reduces $B$ and lies in $\mathcal K_m$. Keep this restriction and use the identity on its complement in $\mathcal K_m$. Each word of length at most $m$ still acts correctly on the two vectors, hence all matrix elements through length $2m$ are preserved by splitting a word into two parts. Counting reduced words gives the stated bound. Compactness at that bound gives a maximum.
\end{proof}

For fixed $d$ the infimum is attained. In fact its cost is at least
\[
 \max\operatorname{spec}(h)-\min\operatorname{spec}(h)
       -\|F_S\|-\|F_T\|,
\]
by choosing each Bob state independently and using deterministic Alice answers. Spectral diameter is a norm modulo constants on the real space of self-adjoint elements of degree at most $d$, with universal identities already identified. This space is finite dimensional and the cost is continuous. Thus, for algebraic coefficients and two inputs per block, each truncated optimum is a real algebraic number that can in principle be computed by real quantifier elimination.

\subsection{An exact moment test within each block}
Consider a block with at most two Alice inputs, adding an unused
input for a singleton. For a fixed transfer polynomial, decompose
the pair of Alice projections into subspaces of dimension at most
two, or their direct integral \cite{halmos}. The one-dimensional
characters embed at the endpoints. In suitable bases the
reflections have the form
\[
 A_1=\begin{pmatrix}0&1\\1&0\end{pmatrix},\qquad
 A_2=\begin{pmatrix}0&z\\\bar z&0\end{pmatrix},\qquad |z|=1.
\]
Their half-anticommutator is $(\operatorname{Re}z)I$, and the endpoint characters occur at $z=\pm1$. For a fixed $z$, the block objective is a linear function of the Gram matrix of $w\xi_i$, where $i=1,2$ indexes the two component vectors and $w$ runs through reduced Bob words of length at most $m$. Require a complex Hermitian positive semidefinite matrix, with the two empty-word diagonal entries summing to one. Identify entries with the same ordered component indices and the same reduced product $u^*v$.

These conditions suffice. Take vectors $v_{i,w}$ realizing the Gram matrix. For each letter $j$, simultaneously swap
\[
 v_{i,w}\longleftrightarrow v_{i,\mathrm{red}(jw)},\qquad |w|\le m-1.
\]
Every inner product within this doubled list is preserved, since multiplying both words on the left by the same letter leaves their reduced product unchanged. The swap therefore defines an isometric involution on the span, including when there are dependencies. Extend it by the identity elsewhere. By induction these reflections realize all word vectors and hence the entire Gram matrix. This gives an exact semidefinite program for each fixed phase. A certificate for a uniform upper bound still has to cover the whole circle.

\subsection{A quantitative obstruction to joining}
Let a nonsignalling binary table $p$ have commuting realizations on each of the two blocks. They need not be compatible. Write $\sigma,\tau$ for their states on the universal Bob algebra and put $t=\|\sigma-\tau\|/2$. In event coordinates let $c_0$ be the constant of $F$, let $r_j$ be its Bob marginal coefficients and write $b_0=c_0+\sum_j\min(0,r_j)$.

\begin{proposition}\label{prop:distance}
If $F(p)>U\ge V(F)$ and $U>b_0$, every pair of such realizations satisfies
\[
 \|\sigma-\tau\|\ \ge\ \frac{2(F(p)-U)}{U-b_0}.
\]
\end{proposition}
\begin{proof}
Since $\sigma-\tau$ vanishes on the identity, each part of its Jordan decomposition has mass $t$. Thus
$\nu=\sigma+(\tau-\sigma)_+=\tau+(\tau-\sigma)_-$
dominates both restrictions and has mass $1+t$. For each Alice input $x$ let $\alpha_x(b)$ be the expectation of her designated effect times $b$ in its block. Commutation implies $0\le\alpha_x\le\nu$. In the GNS representation of $\nu/(1+t)$ with vector $\xi$, the form
\[
 (b\xi,a\xi)\longmapsto \alpha_x(b^*a)/(1+t)
\]
is positive and bounded by the Hilbert space inner product as a quadratic form. Its representing effect commutes with Bob, since moving any left multiplier to the other side takes its adjoint. These effects realize all Alice rows together. Before normalization their contributions, including the joint terms, are unchanged. The Bob marginal contribution changes by at least $t\sum_j\min(0,r_j)$ because the added positive functional has mass $t$ and the old Bob marginal probabilities coincide. Thus the new score is at least $(F(p)+tb_0)/(1+t)$. Comparing with $U$ proves the result.
\end{proof}

The terms $h$ and $-h$ in \eqref{eq:transfer} cancel in the universal
algebra. For blocks with at most two Alice inputs, each fixed degree
has a finite-dimensional optimization and each fixed phase has an exact
Gram description. Whether a finite degree suffices for the full experiment remains a separate question.

The truncation in Proposition~\ref{prop:match} limits the degree of
the polynomial exchanged between the blocks. The
Navascu\'es--Pironio--Ac\'in (NPA) hierarchy \cite{NPA} instead
truncates a joint moment matrix. For doubly tilted CHSH, Pakhunov
\cite{pakhunov} finds an interval near the critical tilt on which a
given NPA level overestimates the value. The interval depends on the
level. This result alone does not exclude finite convergence at any
particular noncritical tilt. Wang \cite{Wang} proves a degree separation
between ordinary and one-party-conditioned sum-of-squares certificates.
In \eqref{eq:transfer}, for each polynomial $h$ of the prescribed degree
we still optimize both block values exactly.

\section{Binary facets that self-test entangled qubit pairs}\label{sec:finite}

We construct a Bell functional whose equality conditions force a
Clifford representation. Each pair of Bob inputs gives a bound
quadratic in a signed sum of Alice observables. Choosing the sums as
the rows of a matrix with orthogonal columns cancels the mixed terms.
A system of triangles then forces pairs of Clifford generators on the
support of the state.

Dimension witnesses based on dichotomic observables and Clifford
representations have a long history \cite{Slofstra,PVClifford,VP,PV}.
Row orthogonality and spanning conditions have been used to deduce
anticommutation from equality in a Bell bound
\cite{MKB,Konderak,Sasmal}. Vol\v{c}i\v{c} \cite{Volcic} showed that four
binary measurements per party suffice to self-test every maximally
entangled state. Our question concerns inequalities that also define
facets of the full local polytope. The construction uses marginal terms
on both sides. Its facet proof exploits the freedom in Bob's answer on
a tie, as in \cite[Proposition~4]{zg}.

\begin{theorem}\label{thm:main}
Put \(e=r(2r-3)\) and \(d=2^r\), with \(r\ge3\). Every choice of the orders and orientations in Section~\ref{sec:rows} gives a facet with \(N=3r(r-1)\) Alice and \(M=7e\) Bob settings. Its local and unrestricted quantum maxima are
\[
 L(F)=11e,\qquad Q_{\rm fin}(F)=Q_{\rm sp}(F)=Q_{\rm com}(F)=13e.
\]
In the integer probability normalization \(J=(F-7e)/4\) the maxima are \(e\) and \(3e/2\). Every optimal complex spatial realization is equivalent on its local supports to the realization of Section~\ref{sec:strategy} tensored with unused systems. In particular the minimum Schmidt rank for complex pure strategies is \(d\). The minimum real Schmidt rank is
\[
 d_{\R}=
 \begin{cases}
 d,& r\equiv0,1\pmod4,\\
 2d,& r\equiv2,3\pmod4.
 \end{cases}
\]
In each field the same minimum holds for local dimension on either side. The conclusions hold for arbitrary binary effects.
\end{theorem}

\subsection{Settings and coefficients}\label{sec:rows}

\paragraph{Groups.}
Use \(r\) labeled groups. Each group has core sites \(A,B,C_1,\ldots,C_{r-2}\), all Alice measurements. The core edges are
\[
 AB,\quad AC_j,\quad C_j B\qquad(1\le j\le r-2).
\]
For every core edge \(xy\) introduce a distinct additional Alice site \(L_{xy}=L_{yx}\). Mark the three sites \(x,y,L_{xy}\) as a triangle. The marked edges are the three unordered pairs in a marked triangle, including its core edge. Each marked edge belongs to exactly one mark. There are \(e\) marks and \(3e\) marked edges. Each group contains \(r+2r-3=3r-3\) sites.

\paragraph{Cycles.}
For a group put
\[
 P_0=(A,B),\qquad P_j=(A,C_j,B)\quad(1\le j\le r-2),
\]
and form \(Q_j\) by subdividing every edge of \(P_j\) with its own additional site. Use indices modulo \(r-1\). Cycle \(q\) follows \(P_q\) forward and \(Q_{q+1}\) backward, with shared endpoints written once. Rotate this oriented cycle to start at \(B\) for \(q=0\) and \(A\) otherwise. Its length is five for \(q=0\), four for \(q=r-2\), and six for each intermediate index. Each is simple. Together these cycles use every marked edge once, since the paths \(P_j\) partition the core edges and the paths \(Q_j\) partition the other edges.

\paragraph{Pairing.}
At each group choose a linear ordering of the other \(r-1\) groups, assigning the neighbor in position \(q=0,\ldots,r-2\) to cycle \(q\). Independently orient the complete graph on the groups as a tournament. For a directed pair use \(X\) for the winning group and \(Y\) for the losing group. Denote their mutually assigned cycles by \(X_0,\ldots,X_{a-1}\) and \(Y_0,\ldots,Y_{b-1}\), with indices read modulo their lengths. Starting at \((X_0,Y_0)\), advance one coordinate at a time according to the word
\[
                  X\,X\,Y\,X\,X\,Y^{b-1}\,X^{a-4}.
\]
A step from \(x\) to \(y\) holding the other coordinate at \(z\) produces the moving row \(S=x-y+z\). Here and below we also use the name of a site for its sign or observable. The path closes after \(a+b\) steps. The pre-step positions, written using indices, are
\[
 (0,0),(1,0),(2,0),(2,1),(3,1),\quad
 (4\bmod a,j)_{j=1}^{b-1},\quad(i,0)_{i=4}^{a-1}.
\]
The last list is empty when \(a=4\). All these positions are distinct. Positions for different pairs use different pairs of groups. Every cycle is used in one pairing, so there are \(3e\) moving rows.

\paragraph{Functional.}
Every row gets its own Bob settings. For each moving row use two settings \(B_-,B_+\), and for each marked sum \(R=x+y+L_{xy}\) use one setting \(B_*\). Within operator sums, a scalar stands for that multiple of the identity. Define
\begin{align}
 H_2(S)&=(S-1)B_-+(S+1)B_+ ,\qquad
 G(R)=R+(R-1)B_* ,\nonumber\\
 F&=\sum_{\rm moves}H_2(S)+\sum_{\rm marks}G(R).                  \label{eq:F}
\end{align}
The measurement \(B_*\) is the remaining setting after replacing \(B_+\) in \(H_2(R)\) by \(I\) and subtracting one. All marked rows are treated this way. Each Bob setting has three joint coefficients, each of magnitude one. Every Alice site has positive marginal coefficient equal to its number of incident marks, and Bob's marginal coefficients are \(\pm1\).

To recover probability coefficients let \(a_i,b_j,c_{ij}\) be the coefficients of the Alice singles, Bob singles and joint terms in \(F\). Use plus probabilities \(p_i,q_j,p_{ij}\) for the marginals and joint outcome. Expansion gives
\[
 J=\sum_{ij}c_{ij}p_{ij}
 +\frac12\sum_i\left(a_i-\sum_j c_{ij}\right)p_i
 +\frac12\sum_j\left(b_j-\sum_i c_{ij}\right)q_j .
\]
All these coefficients are integers. A moving row contributes twice the same signed incidence to the joint row sums on Alice, and each mark contributes its incidence also to the Alice marginal. Bob joint sums are odd. The constant in \(F-4J\) is the score at all signs negative, namely \(2(3e)+e=7e\).

\paragraph{Cancellation.}
Let \(C=(c_{\tau i})\) be the signed incidence matrix with one row per \(S\) and one per \(R\), and columns indexed by Alice sites. Its columns are orthogonal. A marked edge has sign product \(+1\) in its mark and \(-1\) in its move. The cross-group edge at a position has sign product \(-1\) in the incoming step and \(+1\) in the outgoing step. No other pairs occur. Consequently for any Alice reflections,
\begin{equation}
 \sum_{\rm moves} S^2+\sum_{\rm marks} R^2=12eI.                 \label{eq:sum}
\end{equation}
This cancels both orders of every mixed product.

\subsection{The classical face}

At a deterministic Alice assignment a moving row has maximum \((3+S^2)/2\), since \(S\in\{\pm1,\pm3\}\). A mark has maximum \(R+|R-1|\le(1+R^2)/2\), with equality except at \(R=-3\). The sum of the caps is \(11e\) by \eqref{eq:sum}. All positive Alice signs attain it with appropriate Bob answers. Thus the saturable Alice assignments are exactly those with no all-negative mark. Given such an assignment, Bob independently maximizes every term, with either answer allowed on ties.

\begin{lemma}\label{lem:facet-span}
The equality in the local bound has codimension one in the full local polytope.
\end{lemma}
\begin{proof}
Write an affine expression vanishing on the tight vertices as an affine Alice part plus one affine Alice coefficient times each Bob sign. On the tie of any Bob setting that coefficient must vanish by varying its free answer.

For the tie \(x-y+z=\pm1\) the three assignments of the signed letters with the prescribed sum are affinely independent. Extend them with all exterior sites positive. They are allowed, since a moving triple includes two groups and therefore cannot be a mark. For sum \(+1\) the local assignment \(x=y=z=1\) has no negatives. For sum \(-1\) use \(x=-1,y=z=1\). For a marked tie \(R=1\), the three local assignments have one negative each. Thus in either kind of tie there is an extension in which any one exterior site can also be flipped separately. Two negatives never violate a mark. These extensions show that the affine span of each allowed tie is its entire defining hyperplane. Its vanishing coefficient is therefore proportional to the corresponding pencil \(S-1,S+1\) or \(R-1\).

On substituting optimal Bob answers we obtain a vanishing relation among an affine Alice function and the absolute values of those pencils. The identities for \(\epsilon=\pm1\) are
\[
 |x-y+z+\epsilon|
 =\frac{3-xy+xz-yz+\epsilon(x-y+z+xyz)}2,
 \qquad
 |R-1|=2+xy+xw+yw-R
\]
where \(R=x+y+w\) and the second equality holds on the allowed assignments. A moving triple occurs only once, since its two sites from the same group determine a unique moving edge. All eight assignments on this triple extend with exterior sites positive. Take the third mixed difference on it, equivalently the signed sum with weight \(xyz\) over these eight assignments. This forces the multipliers on the two absolute values of that row to coincide.

The remaining multilinear relation has degree at most two. Evaluation on assignments with at most two negatives makes every coefficient vanish, as is immediate in the indicators of a negative sign. At each cross-group position the two opposite quadratic contributions now equate the weights of the incoming and outgoing steps. Thus each paired walk has a single weight. For each marked edge the negative moving coefficient and the positive mark coefficient give equality of the moving and mark weights.

Within any group, a core edge of \(P_q\) and its two associated edges in \(Q_q\) connect cycle \(q\) to cycle \(q-1\). The cycles of the group therefore have equal weights. The complete graph on the groups is connected, so all weights agree. Subtract the common multiple of \(F-11e\). The remaining affine function vanishes on the all-positive assignment and all one-site flips, hence identically. This proves uniqueness of the affine equation. The augmented deterministic coordinates are independent characters on the unrestricted sign cube, so the affine hull has dimension \(N+M+NM\).
\end{proof}

\subsection{Quantum bound and attainment}\label{sec:strategy}

For arbitrary binary effects use the Hermitian contractions given by the differences of the two effects. The local dilation of Section~\ref{sec:setup} preserves all observed terms, so it suffices to prove the bound for reflections.

By the spectral theorem and commutation across parties,
\begin{align}
 H_2(S)&\preceq|S-1|+|S+1|\preceq2I+S^2/2,\\
 G(R)&\preceq R+|R-1|\preceq I+R^2/2.
\end{align}
The scalar gaps in the two quadratic bounds are respectively
$\tfrac12\dist(s,\{-2,0,2\})^2$ and
$\tfrac12\dist(s,\{0,2\})^2$, evaluated at the corresponding spectral parameter $s$. Summing and applying \eqref{eq:sum} gives \(F\preceq13eI\).

Use \(2r\) pairwise anticommuting reflections \(\Gamma_i\) on \(\C^d\). With the usual Pauli matrices \(X,Y,Z\) a choice is
\[
 \Gamma_{2j-1}=Z^{\otimes(j-1)}\otimes X\otimes I^{\otimes(r-j)},
 \qquad
 \Gamma_{2j}=Z^{\otimes(j-1)}\otimes Y\otimes I^{\otimes(r-j)}
 \quad(1\le j\le r).
\]
For group \(j\), write \(U=\Gamma_{2j-1},V=\Gamma_{2j}\). Give the three core colors \(A,B,C_\ell\) the respective observables
\begin{equation}
 U,\qquad (-U+\sqrt3 V)/2,\qquad (-U-\sqrt3 V)/2.                  \label{eq:trine}
\end{equation}
Every additional site takes the third color missing from its core edge. These are reflections. Every marked sum vanishes. A difference on a moving edge squares to \(3I\) and anticommutes with the held site, hence \(S^2=4I\). On Bob use \(B_-=B_+=(S/2)^{\mathsf T}\) per move and \(B_*=-I\) per mark. On the state
\[
 |\Phi_d\rangle=d^{-1/2}\sum_{j=1}^d |j\rangle|j\rangle
\]
each move attains four and each mark one by the transpose identity. Thus the commuting upper bound is attained in finite dimension. Coincident observables for different labels are allowed.

\subsection{Equality forces the entire Clifford system}\label{sec:force}

We first work with a commuting realization and a unit vector \(\psi\) of exact saturation. A state on an operator algebra may be represented this way by its cyclic representation. In the spatial case one may purify, adding a system on which all measurements act trivially.

\subsubsection{Mirrors and a faithful trace}

For a row \(T=S\) or \(R\), denote by \(U,V\) respectively \(B_+,-B_-\) on a move, and \(I,-B_*\) on a mark. Put \(D=U+V,\ M_\tau=U-V\), abbreviated \(M'\) within the next identity. The row before subtracting the fixed constant is \(D+TM'\). From \(\ac{D}{M'}=0\) and \(D^2+(M')^2=4I\) one gets
\begin{align}
 4(2I+T^2/2-D-TM')
 &=(T-M')^2+(2I-D-TM'/2)^2+(TD/2)^2 .                       \label{eq:sos}
\end{align}
The fixed constant for a mark is one on both sides of the cap, so the same gap applies. Each gap has zero expectation at equality. Thus \(T\psi=M_\tau\psi\). By orthogonality of the incidence columns each Alice letter \(A_i\) has a Hermitian Bob mirror
\[
 Z_i=\frac{\sum_\tau c_{\tau i} M_\tau}{\sum_\tau c_{\tau i}^2},
 \qquad A_i\psi=Z_i\psi .
\]
Here \(A_i\) ranges over all Alice sites. The denominators are positive.

Let \(\mathcal K\) be the closed span of vectors obtained from \(\psi\) by Bob's algebra. The mirror identities show that \(\mathcal K\) reduces each Alice letter. On the restricted Alice algebra the vector state \(\tau\) is faithful, since \(T\psi=0\) for an Alice operator implies it annihilates the dense Bob orbit. It is tracial, since passing a first Alice letter from the bra to its Bob mirror, commuting it to the right, and returning it to Alice moves that letter to the end. We use the resulting trace on the norm-closed Alice algebra. In particular the spectral gaps of Section~\ref{sec:strategy} now give the operator identities on \(\mathcal K\)
\begin{equation}
 S^3=4S,\qquad R=2P\quad\text{for a projection \(P\) depending on the mark}.    \label{eq:contacts}
\end{equation}
Only Alice identities have been promoted to operator identities in this step.

\subsubsection{Eliminating the second marked contact}

\begin{lemma}\label{lem:simultaneous}
On \(\mathcal K\), every mark satisfies \(R=0\) and every move satisfies \(S^2=4I\).
\end{lemma}
\begin{proof}
For each moving edge with endpoints \(x,y\), let \(w\) be the third site of its mark, which may itself be a core site. Set
\[
 H=x+y=2P-w,\qquad D_0=x-y,\qquad S=D_0+z .
\]
We have \(H\ge-I,\ \ac{D_0}{H}=0,\ D_0^2+H^2=4I\). The anticommutation maps the spectral subspace \(H>1\) by \(D_0\) into \(H<-1\), which is zero. Thus $D_0$ vanishes on that subspace, and $H^2=4I$ there
forces $H=2I$. Conversely a kernel vector of \(D_0\) has \(H^2=4I\) and must have \(H=2I\). Hence the projection \(E\) onto \(\ker D_0\) belongs to the Alice algebra, since \(E=(H^2-I)_+/3\), and
\[
 H^2-I\preceq 3E .
\]
Since \(SE=zE\), \(ES^2E=E\). Since \(4I-S^2\) is positive by \eqref{eq:contacts}, traciality gives
\begin{equation}
 \tau(H^2-I)\le 3\tau(E)=\tau\big(E(4I-S^2)E\big)\le \tau(4I-S^2).
\end{equation}
Summing the left operators \(H^2-I\) on the three edges of a mark gives \(R^2\). Equation~\eqref{eq:sum} and the number \(3e\) of moves show that the sums of the two endpoints agree. Every inequality is therefore an equality. In particular faithfulness yields \(H^2-I=3E\) for each edge.

But \(H^2-I=4P-2(Pw+wP)\). The compression of this positive operator to \(I-P\) is zero. Its off-diagonal corners vanish as well, giving \(Pw(I-P)=0\) and therefore \([P,w]=0\). The spectrum of \(2P-w\) is now contained in \(\{-1,1,3\}\). Its norm is at most two, so \(E=0\) and \(H^2=I\). Summing on each mark yields \(R^2=0\). The positive operators \(4I-S^2\) sum to zero by \eqref{eq:sum}, proving the other assertion.
\end{proof}

\subsubsection{Recovering the axes}

Any two sites of a mark now have anticommutator \(-I\), by squaring their sum, which equals the negative of the third site before squaring. In each group the three core sites \(A,B,C_j\) have this property pairwise, since all three core edges have marks. Thus \((A+B+C_j)^2=0\), and all \(C_j\) coincide with \(-A-B\). All other sites are also determined. In particular
\[
 U=A,\qquad V=(A+2B)/\sqrt3
\]
are anticommuting reflections, and the three colors are exactly \eqref{eq:trine}. Any two distinct colors span their two-dimensional real linear space.

Every move satisfies \(\ac{x-y}{z}=0\) by the lemma and \((x-y)^2=3I\). The first three sites of the cycle in the winning group have distinct colors. For \(q=0\) they are \(B,L_{BC_1},C_1\), of colors \(B,A,C\). Otherwise they are \(A,C_q,B\). The first two differences therefore span the winning plane. The first two moves show that \(Y_0\) anticommutes with this plane. The next move gives \(\ac{X_2}{Y_0-Y_1}=0\), hence \(\ac{X_2}{Y_1}=0\). The fourth move gives \(\ac{X_2-X_3}{Y_1}=0\), hence \(\ac{X_3}{Y_1}=0\). Adjacent sites have distinct colors, so \(X_2,X_3\) span the winning plane and \(Y_0,Y_1\) the losing plane. The two planes mutually anticommute. This works for every pair of groups. We have recovered \(2r\) pairwise anticommuting reflections with the prescribed labels.

\subsection{Uniqueness and dimension}

\paragraph{The complex representation.}
The universal complex unital algebra generated by \(2r\) anticommuting self-adjoint involutions is \(M_d(\C)\). Indeed ordered square-free monomials span it, giving a dimension bound \(2^{2r}=d^2\). The Pauli strings of Section~\ref{sec:strategy} generate every matrix, since consecutive pairs give the individual \(Z\)'s up to a scalar and one can then remove the prefixes to get all the single-qubit \(X,Y\)'s. Hence the bound is sharp. Every unital star representation is a copy of this one with multiplicity, by the action of the matrix units. In particular there is no choice of a second inequivalent complex irreducible representation.

On a move \(M_\tau\psi=S\psi\) implies \(M_\tau^2\psi=S^2\psi=4\psi\). Thus \(D\psi=0\) in \eqref{eq:sos}, so both \(B_\pm\psi=(S/2)\psi\). On marks \(M_\tau\psi=0\) gives \(B_*\psi=-\psi\). These formulae also show uniqueness of the commuting correlation. Move each Bob letter on the ket to its Alice counterpart in reverse product order. The joint expectation becomes an Alice trace, and \(M_d(\C)\) has just the normalized tracial state. This argument concerns the state and its moments. No behavior of the observables outside the generated subspace is prescribed.

\paragraph{Spatial self-test.}
Consider a pure state on Alice, Bob and an optional purifying system. Let \(\mathcal H'_A,\mathcal H'_B\) be the closures of the ranges of the two reduced density operators. The mirror identities imply that every local observable preserves its corresponding support, because its action on \(\psi\) is given by an operator on the opposite side. In detail, contracting the other systems against arbitrary vectors gives a dense spanning set of support vectors, whose images lie in the same support. The observables are Hermitian so these are reducing subspaces. A local identity annihilating \(\psi\) holds on the entire corresponding support.

All the recovered Alice relations on \(\mathcal K\) thus hold on \(\mathcal H'_A\). Take Bob mirrors for the recovered axes by the same real linear combinations of the \(Z_i\)'s as for Alice. For any word in those mirrors on \(\psi\), commutation between the parties gives the reversed word in the Alice axes. Consequently the Bob axes are themselves anticommuting reflections on \(\mathcal H'_B\). Take local unitary identifications of the two supports with \(\C^d\otimes\mathcal L_A\) and \(\C^d\otimes\mathcal L_B\) so that the two sets of axes act respectively as \(\Gamma_i\) and \(\Gamma_i^{\mathsf T}\), with identity on the multiplicities. The transpose tuple is a representation of the same defining relations, so these choices follow from the complex representation result.

In these coordinates the state satisfies
\[
 (T\otimes I)\psi=(I\otimes T^{\mathsf T})\psi
 \qquad(T\in M_d(\C))
\]
on the two displayed factors, with other identities suppressed. Indeed the assertion holds for the generators and extends by reversing words. Applying matrix units shows that the state is \(\Phi_d\) tensored with a vector on the remaining systems. All Alice observables have the prescribed colors. On Bob the equations for \(B_\pm\psi,B_*\psi\) force precisely the stated transposed observables on his support. For mixed states tracing out the purification retains the same maximally entangled factor.

For binary effects the dilation used earlier merely tensors the original state with fixed local vectors. The dilated measurements preserve these enlarged state supports, so their compressions to the original supports are reflections and satisfy the same conclusions. This proves the exact self-test, including the dimension lower bound, for all the indicated spatial models. We do not assert a rate for near-optimal strategies.

\paragraph{Real dimension.}
A finite real support of dimension \(s\), after complexification, has the same \(2r\) generators by the preceding argument, so \(s=dm\) for an integer \(m\ge1\). In the complex model let \(W\) be the product, in increasing order, of the \(r\) even generators when \(r\) is even and the \(r\) odd generators when \(r\) is odd. The odd generators are real and the even ones purely imaginary. The anticommutation rules give
\[
 W\overline{\Gamma_i}W^*=\Gamma_i,\qquad
 W\overline{W}=(-1)^{r(r-1)/2} I .
\]
Indeed the product is real in either case and conjugation by it changes the sign just on the even generators.

A real form requires a commuting conjugate-linear isometric involution. In the complex representation with multiplicity \(m\), this involution must be \((W\otimes V)K_0\) for a unitary \(V\) and coordinate conjugation \(K_0\), since the commutant of all the generators is \(I\otimes M_m(\C)\). Hence
\(V\overline V=(-1)^{r(r-1)/2}I\). A negative sign requires \(m\) even by determinants. These lower bounds are attained. For the positive sign use \(m=1,V=1\). For the negative sign take \(m=2\) and
\(V=\left(\begin{smallmatrix}0&1\\-1&0\end{smallmatrix}\right)\).
An orthonormal basis fixed by the resulting involution makes all generators real symmetric. In fact the fixed real subspace complexifies to the full space by separating fixed real and imaginary parts. Apply the attaining construction to these matrices with \(\Phi_{dm}\). The same necessity argument applies on Bob's support. For pure states its dimension and Alice's support dimension equal the Schmidt rank. This finishes the proof of Theorem~\ref{thm:main}.

\subsection{Counting inequivalent facets}\label{sec:count}
We count the choices of orders and orientations that yield different
facets. The main issue is to recover those data from the support of
the joint coefficients after all setting labels have been forgotten.
\begin{proposition}\label{prop:orbits}
For \(r\ge4\) the number of facets up to setting permutations, independent outcome flips and party exchange in the construction is
\[
 \boxed{\displaystyle
 \sum_{\substack{h\mid r\\ h\ {\rm odd}}}
 \frac{((r-1)!)^{r/h}\,2^{\binom r2/h}}{h^{\,r/h}(r/h)!}.}
\]
At $r=4,5,6$ the counts are $3456$, $67\,947\,744$ and $135\,895\,449\,625\,600$, respectively.
\end{proposition}
\begin{proof}
Consider the supports of the joint columns in sign coordinates, retaining multiplicity. They are invariant up to indices under input relabeling, output flips, additive constants and positive scaling. The two party sizes differ, so the smaller side identifies Alice even if party exchange is allowed.

Each moving support occurs twice, since the marked edge is unique in the moving list and the held site belongs to another group. Each mark support occurs once. Thus the single supports recover the marked hypergraph, whose connected components are the groups. Within a group the two high-incidence sites \(A,B\) occur in \(r-1\) marks each, the \(C_j\)'s in two and the additional sites in one. These three counts are distinct for \(r\ge4\). This identifies the edge \(AB\) without ordering its endpoints.

Each marked edge has one paired support opposite some other group. For each path \(P_q\), this opposite group is its neighbor in position \(q\). The two additional edges arising from any one of its core edges point to the neighbor in position \(q-1\), because they lie in \(Q_q\). The \(P_q\) for \(q>0\) are identified as unordered paths via their middle core sites. Thus the neighbor of \(AB\) is distinguished and the entire predecessor map on neighbors is determined. Together they recover the linear order.

For each group pair, count held sites once per distinct moving support. The \(a\) moves of the winning group hold \(Y_0,Y_1\) with multiplicities \(a-2,2\), both at least two. The \(b\) moves of the losing group hold \(X_2,X_{4\bmod a}\) with multiplicities \(1,b-1\). Those two sites are distinct even when \(a=4\). Thus the orientation is recovered as well. Conversely a permutation of groups taking all the ordered lists and orientations to one another induces an exact relabeling by keeping the internal path indices and the prescribed rotations. Equivalence therefore reduces exactly to the action of the symmetric group on the combinatorial choices.

A permutation preserving the ordered lists and fixing one group fixes every group. Applying this to powers shows that all cycles of any stabilizing permutation must have the same length \(h\). Even \(h\) is impossible, because its half-power reverses an antipodal pair of a cycle. For odd \(h\), every unordered pair has orbit size \(h\), so the number of invariant tournaments is \(2^{\binom r2/h}\). A representative group of each orbit chooses any of \((r-1)!\) lists, and all others are then determined. There are \(r!/(h^{r/h}(r/h)!)\) permutations of this type. Averaging the fixed-point counts proves the formula.
\end{proof}

\subsection{Complete cuts and triangular elimination}\label{sec:cuts}

Classical validity can be checked in probability coordinates,
as in the rearrangement argument of Qian et al.~\cite{QQ} for
Bell--Clauser--Horne inequalities. Here we use signed coordinates
to compare the facets with those obtained by triangular elimination.

On deterministic assignments let the anchor have sign \(+1\), so marginal signs are products with this anchor. Cut variables are \((1-uv)/2\) for signs \(u,v\). The completed cut model includes the within-party pair coordinates. Its full-dimensionality follows from independence of the corresponding distinct sign characters, including the constant. The two-party Bell polytope projects out the within-party pairs.

There is a direct decomposition into familiar complete-cut inequalities. For each moving row, with \(b_\pm\) the Bob signs, the classical slack satisfies
\[
 \frac{3+S^2}{2}-H_2(S)
 =\frac{(S-b_--b_+)^2-1}{2}+(1+b_-)(1-b_+).
\]
The first term is a switched pentagonal inequality, nonnegative by odd parity, and the second is a triangle inequality involving the anchor. A mark uses the same formula with \(S=R,\ b_+=1,\ b_-=B_*\). This gives just the pentagonal term on the three Alice sites, the remaining Bob setting and the anchor. For the interpretation of odd cliques see \cite{AHW}. Here the identities use ordinary deterministic signs. A product of two Bob observables need not have the same positivity. Summing gives \(11e-F\) by \eqref{eq:sum}. In particular the completed tight cut face has codimension at least \(7e\). All \(4e\) pentagonal equations and \(3e\) triangle equations hold there. Each pentagonal equation has a private joint coordinate among these equations. Once those equations are removed each triangle has a private Bob-pair coordinate, proving independence.

\begin{proposition}\label{prop:elimination}
No member of this family is a standard one-pass triangular elimination of a single complete-graph cut facet in the sense of \cite[Definition~2.1]{AIIS}, even up to relabeling, switching and adding or removing unused settings.
\end{proposition}
\begin{proof}
In that construction each nonzero edge removed within one party receives its own fresh setting of the other party with exactly two nonzero joint coefficients. No such setting occurs here. Every Bob column has three, and every Alice site moves on at least two marked edges each carrying two distinct Bob settings. If no nonzero edge is eliminated, all additional settings are inactive. The original inequality then has no within-party terms and would itself be the completed cut lift of our Bell inequality, possibly with inactive coordinates and after relabeling and switching. The independent equations above still hold in any such enlargement and exclude a facet.
\end{proof}

This separation applies in particular to the standard complete-graph enumeration in \cite[Table~1]{AIIS}. It does not exclude other projections, identifications of auxiliary variables, or different constructions from several inequalities. The slack decomposition explicitly exhibits the role of classical cut inequalities here.

\section{A spatial maximum of infinite Schmidt rank}\label{sec:phase}

Lower bounds on the entanglement needed for near-optimal play
have been obtained for linear-system games \cite{SlofstraNC,SV}
and by means of entanglement embezzlement \cite{embezzlement}.
Our construction uses the shifted pairings of Coladangelo and Stark
\cite{cs} and their binary counterpart in Beigi \cite{beigi}.
For the Coladangelo--Stark correlation, Nielsen
\cite[Sec.~2.4, Lemma~23 and Theorem~25]{nielsen} deduced an
infinite geometric tensor factor from exact identities between
multisets of Schmidt coefficients.

Here two tests related to tilted CHSH \cite{bp} share one reflection.
We first optimize two operator pencils. Their equality cases determine
which Schmidt amplitudes can be paired and which can remain unpaired.
We then estimate the error in those relations from the deficit in
the sum of the tests. This step supplies a rank bound even for
strategies that attain neither constituent optimum. For comparison, Mghirbi
\cite[Corollary~8.7]{mgh} proves a logarithmic approximation law
for finite sections of an extracted $I_{3322}$ strategy. Douglas
\cite[Theorem~6]{i2} gives the logarithmic dimension law for
$I_{3322}$ with a lower bound over unrestricted strategies.

\subsection{A probability table}
Use the Collins--Gisin convention \cite{CG} with an upper-left constant, marginals along the borders and joint probabilities in the interior. Entries correspond to a designated event on each setting. Take
\[
\begin{array}{c|rrrr}
 0&-17&0&-9&-1\\\hline
 -29&17&17&10&-10\\
 0&17&-17&0&0\\
 -10&0&0&10&10
\end{array}
\qquad J\le0 .
\]
For the first three Bob columns and all Alice rows use $(I-R)/2$ as the designated effect of observable $R$. For the last Bob column use $(I+R)/2$. Let Alice's reflections be $Z,X,Y$ and Bob's be $B_0,B_1,B_2,B_3$. Define
\[
 h(a,b;Z,L,B,B')=aZ+(Z+bI)U+LV,\quad
 U=(B+B')/2,\quad V=(B-B')/2.
\]
We use $h_1=h(7/17,0;Z,X,B_0,B_1)$ and $h_2=h(1/2,-1/5;Z,Y,B_2,B_3)$. Expansion of all entries gives
\[
 4J=34\langle h_1\rangle+20\langle h_2\rangle-78 .
\]
In a deterministic assignment, either $U$ or $V$ vanishes. Thus the separate classical bounds are $24/17$ and $3/2$. Both hold with equality for $Z=X=Y=B_0=B_1=B_2=1$ and $B_3=-1$. In particular the second summand has no quantum advantage on its own, as we prove below.

The classical inequality has a short decomposition. Write
$C_1=Z(B_0+B_1)+X(B_0-B_1)$ and
$C_2=Z(B_2+B_3)+Y(B_2-B_3)$. On deterministic signs,
\begin{align*}
 -4J={}&17(2-C_1)+9(2-C_2)+22(1-Z)\\
       &+(1-Z)(2+B_2+B_3)+(1-Y)(1+B_2)+(1+Y)(1+B_3).
\end{align*}
These are CHSH slacks \cite{CHSH} and nonnegative multiples of
event probabilities. Equality holds exactly when
$Z=1$, $C_1=2$ and $B_2=Y=-B_3$. There are eight such assignments
in a local polytope of dimension $3+4+12=19$, so the table
does not define a facet. The decomposition alone gives no sharp
quantum bound, since the two CHSH slacks need not be positive.

\begin{theorem}\label{main}
The finite-dimensional supremum, the spatial tensor-product maximum and the commuting-operator maximum of $J$ are all one. There is no finite-dimensional maximizer. With $r=4/5$, the unit vector
\[
 |\Psi\rangle=\sqrt{2/13}\sum_{j=0}^{\infty}r^{j/2}
 \big(|2j,2j\rangle+\sqrt{3/10}\,|2j+1,2j+1\rangle\big)
\]
attains the maximum. Every spatial pure maximizer has this state as a tensor factor up to local isometries. The least deficit at pure Schmidt rank at most $D$ is $\Theta(r^{D/2})$ as $D\to\infty$.
\end{theorem}

To make the relation to \cite{nielsen} explicit, relabel $2j+b$ as
$(j,b)$ on each side and regroup the tensor factors. The state becomes
\[
 \left(\sqrt{1-r}\sum_{j\ge0}r^{j/2}|j,j\rangle\right)
 \otimes\frac{|0,0\rangle+\sqrt{3/10}\,|1,1\rangle}{\sqrt{1+3/10}} .
\]
The first factor coincides with the target of
\cite[Theorem~25]{nielsen} at $\alpha=\sqrt r$. In the present
test the second factor is forced as well. We derive the pairing
relations directly from the score.

\subsection{Two small operator pencils}
By the dilation of Section~\ref{sec:setup} we may take reflections. For a pair of reflections on each side put $cI=\{Z,L\}/2$ and $m^2 I=U^2$ on a central fiber, $0\le m\le1$. These are central for this four-reflection algebra. In the fiber use
\[
 Z=\sigma_z,\qquad L=c\sigma_z+\sqrt{1-c^2}\sigma_x,\qquad
 U=m\sigma_z,\qquad V=\sqrt{1-m^2}\sigma_x
\]
with the last two acting on Bob. To justify this reduction in the commuting model, one may test positivity in irreducible representations of the algebra of the four reflections. The central elements are scalars there. Away from degenerate endpoints the normalized perpendicular parts are anticommuting reflections, hence generate a full two by two matrix algebra, with the other side in its commutant. At a degenerate endpoint the commuting signs on that side embed as summands of the same displayed matrices. This only reduces each summand individually.

For fixed $m$ the polynomial $\det(\lambda I-h)$ is affine in $c^2$. In fact with $s=\pm1$ set
\[
 d_s(\lambda)=(\lambda-sm)^2-(a+s b m)^2-1+m^2 .
\]
Then
\[
 \det(\lambda I-h)=d_+(\lambda)d_-(\lambda)
             +4c^2(m^2-a^2)(1-m^2).
\]
To see the dependence on $c$, expand
\[
 h^2=(1+a^2+b^2m^2)I+2aU+2bm^2 Z+2abZU
       +2acV+[Z,L]UV .
\]
In the Pauli basis the nonconstant terms in this expression
are orthogonal for the trace inner product. In particular
$[Z,L]UV$ has squared Hilbert--Schmidt norm
$16(1-c^2)m^2(1-m^2)$, while $2acV$ contributes
$16a^2c^2(1-m^2)$. The first three traces are
$\tr h=0$, $\tr h^2=4(1+a^2+b^2m^2)$ and
$\tr h^3=24abm^2$, independently of $c$.
Newton's identities therefore give the stated $c^2$ term from
$-\tr(h^4)/4$. At $c=0$ the two eigenspaces of
$\sigma_z\otimes\sigma_z$ give the factors $d_s$.

At $c=0$ the larger eigenvalue in parity $s$ is
$sm+\sqrt{(a+sbm)^2+1-m^2}$. Put $\lambda_1=26/17$ and $\lambda_2=3/2$. The two rows of parameters give exactly
\[
 d_s(\lambda_1)=2(13/17-sm)^2,\qquad
 d_s(\lambda_2)=(1-s\,7m/5)^2 ,
\]
respectively. Since $\lambda_i>1\ge sm$, the nonnegative
values of $d_s(\lambda_i)$ put $\lambda_i$ at or above the
larger eigenvalue in both parity sectors. At $|c|=1$ the larger eigenvalue for each Alice sign $z$ is
\[
 az+\sqrt{(z+b)^2m^2+1-m^2}.
\]
For $h_1$ this is strictly below $\lambda_1$. For $h_2$ it is bounded by $\lambda_2$, with equality precisely at $z=+1,m=0$.

For every $\lambda>\lambda_i$ the determinant is strictly positive at both endpoints in $c^2$ and therefore throughout. No eigenvalue can exceed the proposed bound. At the proposed bound the zero sets at the two endpoints are disjoint, so there are no additional interior equalities. The possibilities are
\[
\begin{array}{c|ccc}
 & c&m&\text{Alice minus/plus probability ratio}\\\hline
 h_1&0&13/17&3/10\\
 h_2\ \text{paired}&0&5/7&3/8\\
 h_2\ \text{unpaired}&\pm1&0&0
\end{array}
\]
In both paired cases the maximizing vector is unique in the displayed four-dimensional fiber. It lies in parity $+1$, has positive amplitudes and bias $(a+bm)/(\lambda_i-m)$ equal to $7/13$ and $5/11$, respectively. The unpaired line has Alice sign $+1$ and Bob's $\sigma_x$ sign equal to $c$. Combining the upper bounds gives $J\le1$.

\subsection{A strategy and exact finite truncations}
\begin{figure}[htbp]
\centering
\begin{tikzpicture}[x=1.33cm,y=1cm,thick]
\foreach \i/\j in {0/1,2/3,4/5,6/7}{
 \draw[sea] (\i,0) to[bend left=55] (\j,0);
}
\foreach \i/\j in {1/2,3/4,5/6}{
 \draw[ochre] (\i,0) to[bend right=55] (\j,0);
}
\draw[ochre,densely dashed] (7,0) to[bend right=55] (8,0);
\foreach \i in {0,2,4,6}{
 \node[draw=navy,circle,fill=navy,text=white,font=\small,minimum size=5.7mm,inner sep=0pt] at (\i,0) {\i};
}
\foreach \i in {1,3,5,7}{
 \node[draw=navy,circle,fill=white,text=navy,font=\small,minimum size=5.7mm,inner sep=0pt] at (\i,0) {\i};
}
\node at (8,0) {$\cdots$};
\node[text=sea,font=\small] at (3.5,.78) {First test \quad $c_{2j+1}/c_{2j}=\sqrt{3/10}$};
\node[text=ochre,font=\small] at (3.5,-.78) {Second test \quad $c_{2j+1}/c_{2j+2}=\sqrt{3/8}$};
\end{tikzpicture}
\caption{Matched pairs in the attaining state. The numbers label basis vectors in the displayed order, with coefficients $c_i$ before sorting. Index zero is a singleton for the second test. Two successive pair constraints give $c_{2j+2}^2/c_{2j}^2=4/5$.}
\label{fig:pairings}
\end{figure}
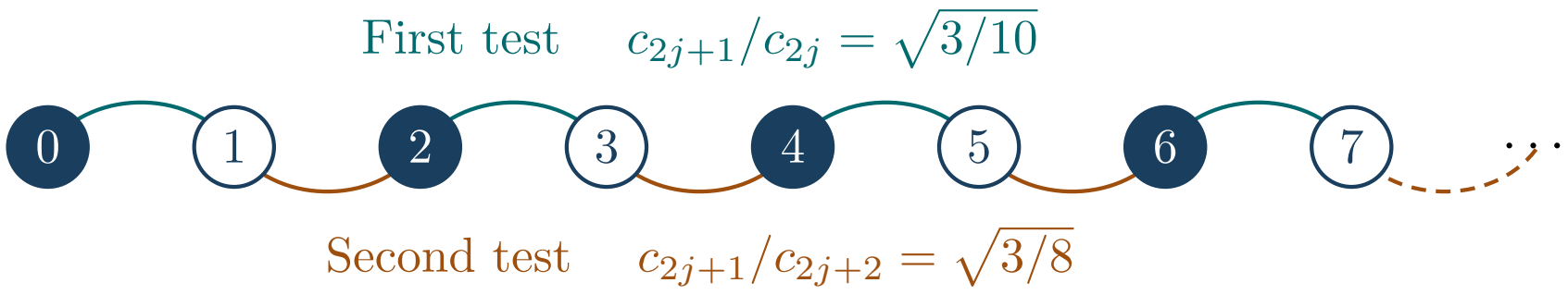

Let $Z$ be $+1$ on even indices and $-1$ on odd indices. For the first test pair $2j$ with $2j+1$, with the even index first. For the second pair $2j+2$ with $2j+1$, again with the even index first. Take $X,Y$ to swap the respective pairs, and on Bob's corresponding pairs take
\[
 B=m\sigma_z+\sqrt{1-m^2}\sigma_x,\qquad
 B'=m\sigma_z-\sqrt{1-m^2}\sigma_x
\]
at the values of $m$ above. For the leftover index zero of the second test take $Y=B_2=1,B_3=-1$. The ratios in the state are those of the table, as illustrated in Figure~\ref{fig:pairings}. Its normalization follows from $(2/13)(1+3/10)=1-r$. Each summand is saturated on every occupied block.

Truncate to indices $0,\ldots,2n-1$ and normalize by $(1-r^n)^{-1/2}$. The first test remains exact. At the last odd index of the second test take $Y=1$, $B_2=B_3=-1$, giving $h_2=7/10$. Its probability is
$(3/65)r^{n-1}/(1-r^n)$. All other terms have zero deficit, and
the coefficient of the second test in $J$ is five. Thus
\[
 1-J_{2n}=\frac{12}{65}\frac{r^{n-1}}{1-r^n}.
\]
This proves the finite supremum and the upper estimate on the least deficit.

\subsection{A contraction on Schmidt amplitudes}
We give a quantitative proof to rule out any alternative finite implementation. It is important here to use Schmidt \emph{amplitudes}, in the Euclidean norm. Write $a_+,a_-$ for the decreasing singular value lists of the two coefficient matrices obtained by projecting the state onto the two signs of $Z$ on Alice. Let $s$ be the Schmidt list of the full state. Lists are padded with zeros. Write $\oplus$ for sorted multiset union and use the distance in $\ell^2$. Put $u=\sqrt{3/10}$, $v=\sqrt{3/8}$.

\begin{lemma}\label{lists}
For a unit vector in finite dimension with deficit $\delta=1-J$, there is a nonnegative list $w$ of norm at most one such that
\begin{align*}
 \|a_--u a_+\|_2+\|s-(a_+\oplus a_-)\|_2&=O(\sqrt{\delta}),\\
 \|a_+-(w\oplus (a_-/v))\|_2&=O(\sqrt{\delta}).
\end{align*}
All constants are independent of dimension.
\end{lemma}
\begin{proof}
\noindent\textbf{Uniform replacement of a single block.}
Write $K_j(c,m)$ for the displayed four-dimensional pencil for test $j$.
Its optimal parameter sets are
\[
 {\cal O}_1=\{(0,13/17)\},\qquad
 {\cal O}_2=\{(0,5/7),(1,0),(-1,0)\}.
\]
Choose fixed small rectangular neighborhoods of these points in
$[-1,1]\times[0,1]$. For the second test choose them so that the
paired neighborhood and the union of the two unpaired neighborhoods
have disjoint projections onto \emph{both} parameter axes.
For an optimum $o$ set
\[
 d_o(c,m)^2=
 \begin{cases}
 c^2+(m-m_*)^2,&o=(0,m_*),\\
 m^2+1-c^2,&o=(1,0)\text{ or }(-1,0).
 \end{cases}
\]
The determinant at $\lambda_j$ is at least $\kappa d_o(c,m)^2$
in the corresponding neighborhood, for a constant $\kappa>0$.
At a paired point this follows from the exact double zero of the
$c=0$ factor and strict positivity of the $|c|=1$ determinant.
At an unpaired point use
\[
 \det(\lambda_2 I-K_2(\pm1,m))
       =(9m^2/25)(3-11m^2/25)
\]
and strict positivity of the $c=0$ determinant near $m=0$.
In each case affine interpolation in $c^2$ gives the stated bound.
Writing $\theta_\ell$ for the four eigenvalues of $K_j(c,m)$,
all gaps $\lambda_j-\theta_\ell$ are nonnegative and
uniformly bounded above. Dividing the determinant by a common bound
on the product of three gaps therefore gives
\[
 \lambda_j-\lambda_{\max}(K_j(c,m))
       \ge \kappa_1 d_o(c,m)^2.
\]
The constants here and below depend only on the two fixed pencils.

Let $F_o$ be the rank-one projector onto the optimal eigenline at $o$,
and $F(c,m)$ the top eigenprojector in its neighborhood.
The other three eigenvalues are separated from $\lambda_j$ by some
$g>0$, after the neighborhoods have been made smaller if necessary.
Moreover
\[
 \|F(c,m)-F_o\|^2\le Ld_o(c,m)^2.
\]
For completeness, apply $I-F_o$ to the eigenvector equation for
$K_j(c,m)$ and invert $K_j(o)-\lambda_{\max}(K_j(c,m))$ on
$\operatorname{ran}(I-F_o)$. Its inverse has uniformly bounded norm.
This bounds the angle between the two eigenlines by a constant times
$\|K_j(c,m)-K_j(o)\|$. The square of the latter norm is
$O(d_o(c,m)^2)$, including the square-root terms near $c=\pm1$.

For an arbitrary block vector $\xi$, put
$q_\xi=\langle\xi,(\lambda_j I-K_j(c,m))\xi\rangle$.
The spectral gap on $I-F(c,m)$ and the preceding bound imply
\[
 \|(I-F_o)\xi\|^2
 \le 2\|(I-F(c,m))\xi\|^2
       +2\|F(c,m)-F_o\|^2\|\xi\|^2
 \le (2/g+2L/\kappa_1)q_\xi .
\]
Outside these neighborhoods, compactness and the previously determined
equality sets give $\lambda_j I-K_j\succeq g_0I$ for some $g_0>0$.
Consequently, replacing $\xi$ by $F_o\xi$ inside a neighborhood, and
by zero outside all neighborhoods, always costs squared norm at most
$Cq_\xi$. The replacement is an orthogonal projection or zero and
does not increase the norm.

\par\noindent\textbf{Replacement of the full coefficient matrix.}
Use the two-projection decomposition \cite{halmos} for the relevant
pair of reflections on each
party, separately for each test. Alice's blocks index block rows and
Bob's blocks index block columns of the state coefficient matrix $M$.
Their parameters are $c_\alpha$ and $m_\beta$, respectively.
One-dimensional blocks may be padded with unoccupied directions.
On a character block choose the occupied vector in the specified
eigenspace of $\sigma_z$ on Alice and of the nonzero part of $U,V$
on Bob. Complete to a two-dimensional block by a zero-amplitude
direction. These embeddings intertwine $Z$ on the occupied input,
so the basis changes and paddings preserve $s,a_+,a_-$.
Apply the preceding replacement to the four-vector at every
intersection $(\alpha,\beta)$, obtaining $\widetilde M_j$.
Orthogonality of the block intersections gives
\[
 \|M-\widetilde M_j\|_{\rm F}^2
 \le C\langle\lambda_j-h_j\rangle,\qquad
 \|\widetilde M_j\|_{\rm F}\le1.
\]
Here $M$ is expressed in the bases for test $j$. Its singular lists
are the same in either choice. Since
$4\delta=34\langle\lambda_1-h_1\rangle+
20\langle\lambda_2-h_2\rangle$, both squared Frobenius errors are $O(\delta)$.
No number of Jordan blocks enters these estimates.

The first optimal vector is proportional to
$|+,+\rangle+u|-,-\rangle$. Thus, after grouping the two signs,
$\widetilde M_1=C\oplus uC$ for a rectangular complex matrix $C$, with $\oplus$ denoting a matrix direct sum here.
For the second test, the paired part similarly has plus and minus
matrices $D$ and $vD$. It uses only rows with $c_\alpha$ near zero
and columns with $m_\beta$ near $5/7$.
The unpaired optimal vector has Alice sign $+$ and Bob's
$\sigma_x$ sign equal to the sign of $c_\alpha$.
All unpaired contributions therefore form a matrix $W$ in the plus
rows, supported on rows with $|c_\alpha|$ near one and columns with
$m_\beta$ near zero. The choices of neighborhoods ensure that these
row and column spaces are orthogonal to those of the paired part.
Consequently the plus and minus restrictions of $\widetilde M_2$
have singular lists $\operatorname{sv}(D)\oplus\operatorname{sv}(W)$
and $v\operatorname{sv}(D)$, respectively.
Set $w=\operatorname{sv}(W)$. Then $\|w\|_2\le1$.
The matrices $C,D,W$ contain the arbitrary complex coefficients of
the block vectors, so this argument imposes no reality or
incoherence assumption on the original state.

\par\noindent\textbf{Passage to singular lists.}
For rectangular matrices, padded with zeros when needed,
\[
 \|\operatorname{sv}(M)-\operatorname{sv}(N)\|_2
       \le\|M-N\|_{\rm F}.
\]
This is the Frobenius-norm case of the singular-value inequality
of Mirsky \cite{mirsky60}. Expand the two squares and use von Neumann's
trace inequality in the form \cite{mirsky}
$\operatorname{Re}\operatorname{tr}(MN^*)\le
\sum_k\operatorname{sv}_k(M)\operatorname{sv}_k(N)$.
Sorted union is nonexpanding in the Euclidean distance by the
rearrangement inequality. Write $p=\operatorname{sv}(C)$ and
$q=\operatorname{sv}(D)$. Applying the matrix inequality to each
replacement and its sign restrictions gives
\begin{align*}
 \|a_+-p\|_2+\|a_--up\|_2+\|s-(p\oplus up)\|_2&=O(\sqrt\delta),\\
 \|a_+-(q\oplus w)\|_2+\|a_--vq\|_2&=O(\sqrt\delta).
\end{align*}
In the first line replace $p,up$ inside the sorted union by $a_+,a_-$.
In the second replace $q$ by $a_-/v$. These replacements cost
$O(\sqrt\delta)$ in total, which proves the lemma.
\end{proof}

Put $t=u/v=\sqrt{r}$ and define
\[
 \Phi_w(z)=w\oplus(tz).
\]
The cone of decreasing nonnegative square-summable lists is closed
in $\ell^2$ and hence complete. Applying the finite rearrangement inequality
to truncations and passing to the limit shows that sorted union
is nonexpanding here as well. Thus $\Phi_w$ is $t$-Lipschitz.
The two estimates in the lemma give
\[
 \|a_+-\Phi_w(a_+)\|_2\le
 \|a_+-(w\oplus(a_-/v))\|_2+v^{-1}\|a_--u a_+\|_2=O(\sqrt\delta).
\]
The list $z_w=\bigoplus_{j\ge0}t^jw$ has squared norm
$\|w\|_2^2/(1-t^2)$ and is a fixed point, which is unique by contraction.
In particular
\[
 (1-t)\|a_+-z_w\|_2
 \le\|a_+-\Phi_w(a_+)\|_2=O(\sqrt\delta).
\]
Using the first assertion of the lemma gives
\[
 \|s-(z_w\oplus u z_w)\|_2=O(\sqrt\delta).
\]
Since $s$ is a unit list, for sufficiently small deficit $w\ne0$.
Let $s_*$ be the Schmidt list of $|\Psi\rangle$. Up to sorting,
$z_w\oplus u z_w$ consists of the pairs $(t^jw_i,ut^jw_i)$ over $i,j$.
Its squared norm is $(1+u^2)\|w\|_2^2/(1-t^2)$, so its normalization
is exactly $\operatorname{sort}(s_*\otimes (w/\|w\|_2))$. The reverse
triangle inequality bounds the normalization cost by the original
error. We have proved
\[
 \inf_{\|b\|_2=1,\ b\ge0}
 \|s-\operatorname{sort}(s_*\otimes b)\|_2=O(\sqrt\delta).
\]
For deficits above a fixed small threshold, the distance between
unit lists is at most two. Enlarging the constant extends the same
estimate to all deficits. This is a state estimate and makes no
uniqueness assertion about measurements on auxiliary summands.

\paragraph{Effects and infinite spatial states.}
For general binary effects use a simultaneous local reflection
dilation, for example the two-by-two block reflection with diagonal
blocks $T,-T$ and off-diagonal blocks $\sqrt{1-T^2}$ for each
contraction $T$. With the local ancilla initialized in its first
coordinate, all required marginal and cross-party expectations and
the Schmidt list are unchanged.

Let $\psi$ now be an arbitrary spatial pure state with Schmidt list
$s$. Its Schmidt supports are separable. Normalize its first $N$
Schmidt terms to obtain $\psi_N$, with list $s^{(N)}\to s$ in
$\ell^2$ and $\psi_N\to\psi$ in norm. Compress the original binary
effects to these two finite supports. Their scores on $\psi_N$
agree with the scores of the original effects on that vector and
converge to the score on $\psi$, since the Bell functional is a
finite linear combination of bounded expectations.
Apply the finite-dimensional estimate, after dilation, to these
compressed strategies. The distance to any subset of $\ell^2$ is
1-Lipschitz, so passage to the limit proves the same distance
estimate for $s$.

At zero deficit we also need this distance to be attained.
Define
\[
 \mathcal P_*=\{\operatorname{sort}(s_*\otimes b):
                  b\ge0,\ \|b\|_2=1\}.
\]
We show that $\mathcal P_*$ is closed. The auxiliary list $b$ may
always be sorted. The largest $k$ entries of a product list involve
at most $k$ auxiliary indices. Their squared sum is consequently at
most the sum of the largest $k$ squared entries of $b$, because
$\|s_*\|_2=1$. Hence
\[
 \sum_{l>k}b_l^2
       \le\sum_{l>k}
          \bigl[\operatorname{sort}(s_*\otimes b)_l\bigr]^2.
\]
If a sequence of product lists converges in $\ell^2$, its squared
tails are uniformly small, and so are the tails of the sorted
auxiliary lists. A diagonal subsequence converges coordinatewise.
The uniform tail bound upgrades this to $\ell^2$ convergence to a
unit list $b$. Finally, sorting is nonexpanding and
\[
 \|s_*\otimes b^{(n)}-s_*\otimes b\|_2
       =\|b^{(n)}-b\|_2.
\]
The product lists therefore converge to
$\operatorname{sort}(s_*\otimes b)$, proving closedness.
At equality the distance estimate now gives an exact product
Schmidt list. Matching Schmidt bases yields the asserted local
isometries. No decomposition of an infinite state into Jordan
fibers is used in this limiting argument.

Finally, the squared tail beyond $D$ of any sorted product is at least that of $s_*$ by the same argument with the factors reversed. Among the first $\lfloor D/2\rfloor+1$ pairs in the defining order of $|\Psi\rangle$ at least one entry remains after any $D$ deletions. It has squared amplitude at least $(3/65)r^{\lfloor D/2\rfloor}$. A rank-$D$ strategy thus has deficit at least a fixed positive multiple of $r^{D/2}$. The claim for large deficits follows by decreasing this constant if necessary. The explicit truncations give the matching order, using $2\lfloor D/2\rfloor$ for odd $D$. A mixed strategy cannot improve the supremum over pure states at fixed dimension or bounded Schmidt number. This proves Theorem~\ref{main}.

\subsection{A single marginal changes the attaining dimension}
The infinite-rank optimum persists on an interval. To see how it
arises, vary the coefficient of the shared reflection $Z$ while
keeping every joint coefficient fixed. Let $A,B>0$, $b=-1/5$ and
\begin{align*}
 H_\gamma&=\gamma Z+A(ZU_1+XV_1)+B((Z+bI)U_2+YV_2),\\
 C_\gamma&=A+B+\max(\gamma,-\gamma-b B),\qquad
 J_\gamma=\langle H_\gamma\rangle-C_\gamma .
\end{align*}
Here $U_i,V_i$ are the respective half-sums and half-differences of the two pairs of Bob observables. Maximizing over deterministic signs first for each fixed sign of $Z$ gives exactly $C_\gamma$. The initial table corresponds to $A=17/2$, $B=5$, $\gamma=6$. Thus changes of $\gamma$ change only the constant and one marginal in probability coordinates.

For $b_1=0,b_2=b$ put $d_j=1-b_j^2$ and define
\[
 \Lambda_j(a)=\frac{a b_j+\sqrt{(1+d_j)(d_j+a^2)}}{d_j},\qquad
 m_j(a)=\frac{a b_j+\sqrt{(d_j+a^2)/(1+d_j)}}{d_j}.
\]
Differentiation gives
\[
 \Lambda'_j(a)=\frac{b_j+a\sqrt{(1+d_j)/(d_j+a^2)}}{d_j},
 \qquad \Lambda''_j(a)=\frac{\sqrt{1+d_j}}{(d_j+a^2)^{3/2}}>0 .
\]
Write $a_j(s)$ for the inverse of $\Lambda_j'$ on the relevant branch,
\[
 a_j(s)=(d_j s-b_j)\sqrt{\frac{d_j}{1+d_j-(d_j s-b_j)^2}} .
\]
Let
\[
 s_c=5/11,\quad \gamma_-=-A-19B/30,\quad
 \gamma_c=5A/\sqrt{217}+B/2,\quad \gamma_+=A+B/2.
\]
\begin{theorem}\label{phase}
All three suprema of $J_\gamma$ coincide with $W(\gamma)-C_\gamma$, where
\[
 W(\gamma)=
 \begin{cases}
 C_\gamma,&\gamma\le\gamma_-\ \text{or}\ \gamma\ge\gamma_+,\\
 A\Lambda_1(a_1(s))+B\Lambda_2(a_2(s)),&\gamma_-<\gamma\le\gamma_c,\\
 A\Lambda_1((\gamma-B/2)/A)+3B/2,&\gamma_c<\gamma<\gamma_+.
 \end{cases}
\]
In the middle formula $s\in(-1,s_c]$ is the unique solution of
$Aa_1(s)+Ba_2(s)=\gamma$. The outer ranges have deterministic optimizers and the middle formula has a two-qubit optimizer. In the open range $(\gamma_c,\gamma_+)$ the supremum is attained spatially but never in finite dimension. $W$ is continuously differentiable but not twice differentiable at $\gamma_c$.
\end{theorem}
\begin{proof}
For the first test allow $-1\le a\le1$ and for the second $-19/30\le a\le1/2$. The endpoint determinant argument used earlier remains valid for every such $a$. At $c=0$ maximize over the signed variable $z\in[-1,1]$ the concave function
\[
 z+\sqrt{1+a^2+2a b_jz-d_j z^2}.
\]
Completing the square inside the root gives its unconstrained maximum $\Lambda_j$ at $m_j$. In the indicated ranges $0<m_j\le1$. For $j=1$ this is immediate. For $j=2$ positivity follows by squaring, and convexity of $m_2$ reduces its maximum to the endpoint values $1,5/7$. At $|c|=1$ the first test gives $1+|a|\le\Lambda_1(a)$. For the second the maximum is $\max(1+a,1-b-a)$. The line $1-b-a$ is tangent to $\Lambda_2$ at $-19/30$, while $1+a$ meets $\Lambda_2$ at $1/2$ where the derivative is $5/11$. Convexity puts the tangent below the curve. The derivative of $\Lambda_2$ on the interval is at most $5/11<1$, so the line $1+a$ lies below the curve to the left of their contact. The affine determinant therefore proves the upper bounds on the full operator pencils. For interior $a$ the optimum is the paired state with bias $\Lambda_j'(a)$, by differentiating the maximizing eigenvalue or by its eigenvector formula.

For $\gamma_-<\gamma\le\gamma_c$, both inverse fields increase strictly, the first from $-1$ to $5/\sqrt{217}$ and the second from $-19/30$ to $1/2$. Allocate the field according to the displayed equation. Both tests then have a common maximizing qubit state with squared Schmidt entries $(1+s)/2,(1-s)/2$. Use $X=Y=\sigma_x$, $Z=\sigma_z$, and Bob pairs with the respective $m_j$. At $\gamma_\pm$ the limiting field allocations give exactly the local bounds by substitution, and beyond them the bound $|\langle Z\rangle|\le1$ gives the same conclusion.

Above $\gamma_c$ and below $\gamma_+$ freeze the second field at $1/2$ and set
\[
 a=(\gamma-B/2)/A,\quad s=\Lambda_1'(a),\quad
 \tau=(1-s)/(1+s),\quad \nu=3/8,\quad r=\tau/\nu .
\]
Now $0<r<1$. The proof of Theorem~\ref{main} works with $3/10$ replaced by $\tau$, first angle parameter $m_1(a)$, and leading normalization $\sqrt{(1-r)/(1+\tau)}$. Indeed the first determinant factor is $2(m_1(a)-z m)^2$ for parity $z$, the other endpoint has a strict gap, and all second-test parameters are unchanged. This gives spatial attainment with the stated geometric list, finite approximation and no finite optimizer.

Differentiating the middle branch gives
$W'=s(Aa_1'(s)+Ba_2'(s))\,ds/d\gamma=s$.
On the upper branch $W'=\Lambda_1'(a)=s$. At $\gamma_-$ and
$\gamma_+$ the interior derivatives tend to $-1$ and $1$,
respectively, matching the adjoining deterministic branches.
Both interior derivatives tend to $s_c$ at $\gamma_c$. The one-sided limits of $ds/d\gamma$ are respectively $1/(Aa_1'(s_c)+Ba_2'(s_c))$ and $1/(Aa_1'(s_c))$, which are distinct.
\end{proof}

\subsubsection{A uniform rank estimate at the transition}
Let $W_D$ be the supremum of $\langle H_\gamma\rangle$ at Schmidt rank at most $D$. Fix $0<r_0<1$. There are constants $c,C>0$ depending only on $r_0,A,B$ such that throughout the last open branch with $r_0\le r<1$ and for all $D\ge2$,
\[
 c(1-r)^2 r^{D/2}\ \le\ W-W_D\ \le\ C(1-r)^2 r^{D/2}.
\]
For the lower bound, the block replacement proof of Lemma~\ref{lists}
is uniform over the present range of first fields. These fields lie
in the compact interval
\[
 \left[a_1(s_c),\
 a_1\!\left(\frac{1-\nu r_0}{1+\nu r_0}\right)\right]\subset(-1,1).
\]
At the paired optimum the gap to the other eigenvalues has a
positive minimum on this interval. The opposite endpoint stays
separated, and the double-zero factors have uniformly positive
coefficients. The block neighborhoods and all replacement constants
may therefore be chosen uniformly. The second test is fixed, and
the first amplitude ratio $\sqrt{\tau}$ stays bounded away from zero.
Contraction thus gives distance at most
$C_1\sqrt{W-\langle H_\gamma\rangle}/(1-\sqrt r)$ to a normalized
product list. If the unnormalized list vanishes, its distance to the
unit list is one, so the same estimate with doubled constant holds
for any normalized product. The tail after $D$ entries is bounded
below by that of the geometric state alone. Retaining $k$ plus and
$D-k$ minus entries leaves squared mass at least
\[
 \frac{r^k+\tau r^{D-k}}{1+\tau}\ \ge\
 \frac{2\sqrt\tau}{1+\tau}r^{D/2}.
\]
This yields the stated uniform lower bound.

For the upper bound take $n=\lfloor D/2\rfloor$. If $n(1-r)<1$, use the fixed two-qubit optimizer at $\gamma_c$. Its score is the tangent line to $W$ there. The second derivative on the upper branch is bounded, and $\gamma-\gamma_c=O(1-r)$ by the smooth inverse field on this compact interval. Also $r^{D/2}\ge \sqrt{r_0}\,r^n\ge\sqrt{r_0}\exp(-1/r_0)$ by integrating $1/x$ between $r$ and one and using $D/2-n\le1/2$. This proves the estimate in this case.

Otherwise retain $n$ pairs with amplitudes $(z_j,\sqrt\tau z_j)$ before normalization, where
\[
 z_j=r^{j/2}(1-r^{n-j}),\qquad 0\le j\le n,\qquad z_n=0 .
\]
Keep the measurements of the truncation, with the updated first angle. The first test is exact. In the second test the pair $(z_{j+1},\sqrt\tau z_j)$ differs from the kernel vector $\sqrt r z_j(1,\sqrt\nu)$ only in the first component. Its deficit is therefore bounded by a constant times $(z_{j+1}-\sqrt r z_j)^2$. The terminal unpaired odd entry also satisfies this bound since $\tau=\nu r$. The initial unpaired even entry is exact. Since $z_{j+1}-\sqrt r z_j=-(1-r)r^{n-(j+1)/2}$, summing the squares from $j=0$ to $n-1$ gives $r^n(1-r)(1-r^n)$. On the other hand
\[
 \sum_{j<n}z_j^2\ge
 (1-e^{-1/2})^2\sum_{0\le j<n/2}r^j
 \ge(1-e^{-1/2})^3/(1-r).
\]
Normalization and $r^n\le r_0^{-1/2}r^{D/2}$ give the upper bound.

\paragraph{Entropy and rational examples.}
For pure maximizing states in the infinite branch the least entanglement entropy in bits is
\[
 h_2(\tau/(1+\tau))-\log_2(1-r)-\frac{r\log_2 r}{1-r},
\]
where $h_2$ here denotes binary entropy. The squared amplitudes form a product of a geometric law, a binary law and the auxiliary law. Entropies add by summation of nonnegative terms, even when the last entropy is infinite. A one-point auxiliary law attains the minimum. It diverges as $\gamma$ decreases to $\gamma_c$, although a qubit optimizer exists at the transition. For rational $A,B$ and any rational $z\in[2/5,1/2)$ set
\[
 a=\frac{2z^2-4z+1}{2z^2-1},\qquad y=\frac{-2z^2+2z-1}{2z^2-1},
 \qquad \gamma=Aa+B/2 .
\]
Then $2y^2-a^2=1$, $\Lambda_1=2y$, and $\tau=(y-a)/(y+a)=(1-2z)(1-z)/z\in(0,3/10]$. Clearing denominators gives infinitely many integer tables with rational suprema and different geometric decay rates.

\section{Rational approximation and the cost of finite rank}\label{sec:arith}

A different obstruction occurs when an optimal strategy forces a sum
of projections to be scalar. A normal density operator has
finite-dimensional eigenspaces at every positive eigenvalue, whereas
the ordinary trace excludes an irrational scalar sum on such a
space. The theory of projection sums, including fixed-dimensional
realizability, is classical \cite{KRS,KRS2003,Samoilenko2004}.
Its use to obtain nonclosure and nonattainment is due to earlier
work \cite{DPP,MR}. In particular, the first functional below
restricts on synchronous behaviors to an affine rescaling of the
signed game of Dykema, Paulsen and Prakash \cite[Section~5]{DPP}.
We give the exact relation after its statement.

For the synchronous $K_5$ problem at fixed marginals $1/\sqrt5$,
Douglas \cite{douglask5} proved the fourth-root dimension law
and determined the exact deficit under a bound on the reduced
block denominators. The same work treats drift in the marginals
at a fixed target \cite[Theorem~5.3]{douglask5}. Here the resource
is the Schmidt rank of the state. In our five-input problem we
impose neither exact synchrony nor fixed marginals.
Following the spectral-cut approach to almost synchronous strategies
\cite{Vidick}, we keep track of the distance to the nearest integer
on each cut. This gives an estimate for arbitrary strategies in terms of best rational
approximants of bounded denominator.

For real $t$ and integers $D\ge1$ set $h(t)=\dist(t,\mathbb Z)$ and
\[
 m_D(t)=\min_{1\le k\le D}\frac{\dist(kt,\mathbb Z)}k.
\]
In both families of this section we restrict $t$ to $[2,3]$.
The deficit is the unrestricted supremum minus the score. Its infimum at pure Schmidt rank at most $D$ also gives the infimum for mixtures of such states and their limits by linearity and continuity. Compression to the Schmidt supports preserves all the required moments as binary effects, so the infimum also coincides with the one for local dimensions at most $D$.

\begin{theorem}\label{t:five}
Let $2\le t\le3$. For five settings on each side, write $P_i,Q_i$ for the designated events, and $P=\sum P_i,\ Q=\sum Q_i$. Define
\[
 J_t=h(t)^2-t^2+(t-3)(P+Q)+6\sum_iP_iQ_i-PQ .
\]
The local maximum is zero. All three quantum suprema equal $h(t)^2$. The commuting optimum is attained. Write $\Delta_D$ for the least deficit at rank at most $D$. Then
\[
 \boxed{\frac{m_D(t)^2}{1+16D m_D(t)}\ \le\ \Delta_D\ \le\ m_D(t)^2 .}
\]
For irrational $t$, the ratio $\Delta_D/m_D(t)^2$ tends to one and no normal spatial strategy is optimal. For rational $t=p/d$ in lowest terms the minimum attaining Schmidt rank is $d$, and real strategies suffice.
\end{theorem}

\paragraph{Relation to the earlier signed game.}
In the reward formula preceding Eq.~(12) of \cite[Section~5]{DPP}, use
$\kappa$ for the probability of receiving different inputs and set
\[
 A_\kappa=\frac{1-\kappa}{5},\qquad B_\kappa=\frac{\kappa}{20},
 \qquad
 E_\kappa=A_\kappa\sum_iP_iQ_i
                   -B_\kappa\sum_{i\ne j}P_iQ_j .
\]
Here $E_\kappa$ denotes the expected reward in their convention,
with the designated events identified. For
$\kappa=4/(2t+3)$ one has
$B_\kappa^{-1}=5(2t+3)$ and $A_\kappa/B_\kappa=2t-1$.
Writing
$\mathcal E_{\rm syn}=\sum_i(P_i+Q_i-2P_iQ_i)$
for the sum of equal-input disagreement probabilities gives the
identity, valid for every behavior,
\begin{equation}\label{eq:dpp-penalty}
 J_t=h(t)^2-t^2+5(2t+3)E_\kappa
                       +(t-3)\mathcal E_{\rm syn}.
\end{equation}
On synchronous behaviors $\mathcal E_{\rm syn}=0$. The signed-game
term then reduces to the tracial objective in \cite[Eq.~(12)]{DPP}.
In the tracial representation, with $S=\sum_iF_i$ for the five
projections, this restriction is
$J_t=h(t)^2-\tau((S-tI)^2)$.
The scalar-sum obstruction and the synchronous nonattainment
mechanism are therefore inherited from \cite{DPP,MR}.
The additional term in \eqref{eq:dpp-penalty} is a nonpositive
synchrony penalty for $2\le t\le3$. At $t=3$ the penalty vanishes
identically, so the entire functional is then an affine rescaling of
the earlier game on all behaviors.
The proof below treats arbitrary strategies and yields the
denominator-sensitive estimates in Theorem~\ref{t:five}, including
the asymptotic ratio for the actual finite-rank optimum.

\begin{theorem}\label{t:int}
For $2\le t\le3$ the functional $J^{\rm pair}_q$ in
\eqref{eq:pair}, with $q=t^2$, has eleven settings on Alice's
side and twelve on Bob's. It has rational coefficients for rational $q$. Its local maximum is zero, and all three quantum suprema are one, attained in the commuting model. For $D\ge2$ its least deficit satisfies
\[
 \boxed{\frac{m_D(t)^2}{2500}\ \le\ \Delta_D^{\rm pair}
       \ \le\ m_{\lfloor D/2\rfloor}(t)^2 .}
\]
The least pure Schmidt rank at equality is $2d$ if $t=p/d$ in lowest terms. For irrational $t$ the optimum has no normal spatial realization. In particular $q=5$ gives an integer table whose optimal deficit is $\Theta(D^{-4})$.
\end{theorem}

Section~\ref{sec:entropy} relates the deficit to the entanglement entropy.
Neither inequality defines a facet, as the deterministic equality cases below show. The five-input example includes an additive constant for local normalization. For $t=\sqrt5$ this example has local bound zero and supremum $9-4\sqrt5$. The second has an integral example with a zero constant. In both cases the calculations below apply to arbitrary complex strategies.

\subsection{A weighted trace estimate}
Let $\psi$ be a pure spatial state with Schmidt coefficients $s_1\ge s_2\ge\cdots$, $\sum s_i^2=1$, padded by zeros in finite rank. Put
\[
 \phi_k=s_k^2-s_{k+1}^2,\quad \mu_k=k\phi_k,\quad
 \sum_{k\ge1}\mu_k=1.
\]
The last identity follows by summing nonnegative tails. For a real parameter $t$, let $R_i$ be $n$ Alice projections and $T_i$ bounded Hermitian Bob operators. Define
\[
 e=\sum_i\|(R_i-T_i)\psi\|^2,\qquad
 u=\|(\sum_i R_i-tI)\psi\|.
\]
\begin{lemma}\label{lem:trace}
One has
\begin{equation}
 \sum_{k\ge1}\mu_k\frac{\dist(kt,\mathbb Z)}{k}\le u+2\sqrt{2n e}.
 \label{arith:1}
\end{equation}
If the rank is at most $D$, then also
\begin{equation}
 m_D(t)\le u+\sqrt{8D m_D(t)e}.
 \label{arith:2}
\end{equation}
\end{lemma}
\begin{proof}
Use the Schmidt bases. Complete the supports by orthogonal complements as needed. It suffices to work on separable spaces by adjoining all finite words applied to the countably many support vectors. In infinite rank the zero-eigenvalue complement is kept separately. Write $\Pi_k$ for the first $k$ positive directions (we only require $k$ with $\phi_k>0$), and put
\[
 \ell_k=\sum_i\|(I-\Pi_k)R_i\Pi_k\|_2^2,\qquad
 b_k=\tr\bigl(\Pi_k(\sum_i R_i-tI)\Pi_k\bigr),
\]
where subscript 2 denotes Hilbert--Schmidt norm. The eigenvalues $x$ of each compression of a projection lie in $[0,1]$. Rounding costs at most $2x(1-x)$ per eigenvalue and the sum of $x(1-x)$ over the spectrum of the compression
$C_i=\Pi_k R_i\Pi_k$ equals its leakage, since
$\tr(C_i-C_i^2)=\|(I-\Pi_k)R_i\Pi_k\|_2^2$. Thus
\[
 \dist(kt,\mathbb Z)\le |b_k|+2\ell_k,\qquad
 \sum_k\phi_k|b_k|\le u .
\]
For the second inequality bound by absolute values of diagonal entries, interchange sums and use Cauchy--Schwarz with weights $s_j^2$.

For a positive pair of Schmidt coefficients $s_j,s_l$ with $j<l$, write $z=(R_i)_{jl}$. The two entries in the squared mirror error contribute at least
\[
 \min_{w\in\mathbb C}\bigl(|s_l z-s_jw|^2+|s_jz-s_l w|^2\bigr)
 =\frac{(s_j^2-s_l^2)^2}{s_j^2+s_l^2}|z|^2
 \ \ge\ (s_j-s_l)^2|z|^2.
\]
Here $w$ represents an entry of the transposed Bob matrix. For a complement vector take $s_l=0$, for which the Alice leakage alone supplies the last bound. All sums below include these complement entries. It follows that
\[
 \sum_k (s_k-s_{k+1})^2\ell_k\le e,\qquad
 \sum_k\phi_k\ell_k
 =\sum_{i,j<l}(s_j^2-s_l^2)|(R_i)_{jl}|^2\le\sqrt{2ne}.
\]
For the first inequality the coefficient of $|(R_i)_{jl}|^2$ is
$\sum_{j\le k<l}(s_k-s_{k+1})^2\le(s_j-s_l)^2$, with the upper
limit interpreted as infinity for the kernel complement. For the second use Cauchy--Schwarz and
$\sum_{j<l}(s_j+s_l)^2|(R_i)_{jl}|^2\le2$
from the row and column norm bounds. These estimates give \eqref{arith:1}.

For rank at most $D$, only $k\le D$ with $\phi_k>0$ contribute.
Put $m=m_D(t)$ and $c_k=\min(2\ell_k,km)$. For those indices,
$km\le\dist(kt,\mathbb Z)\le|b_k|+2\ell_k$, so that
$km\le|b_k|+c_k$. With $0/0=0$,
\[
 \sum_k\phi_k c_k
 \le\sqrt e\left(\sum_k(s_k+s_{k+1})^2 c_k^2/\ell_k\right)^{1/2}
 \le\sqrt{8Dm e},
\]
since $c_k^2\le2\ell_k Dm$ and $\sum_k(s_k+s_{k+1})^2\le4$.
Multiplying $km\le|b_k|+c_k$ by $\phi_k$ and summing now proves \eqref{arith:2}.
\end{proof}

\subsection{Five projections and best rational approximants}\label{sec:carry}
Projection-sum existence and fixed-dimensional decompositions are
part of the theory developed in \cite{KRS,KRS2003}. Explicit
five-projection constructions are also described in
\cite{Samoilenko2004}. The ordinary trace requires $d$ to divide
the dimension whenever a sum of projections equals a reduced
rational scalar $\beta$ of denominator $d$.
For the rank estimates we record a real realization in dimension
exactly $d$. The construction below verifies sufficiency in the
parameter interval needed here.
For any rational $\beta=2+p/d\in[2,3]$, in lowest terms, let
\[
 u_j=\frac{jp\bmod d}{d}-\frac{d-1}{2d},\qquad
 c_j=\left\lfloor\frac{(jp\bmod d)+p}{d}\right\rfloor,\qquad 0\le j<d .
\]
Indices are cyclic. Coprimality makes $jp\bmod d$ run through all
residues, so the list of $u_j$ is symmetric about zero. Moreover,
$u_{j+1}-u_j=p/d-c_j$. Hence the three diagonal matrices with
entries $1-u_j,1+u_{j+1},c_j$ sum to $\beta I$. The last is a projection. Each of the first two has entries paired as $1+v,1-v$, with a possible singleton 1. Each pair is the sum of the two rank-one projection matrices of the unit vectors
\[
 \left(\sqrt{(1+v)/2},\ \pm\sqrt{(1-v)/2}\right).
\]
Use 1 and 0 on any singleton. Taking direct sums separately for
each of the first two diagonals gives four real projections. The
diagonal with entries $c_j$ is the fifth, so the sum is $\beta I$.

\begin{proof}[Proof of Theorem~\ref{t:five}]
On projections put $E=\sum_i(P_i-Q_i)^2$. Then
\begin{align*}
 h(t)^2 I-J_t
 &=3E+(P-tI)(Q-tI)\\
 &=\tfrac12\big((P-tI)^2+(Q-tI)^2\big)+3E-\tfrac12(P-Q)^2\\
 &\succeq\tfrac12\big((P-tI)^2+(Q-tI)^2+E\big).
\end{align*}
Here $(P-Q)^2\preceq 5E$ by Cauchy--Schwarz applied to the five vectors $(P_i-Q_i)\xi$ for arbitrary $\xi$. A mismatched deterministic assignment has deficit at least $1/2$. A matched one has least deficit $h(t)^2\le1/4$. Thus at a local
maximizer the two subsets of designated events coincide and their
cardinality is an integer nearest to $t$. There are at most
$\binom52+\binom53=20$ tight vertices in dimension 35.

Use the rational construction with the transposed Bob projections on the maximally entangled state of rank $d$. The deficit equals $(\beta-t)^2$. A best approximant can be chosen in $[2,3]$ because both endpoints are integers. Taking a best approximant gives deficit $m_D(t)^2$. Letting $D$ increase makes this deficit tend to zero, while the operator inequality above bounds every score by $h(t)^2$. Weak-star compactness of states on the unital universal commuting algebra, followed by the cyclic representation, gives commuting attainment. This argument applies also to the second table.

For the lower estimate use \eqref{arith:2} with the party having the smaller $u$ and with mirror error $e=\langle E\rangle$. Then the deficit is at least $u^2+e/2$. In particular,
\[
 m_D(t)^2\le \big(u+\sqrt{8Dm_D(t)e}\big)^2
 \le \big(1+16D m_D(t)\big)\big(u^2+e/2\big).
\]
 For irrational $t$, Dirichlet's pigeonhole argument gives $1\le k\le D$ with $\dist(kt,\mathbb Z)\le1/D$. Such $k$ must tend to infinity, so $D m_D(t)\to0$. At zero deficit the operator lower bound gives $u=e=0$,
so \eqref{arith:1} forces $kt$ integral whenever $\mu_k>0$. This excludes irrational $t$ for every normal pure state, even in infinite rank. A normal mixed state can be purified on one side, giving the same obstruction. If $t=p/d$ in lowest terms, equality forces $d\mid k$ at each
strict drop $s_k>s_{k+1}$. In particular a finite Schmidt rank must
be divisible by $d$. The construction at $\beta=t$ attains rank $d$.
\end{proof}

\subsection{An integer table with no spatial maximizer}\label{sec:integer}
In the five-input example the parameter $t$ occurs linearly.
To obtain integer coefficients at $t=\sqrt5$ we encode the square
of the scalar. Set $q=t^2$, $a=(q-1)/2$, $b=(q+1)/2$. Then
$b-a=1$ and $b^2-a^2=q$. Alice's first ten events are $R_i$, with
signs $\sigma_i=1$ for the first five and $-1$ for the rest.
Bob has matching labels $R'_i$. Write
\[
 P=\sum_{i\le5}R_i,\quad N=\sum_{i>5}R_i,\quad
 H=P-N,\quad K=P+N
\]
and use primes for Bob. The other events are $A$ on Alice and $B,C$ on Bob. Set
\[
 X=I-2A,\quad V_+=I-2B,\quad V_-=2C-I,
 \quad E=\sum_i(R_i+R'_i-2R_iR'_i),\quad G=PN'+NP'.
\]
Define the probability functional
\begin{equation}
 J^{\rm pair}_q=-HH'+2bH(C-B)+2ab(-2A-B-C+2AB+2AC)-351E-19G .  \label{eq:pair}
\end{equation}
At $q=5$, $2b=6$, $2ab=12$. In the full table let $\mathbf1$ be the column of five ones, $U=\mathbf1\mathbf1^{\mathsf T}$ and $D=702I_5-U$. The two blocks of five events on each side have the order used above.
\[
\begin{array}{c|ccrr}
 0&-351\mathbf1^{\mathsf T}&-351\mathbf1^{\mathsf T}&-12&-12\\\hline
 -351\mathbf1&D&-18U&-6\mathbf1&6\mathbf1\\
 -351\mathbf1&-18U&D&6\mathbf1&-6\mathbf1\\
 -24&0&0&24&24
\end{array}
\]

\subsubsection{The universal inequality}
Fix a unit vector $\psi$ in an arbitrary commuting representation after dilation. Put $D_i=R_i-R'_i$, $e_i=\|D_i\psi\|$, $e=\sum_i e_i^2=\langle E\rangle$, $g=\langle G\rangle$, and
\[
 f=\tfrac12\sum_{\pm}\|(H\pm aX-bV_\pm)\psi\|^2,\qquad
 u=\|(K-tI)\psi\|.
\]
Expansion using $X^2=V_\pm^2=I$ gives the identity
\[
 \delta=1-\langle J^{\rm pair}_q\rangle
       =f-\langle H(H-H')\rangle+351e+19g .
\]
We will prove
\begin{equation}
 \delta\ge f/2+e+g,\qquad
 u\le7\sqrt f+8\sqrt g+16\sqrt e .                      \label{eq:main}
\end{equation}
First, $H\pm aX$ commutes with $V_\pm$. Factor the difference of their squares, with the latter scaled by $b$, and average the two expressions. The mixed terms cancel. Since $\|H\|\le5$ and $a+b\le9$,
\[
 \|(H^2-t^2 I)\psi\|\le14\sqrt f .
\]
For an opposite-sign pair put $g_{ij}=\langle R_i R'_j\rangle$, so $g=\sum_{i,j:\sigma_i\ne\sigma_j}g_{ij}$. For each such ordered pair
$\|R_i R_j\psi\|\le e_j+\sqrt{g_{ij}}$.
Hence
\[
 \|(PN+NP)\psi\|\le5\sqrt{10e}+\sqrt{50g}.
\]
Since $K^2-H^2=2(PN+NP)$ and $K+tI\succeq2I$, we have
\[
 u\le\tfrac12\|(K^2-t^2I)\psi\|
 \le 7\sqrt f+5\sqrt{10e}+\sqrt{50g}.
\]
This gives the second estimate in \eqref{eq:main}.

The two projections in $D_i$ commute, so $D_i=(I-2R'_i)D_i^2$.
Moving one copy of $D_i$ to the first argument, without commuting
it past $H$, gives
\[
 |\langle H D_i\rangle|
 =|\langle D_i H\psi,(I-2R'_i)D_i\psi\rangle|
 \le e_i\|D_i H\psi\|.
\]
For the sum $O_i$ of the five opposite-sign events on Alice, $\sigma_i H=K-2O_i$. Since $R'_i$ commutes with $R_j$,
$\|R'_iR_j\psi\|=\sqrt{g_{ji}}$ for an opposite-sign pair.
Apply $D_i$ to $\sigma_iH=(K-tI)+tI-2O_i$. Using $\|D_i\|\le1$
and $t\le3$ gives
\[
 \|D_iH\psi\|\le u+3e_i+
 2\sum_{j:\sigma_j\ne\sigma_i}(e_j+\sqrt{g_{ij}}+\sqrt{g_{ji}}).
\]
Weight by $e_i$ and sum. The ordered sum of $e_i e_j$ over opposite pairs is at most $5e$ by $2xy\le x^2+y^2$. Each of the two ordered sums involving $\sqrt{g_{ij}}$ or $\sqrt{g_{ji}}$ is at most $\sqrt{5eg}$. Therefore
\begin{align*}
 |\langle H(H-H')\rangle|
 &\le \sqrt{10e}\,u+13e+4\sqrt{5eg}\\
 &\le 23\sqrt{ef}+35\sqrt{eg}+68e\\
 &\le f/2+350e+18g .
\end{align*}
In the last step use $23\sqrt{ef}\le f/2+529e/2$ and $35\sqrt{eg}\le35(e+g)/2$. This proves \eqref{eq:main}. In particular \eqref{arith:1} for the ten projections gives
\begin{equation}
 \sum_k\mu_k\,\dist(kt,\mathbb Z)/k
 \le u+2\sqrt{20e}\le 50\sqrt\delta .
 \label{arith:3}
\end{equation}

\subsubsection{Classical value, approach and exact equality}
On deterministic data, a mismatch or cross event gives $e+g\ge1$. Otherwise $H=H'$ is a scalar $h$, and the minimum deficit over the last answers is
\[
 h^2+a^2+b^2-2b\max(|h|,a)
 =\begin{cases}
 h^2+1,&|h|\le a,\\
 (|h|-b)^2+a^2,&|h|\ge a .
 \end{cases}
\]
Both are at least one since $a\ge3/2$. In the mismatch or cross
case equality is impossible. By \eqref{eq:main} it would require
$f=0$, hence $2aX=b(V_+-V_-)$, impossible for deterministic
signs since $0<a<b$. In the remaining case equality forces $h=0$.
The two lists agree, and $g=0$ prevents positive entries in both
halves. Thus both lists vanish. The last term involving $A,B,C$
in \eqref{eq:pair} then forces $A=B=C$. These two assignments
attain zero and are the only tight vertices in dimension 155.

Given the five real projections $F_i$ of sum $\beta I_d$ from the rational construction, set
\[
 R_i=\begin{pmatrix}F_i&0\\0&0\end{pmatrix},\qquad
 R_{i+5}=\begin{pmatrix}0&0\\0&F_i\end{pmatrix}\quad(1\le i\le5),\qquad
 X=\begin{pmatrix}0&I_d\\ I_d&0\end{pmatrix}.
\]
Use the rank $2d$ maximally entangled vector, $R'_i=R_i^{\mathsf T}$ and
\[
 V_\pm=\frac{(H\pm aX)^{\mathsf T}}{\sqrt{\beta^2+a^2}}.
\]
These are reflections because $H=\operatorname{diag}(\beta I_d,-\beta I_d)$ anticommutes with $X$. Both $e$ and $g$ vanish. The deficit is
\[
 (\sqrt{\beta^2+a^2}-b)^2\le(\beta-t)^2.
\]
This and \eqref{arith:3} prove the stated finite-rank inequalities, all three suprema, and nonattainment in the normal spatial model for irrational $t$.

For completeness let a pure spatial strategy attain one. Every $R_i$ has mirror $R'_i$ on the state. Also $X$ has the Hermitian mirror $b(V_+-V_-)/(2a)$ by subtracting the zero square relations. Such an Alice operator commutes with the reduced density operator. Indeed, writing the coefficient matrix of the state as $S$, the relation $YS=SZ^{\mathsf T}$ and its adjoint imply $YSS^*=SS^*Y$. Thus on every positive eigenspace of the reduced state the Alice operators restrict, and any Alice polynomial annihilating the state vanishes there. The two equations $(H\pm aX)^2=b^2I$ follow by commuting past the Bob mirrors in each square. Hence $H^2=t^2I$ and $HX+XH=0$. Its two signs have equal multiplicities. The cross bounds already proved give $R_iR_j=0$ for opposite signs. As $K=tI$, one has $P=(tI+H)/2$ and $N=(tI-H)/2$. Every summand of $P$ is supported on the positive subspace. There its ordinary trace shows that $t$ times its dimension is integral. For reduced $t=p/d$ the whole eigenspace has dimension divisible by $2d$. Together with the construction this proves the remaining part of Theorem~\ref{t:int}. Local dilations preserve all Schmidt coefficients.

\subsection{Entanglement and approximation}\label{sec:entropy}
Suppose $t$ is badly approximable, in the sense that $\dist(kt,\mathbb Z)/k\ge c/k^2$ for some $c>0$ and all $k$. For $t=\sqrt5$ one may take $c=1/5$, since for nearest integer $p$ to $k\sqrt5$,
\[
 |\sqrt5-p/k|=\frac{|5k^2-p^2|}{k^2(\sqrt5+p/k)}\ge\frac1{5k^2}.
\]
For the five-setting table take the side with smaller $u$.
Since $u^2+e/2\le\delta$, \eqref{arith:1} bounds the weighted sum
by $(1+2\sqrt{20})\sqrt{\delta}\le11\sqrt{\delta}$. For the paired table \eqref{arith:3} gives $50\sqrt{\delta}$. In both cases Jensen's inequality implies
\[
 50\sqrt\delta\ \ge\ c\sum_k\mu_k/k^2\ \ge\
 c\left(\sum_k\mu_k/k\right)^2=c\,s_1^4 .
\]
It follows that $\delta\ge(c/50)^2D^{-4}$ for rank at most $D$. Conversely Dirichlet's argument supplies a denominator $k\le D$ with $\dist(kt,\mathbb Z)\le1/D$, whence $k\ge cD$ and $m_D(t)\le1/(cD^2)$. Use $\lfloor D/2\rfloor$ for the paired table. The least deficit is therefore $\Theta(D^{-4})$ in both cases.

Every pure-state R\'enyi entropy of order in $[0,\infty]$ is at least $-\log_2 s_1^2$. Thus at deficit at most $\eps$, for either table, the infimum over pure strategies of each such entropy, including the entropy of entanglement at order one, is
\[
 \tfrac14\log_2(1/\eps)+O_t(1)\qquad(\eps\downarrow0).
\]
The upper estimate follows from the maximally entangled constructions at dimension $O_t(\eps^{-1/4})$. No continuity of entropy on infinite-dimensional states is needed.

\subsection{The full oscillation for the five-setting table}
For $t=\sqrt5$ there is an explicit description of the fluctuations left by the order bound. The set of accumulation points is
\begin{equation}
 \boxed{\ \operatorname{Acc}_{D\to\infty}\big(D^4\Delta_D\big)=
       [1/20,(1+\sqrt5)^4/20]\ } .                              \label{arith:4}
\end{equation}
Here $\Delta_D$ concerns the five-by-five functional of
Theorem~\ref{t:five}. Its asymptotics involve the square of the
nearest rational error. In the fixed-marginal problem of
\cite[Theorem~B1]{douglask5} the relevant quantity is instead
the product of the two one-sided errors.

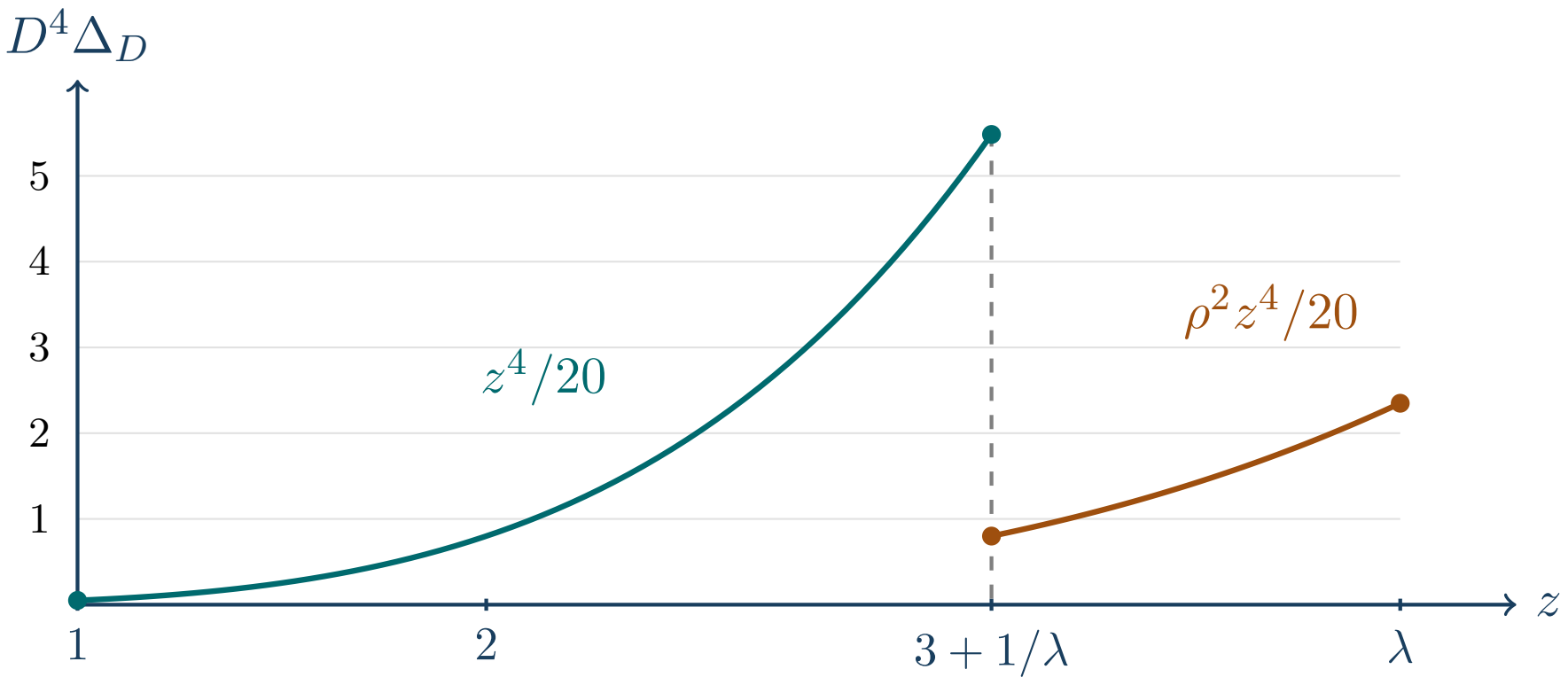
\begin{figure}[htbp]
\centering
\begin{tikzpicture}[x=3.05cm,y=.64cm,thick]
\foreach \u in {1,2,3,4,5}{
  \draw[gray!23,thin] (1,\u)--(4.23607,\u);
  \node[left,font=\footnotesize] at (.98,\u) {\u};
}
\draw[->,navy] (1,0)--(4.52,0) node[right] {$z$};
\draw[->,navy] (1,0)--(1,6.12) node[above] {$D^4\Delta_D$};
\foreach \x/\a in {1/1,2/2,3.23607/{3+1/\lambda},4.23607/{\lambda}}{
  \draw[navy] (\x,.07)--(\x,-.07) node[below,font=\small] {$\a$};
}
\draw[dashed,gray] (3.23607,.07)--(3.23607,5.50);
\draw[very thick,sea,domain=1:3.236068,samples=64] plot(\x,{\x*\x*\x*\x/20});
\draw[very thick,ochre,domain=3.236068:4.236068,samples=48] plot(\x,{0.145898*\x*\x*\x*\x/20});
\fill[sea] (1,.05) circle (2pt) (3.236068,5.48328) circle (2pt);
\fill[ochre] (3.236068,.8) circle (2pt) (4.236068,2.34894) circle (2pt);
\node[sea] at (2.14,2.65) {$z^4/20$};
\node[ochre] at (3.92,3.4) {$\rho^2z^4/20$};
\end{tikzpicture}
\caption{Limiting branches at $t=\sqrt5$, with $z=D/q_j$ between two consecutive denominators. Both values at the jump are subsequential limits. The curves come from the rational approximants in the proof, without fitting finite-dimensional optimization data.}
\label{fig:oscillation}
\end{figure}

To prove this let $\lambda=2+\sqrt5$ and $p_j+\sqrt5 q_j=\lambda^{j+1}$ for $j=-1,0,1,\ldots$. Thus $(p_{-1},q_{-1})=(1,0)$ and $(p_0,q_0)=(2,1)$. The recurrence is $v_{j+1}=4v_j+v_{j-1}$ for $v_j=(p_j,q_j)$. Consecutive vectors have determinant of magnitude one. Put $x_j=q_{j-1}/q_j$. Then $x_j\to1/\lambda$ and
\[
 e_j=p_j-\sqrt5 q_j=(-1/\lambda)^{j+1},\qquad
 q_j|e_j|\longrightarrow 1/(2\sqrt5).
\]
For $q_j\le D<q_{j+1}$, write $z=D/q_j$. Express any rational candidate $(p,q)$, $1\le q\le D$, as $a v_j+b v_{j-1}$ with integers $a,b$. Relative to the error $|e_j|/q_j$, its error is
\[
 \frac{|a-\lambda b|}{a+x_j b},\qquad 0<a+x_j b\le z<4+x_j .
\]
To improve strictly on one requires $b>0$ and $2a>(\lambda-x_j)b$. If $b\ge2$ this would imply $a+x_j b>\lambda+x_j$, impossible. For $b=1$, the inequalities $0\le x_j\le1/4$ and $(\lambda-x_j)/2<a<4$ leave only $a=2,3$ to consider, and the second gives smaller error when admissible. As $j$ tends to infinity the relative error for $a=2$ tends to one. The one for $a=3$ tends to $\rho=(\lambda-3)/(3+1/\lambda)$. Consequently the accumulation intervals for $D^4m_D(t)^2$ come from
\[
 z^4/20,\quad 1\le z\le 3+1/\lambda,\qquad
 \rho^2 z^4/20,\quad 3+1/\lambda\le z\le\lambda .
\]
Both endpoint limits at the break are included since the mesh is $1/q_j$. Figure~\ref{fig:oscillation} displays the two branches. The first interval gives exactly \eqref{arith:4}, since
$3+1/\lambda=1+\sqrt5$. On the second branch the extreme values
are $4/5$ and $(47+21\sqrt5)/40$, both inside the first interval. The asymptotic ratio in Theorem~\ref{t:five} transfers this result to the true finite-rank optimum.

As a further example, take $t=2+\sum_{j\ge1}10^{-j!}$. Its nonperiodic decimal expansion gives irrationality. For $D=10^{n!}$ the truncated expansion gives $\Delta_D\le4D^{-2(n+1)}$. Thus one fixed five-input table can have superpolynomially small deficits along a subsequence without any optimal spatial strategy. Its coefficients involve the chosen irrational parameter.

\section{Synchronous correlations on a face with a qubit maximizer}\label{sec:face}

A low-dimensional maximizer gives no upper bound on the dimension
required to realize other points of the same maximizing face.
We exhibit this phenomenon for facets of the full local polytope.
The construction leaves $k$ auxiliary signs free. We call the
corresponding Alice settings \emph{slots}. At equality,
\eqref{eq:sos} gives a Bob observable mirroring each slot.

\subsection{The construction}
Fix an integer $k\ge2$. Let \(a=\lceil k/2\rceil,\ b=\lfloor k/2\rfloor\). Alice has two disjoint graphs,
\(K_{2,2a}\) with hubs \(X_0,X_1\) and leaves \(u_j\), and
\(K_{2,2b}\) with hubs \(Y_0,Y_1\) and leaves \(v_j\).
Indices of leaves start at zero and wrap cyclically within a graph.
Her remaining letters are \(W_1,\ldots,W_k\). Pair the leaves arbitrarily in each graph, using consecutive pairs starting at index zero by default. Each pair gets its own \(W_i\). In the first graph the pair \(u_p,u_q\) with \(p<q\) gives four rows
\[
 T=X_h+u_j+\sigma W_i,\quad h=0,1,\quad j=p,q,\qquad
 \sigma=(-1)^{h+\mathbf1_{j=q}} .
\]
Use the same rule in the other graph. These are called edge rows.

Traverse the Euler circuits
\[
 u_j\ \longrightarrow\ X_{j\bmod 2}\ \longrightarrow\ u_{j+1},
 \qquad
 v_j\ \longrightarrow\ Y_{j\bmod 2}\ \longrightarrow\ v_{j+1}
\]
starting at \((u_0,v_0)\), advancing one edge at a time in the indicated graph, according to the word
\[
 (XXYY)^{2b}\quad(k\ \text{even}),\qquad
 XXXXYYXXXXYY(XXYY)^{2b-2}\quad(k\ \text{odd}).
\]
Each advance \(x\to y\) holding \(z\) in the other graph gives a moving row \(S=x-y+z\).
Use two different Bob letters per row \(U\), and define
\[
 H(U)=(U-I)B_-+(U+I)B_+,\qquad
 F=\sum_{\rm moves}H(S)+\sum_{\rm edges}H(T).
\]
The Bob letters of distinct rows are all distinct. In the probability expression \(J=(F-24kI)/4\), the constant vanishes. Indeed the score at all negative signs is \(8k+16k=24k\). Substitution of \(2P-I\) gives integral coefficients, since Alice's joint row sums are even and every joint column sum and Bob single coefficient is odd.

\begin{theorem}\label{th:facet}
The classical maximum of \(F\) is \(24k\). This inequality is a facet in the full probability space of the local polytope with \(3k+4\) and \(16k\) settings. Its commuting maximum \(28k\) is attained on real qubits. Thus \(J\) has classical and quantum maxima \(0,k\).
\end{theorem}

\begin{proof}
Except for the final return, the ordered pair of current sites never repeats. Each block of X moves holding a leaf \(v_j\) visits distinct X sites, because it traverses at most four edges, with at most two different hubs. A four-edge block occurs only for \(a\ge2\). Each block holds a different \(v_j\). The intervening Y moves pass a hub while a distinct \(u_i\) is held at each such passage. Their endpoints are the adjoining block endpoints. This proves the assertion also at \(k=2,3\).

Form the row incidence matrix \(C\) with coefficients from \(S,T\), one row for each, before adding Bob settings. Its columns are orthogonal. For each internal edge the product of the two signs is negative on the move and positive on the edge row. Cross-group products cancel between the incoming and outgoing steps at each position. Products involving \(W_i\) cancel at each vertex of the four-cycle carrying \(W_i\). Thus
\[
 \sum S^2+\sum T^2=24kI .
\]
For a classical three-letter signed sum \(U\), optimizing Bob gives \(|U-1|+|U+1|=(3+U^2)/2\). Hence every Alice assignment can be extended to reach \(24k\).

To prove the facet property, take an affine function vanishing on all tight vertices in coordinates \(1,A_i,B_j,A_i B_j\). On a tie \(U\pm1=0\) the affine coefficient of the corresponding Bob letter must vanish, since that answer is free. The three signed assignments on the tie span its plane and exterior signs are free. The coefficient is thus proportional to \(U\pm1\). Substituting optimal answers gives a relation between an affine Alice expression and the absolute values of the pencils. On three signs \(p,q,r\), writing \(U=p+q+r\),
\[
 |U+\epsilon|=(3+pq+pr+qr+\epsilon(U-pqr))/2,\qquad\epsilon=\pm1 .
\]
The triple of each row occurs only once. A moving triple identifies its internal edge and its opposite held site, whereas an edge triple contains a slot \(W_i\). Therefore its cubic term forces equality of the two multipliers within each row. Each cross-group quadratic coefficient now equates the multipliers of consecutive moves, by the nonrepetition property. Each internal pair equates the move to its edge row. All multipliers agree. Subtract that multiple of \(F-24k\). The remaining Alice function vanishes on all sign strings. The full list of deterministic coordinates including 1 consists of independent Boolean characters. This proves codimension one.

For a commuting strategy, spectral calculus gives
\[
 H(U)\preceq |U-I|+|U+I|\preceq 2I+U^2/2 .
\]
The second inequality has scalar equality exactly at \(-2,0,2\). Summation gives \(28kI\).
Take real Pauli matrices \(Z,X\), set \(L=Z,\ M=(Z+\sqrt3 X)/2\), and assign
\[
 u_j=L,\quad v_j=M,\quad X_h=M-L,\quad Y_h=L-M,\quad W_i=I .
\]
All are reflections since \(\{L,M\}=I\). Adjacent endpoints in a graph sum to the held leaf observable of the opposite graph. Their difference anticommutes with their sum and squares to \(3I\). Thus \(S^2=4I\). The edge rows have spectra in \(\{-2,0,2\}\), even if each \(W_i\) is independently replaced by any scalar sign. On a maximally entangled qubit pair choose Bob's transposed spectral signs of \(U\pm I\) to achieve the bound.
\end{proof}

The exclusion in Proposition~\ref{prop:elimination} also holds for
this family. Each Bob column has three joint coefficients, and
each Alice site already occurs in two or more edge rows, each with
its own pair of columns. This excludes any nonzero edge elimination.
If none is made, apply the slack identity of Section~\ref{sec:cuts}
to all $8k$ rows. Because $\sum U^2=24kI$, the slacks sum to
$24k-F$ on deterministic signs. The $8k$ pentagonal and $8k$ triangle
equations are independent by the same private-coordinate argument.
The completed cut face therefore has codimension at least $16k$.

\subsection{An exact projection and an error bound}
In this subsection take reflections, using the dilation of
Section~\ref{sec:setup} when the original measurements are effects.
The projection of the behavior below is affine in observed probabilities,
so the dilation leaves it unchanged.
For each slot define the Bob operator
\[
 C_i=\tfrac14\sum_{\text{edges of slot }i}\sigma(B_++B_-).
\]
It need not be a reflection. Write \(\delta=28k-\langle F\rangle\).
For a row \(U\), set \(D=B_+-B_-\), \(M'=B_++B_-\) and
\(\Delta=2I+U^2/2-H(U)\).
Using \(\{D,M'\}=0,\ D^2+(M')^2=4I\) gives
\[
 4\Delta=(U-M')^2+(2I-D-UM'/2)^2+(UD/2)^2 .
\]
Summing the four signed rows of a slot cancels the non-slot letters. Cauchy--Schwarz and the disjointness of the slot rows therefore give
\begin{equation}
 \boxed{\ \sum_i\|(W_i-C_i)\psi\|^2\le\delta.\ }                 \label{eq:mirror}
\end{equation}
For a mixed spatial strategy we may assign a purifying system to one party.

\begin{theorem}\label{th:image}
For each of the three correlation models, the image of its maximizing face under the map giving the marginal signs \(\langle W_i\rangle,\langle C_i\rangle\) and the joint signs \(\langle W_i C_j\rangle\) is exactly its synchronous binary correlation set on \(k\) inputs. Synchronous means that the two signs agree with probability one at identical inputs.
\end{theorem}
\begin{proof}
At equality \(W_i\psi=C_i\psi\). As the two commute, \(C_i^2\psi=\psi\). The spectral measure of $C_i$ on $\psi$ is therefore supported on $\{-1,1\}$. The Bob reflection \(\operatorname{sgn}(C_i)\), positive at zero, has the same action on the vector as \(C_i\). This gives a synchronous strategy with precisely the specified moments.

Conversely, write the signs of any synchronous strategy as \(W_i,W'_i\) on \(\xi\), so \(W_i\xi=W'_i\xi\). Tensor with the real qubit pair of Theorem~\ref{th:facet}. Use \(W_i\) on the auxiliary factor and retain the qubit hub and leaf observables. For rows involving a slot use on Bob
\[
 B^\text{pos}\otimes(I+W'_i)/2+
 B^\text{neg}\otimes(I-W'_i)/2 ,
\]
where the two qubit answers are the transposed signs for the two scalar choices of \(W_i\). Each edge row uses only one slot. The two sectors of that row agree between the parties on the state, so every row deficit vanishes. This works in the commuting model using two extra qubit factors on a common space. By \eqref{eq:mirror}, the projected joint moments equal \(\langle W_i W_j\rangle=\langle W_i W'_j\rangle\) on the auxiliary vector.
\end{proof}

\begin{corollary}[From Gao, Yu and Zhi {\cite[Theorem~1.1]{GYZ}}]\label{cor:separation}
At $k=8$, the maximizing face of the commuting set for this $28\times128$ inequality strictly contains the corresponding face of the closure of the finite-dimensional set. The two optimal scores coincide.
\end{corollary}
\begin{proof}
Take a synchronous binary commuting correlation on eight inputs outside the closure of finite-dimensional correlations, as supplied by \cite[Corollary~4.15]{GYZ}. Lift it by Theorem~\ref{th:image}. Here the approximate model in that result is the synchronous
part of the closure of the finite-dimensional set. In particular
the approximating strategies need not satisfy exact synchrony.
If finite strategies converged to this lift, their deficits
$\delta$ would tend to zero. In each such strategy replace the linear Bob mirrors by the actual reflections $\operatorname{sgn}(C_i)$. Joint functional calculus for the commuting pair $W_i,C_i$ gives
\[
 \|(\operatorname{sgn}(C_i)-C_i)\psi\|^2
 \le \|(W_i-C_i)\psi\|^2 ,
\]
since $\operatorname{sgn}(x)$ is a nearest sign to $x$. By \eqref{eq:mirror} the changes of all projected marginals and joint expectations tend to zero. These finite strategies would approximate the chosen synchronous correlation, a contradiction.
\end{proof}

\subsection{A perturbation with an unattained spatial supremum}
We next expose a smaller set of optimizers by adding a penalty to
the score. The penalty enforces the irrational scalar-sum obstruction
of \cite{DPP,MR,KRS}. We compute the local bound and the quantum
supremum and estimate the deficit at finite Schmidt rank.

Use \(k\ge5\), \(\alpha=(5+\sqrt5)/2\), and set
\[
 U_A=\sum_{i=1}^5 (I+W_i)/2-\alpha I,\qquad
 U_B=\sum_{i=1}^5 (I+C_i)/2-\alpha I,\qquad
 F_\lambda=F-\lambda U_AU_B .
\]
For \(0<\lambda<8/5\) this is a rank-one change in the array with identity coordinates. The modified inequality is not a facet, as shown below.

\begin{theorem}\label{th:perturb}
The classical maximum is \(L_\lambda=24k+5\lambda(\sqrt5-1)/4\).
The finite, spatial and commuting suprema are \(28k\), attained only in the commuting model. In particular at \(k=5,\lambda=1/10\) a \(19\times80\) probability expression
\[
 J_\lambda=(F_\lambda-L_\lambda I)/4
\]
has local maximum \(0\) and exact quantum supremum
\(5-(\sqrt5-1)/32\).
\end{theorem}
\begin{proof}
On a deterministic assignment let \(h\) count the positive signs of the first five slots. Then \(U_A=h-\alpha\).
Each affected Bob coefficient changes by at most \(\lambda\alpha/8<2\), whereas each nonzero unperturbed coefficient has magnitude at least two. Consequently every nonzero original coefficient keeps its preferred answer. For optimum Bob answers the sum \(B_++B_-\) differs from its edge row \(T\) by exactly one in magnitude. Consequently \(|W_i-C_i|\le1\), and the increase is at most
\[
 \lambda\max_{h=0,\ldots,5}\big(\tfrac52 |h-\alpha|-(h-\alpha)^2\big)
 =5\lambda(\sqrt5-1)/4 .
\]
For equality use all slots and hubs positive, all leaves negative, \(B_+=1,B_-=-1\) on the edges and optimal Bob signs on the moves. Then \(h=5\) and \(C_i=0\).

Since \(\|(U_A-U_B)\psi\|^2\le5\delta/4\) by \eqref{eq:mirror}, the commuting-operator estimate is
\[
 28k-\langle F_\lambda\rangle\ge
 (1-5\lambda/8)\delta+
 \tfrac\lambda2\big(\|U_A\psi\|^2+\|U_B\psi\|^2\big).
\]
At equality \(W_i\psi=C_i\psi\) for all \(i\). In a spatial strategy the reduced Alice density operator therefore commutes with each \(W_i\). Indeed, for the coefficient matrix \(\Psi\) of a purification we have \(W_i\Psi=\Psi C_i^{\mathsf T}\), and the mirrors are self-adjoint. Choose a strictly positive eigenvalue of the trace-class operator \(\Psi\Psi^*\). Its eigenspace is nontrivial, finite dimensional and invariant under every \(W_i\). Since \(U_A\Psi=0\), the operator \(U_A\) vanishes on this eigenspace. The restrictions of the first five projections \((I+W_i)/2\) therefore sum to \(\alpha I\). Their ranks cannot sum to an irrational multiple of the dimension.

To approach the supremum we use the complementary projection
construction from the theory of scalar sums \cite{KRS,Samoilenko2004}.
Start with five identity projections on dimension \(d=1\) summing to \(\beta I\), \(\beta=5\). From projections \(P_i\) of scalar sum \(\beta\), form the coisometry
\[
 T:\bigoplus_i\operatorname{ran}P_i\to\mathbb C^d,\qquad
 (v_i)_i\mapsto\beta^{-1/2}\sum_i v_i .
\]
Put \(E=I-T^*T\) and write \(D_i\) for inclusion of a summand.
Since \(D_i^*ED_i=(1-1/\beta)I\), the operators
\(\beta ED_iD_i^*E/(\beta-1)\) on \(\operatorname{ran}E\) are projections. Their complements give the next five with
\[
 d'=(\beta-1)d,\qquad \beta'=5-\beta/(\beta-1),\qquad
 \beta'-\alpha=(\beta-\alpha)/((\beta-1)(\alpha-1)).
\]
The sums converge to \(\alpha\) from above. The synchronous strategy uses \(W_i=2P_i-I\), their transposes, arbitrary extra identity slots and \(\Phi_d\). Lift it by the preceding theorem to obtain score \(28k-\lambda(\beta-\alpha)^2\) in local dimension \(2d\). The universal algebra generated by the reflections subject to cross-party commutation has weak-star compact state space. A cluster point of these vector states attains the bound and gives a commuting realization by the GNS construction.
\end{proof}

This perturbation is never a local facet. In the maximization over \(h\) only \(h=5\) gives equality, as one sees by the six substitutions. Thus every tight deterministic assignment has its first five slot signs fixed to \(+1\), placing that face in five independent marginal hyperplanes. This observation concerns only the changed score.

\paragraph{Rank cost of the perturbation.}
Fix $0<\lambda<8/5$. The least deficit of $F_\lambda$ in sign coordinates at Schmidt rank at most $D$ has order $D^{-4}$. Let $\eta=28k-\langle F_\lambda\rangle$. For the first five projections and the bounded Hermitian mirrors $(I+C_i)/2$, Theorem~\ref{th:perturb} and \eqref{eq:mirror} give
\[
 u^2=\|U_A\psi\|^2\le 2\eta/\lambda,\qquad
 e\le\delta/4\le\eta/[4(1-5\lambda/8)] .
\]
Apply \eqref{arith:1} with $t=\alpha$. The trace lemma holds for every real $t$. Since $\alpha$ is a quadratic irrational, $|\alpha-b/d|\ge c/d^2$ for some $c>0$ by evaluating $x^2-5x+5$ at $b/d$ and using its other root. Since $\mu_k$ is supported on $k\le D$, the left side of \eqref{arith:1} is at least $c/D^2$, whereas the right side is $O_\lambda(\sqrt\eta)$. For the upper bound write $\beta=b/d$ in the displayed sequence, so the next integer pair is $(4b-5d,b-d)$. The quantity $b^2-5bd+5d^2$ stays equal to five by expansion. Consequently $\beta-\alpha=O(d^{-2})$, and consecutive dimensions grow by factors at most four. The stated strategies of rank $2d$ give the upper bound at all sufficiently large rank budgets.

\subsection{A parabola in the unperturbed face}\label{sec:curve}
Use the unmodified nineteen-by-eighty facet $F$ of Theorem~\ref{th:facet}, with $k=5$ and consecutive leaf pairs. Thus $L=120$ and $Q=140$ in sign coordinates. Write $\mathcal F_{\rm q}$, $\mathcal F_{\rm qs}$, $\mathcal F_{\rm qa}$ and $\mathcal F_{\rm qc}$ for its maximizing sets in finite tensor, normal spatial, closure of finite tensor, and commuting correlations, respectively.

We use the symmetric projection-moment family of Musat and R{\o}rdam \cite[Eq.~(2.3)]{MR}. With their parameter equal to $t/5$, its matrix is exactly $A^{(5)}_{t/5}=(p_{ij})$, where, for $2\le t\le3$,
\[
 p_i=t/5,\qquad p_{ii}=t/5,\qquad p_{ij}=(t^2-t)/20\quad (i\ne j).
\]
The finite-dimensional rationality obstruction and rational approximability of these moments are established in \cite[Propositions~2.3--2.4]{MR}, using the theory of sums of projections \cite{KRS}. Synchronous nonclosure was proved in \cite{DPP}. Here we give the explicit lift of this family to the maximizing face of the $19\times80$ facet, together with dimension-dependent distance estimates.

Equivalently the expected auxiliary signs $W_i,W'_i$ are $m=2t/5-1$, with products
\[
 \mathbb E(W_i W'_j)=
 \begin{cases}1,& i=j,\\1-t+t^2/5,&i\ne j.\end{cases}
\]
This is a prescription for cross-party expectations only.

We define the full array $\gamma(t)$ by the following rational formula. Use the real qubit assignments of Theorem~\ref{th:facet}, replacing each scalar slot by the auxiliary sign $W_i$ with identity qubit factor. On each moving row use $S^{\mathsf T}/2$ on both Bob inputs. On an edge row $T=D+\sigma W_i$, where $D$ is the sum of the hub and leaf qubit matrices, take
\[
 B_\pm=\tfrac12\left(D^{\mathsf T}+\sigma W'_i\ \pm I\ \mp \sigma D^{\mathsf T} W'_i\right).
\]
Indeed $D^2=I$, and the formula is the sign of $D^{\mathsf T}+\sigma W'_i\pm I$ by the scalar majority identity. Suppressed identities are on the auxiliary or qubit factors as appropriate. Evaluate a product of qubit factors $U,V$ by $\tr(UV^{\mathsf T})/2$ and its auxiliary factors by the specified moments. Use identity factors for marginals. These rules implement the lift in Theorem~\ref{th:image}. Each qubit matrix belongs to the rational span of $I,Z,\sqrt3 X$, whose normalized trace products are rational. Each of the $19+80+19\cdot80=1619$ sign coordinates of $\gamma(t)$ is thus a polynomial of degree at most two with rational coefficients. The augmented table has $1620$ entries including the constant coordinate. The linear projection recovering the slots recovers $t$ and $t^2$ from these coordinates.

\begin{theorem}\label{th:curve}
For every $t\in[2,3]$, $\gamma(t)\in\mathcal F_{\rm qa}\subseteq\mathcal F_{\rm qc}$, and
\[
 \gamma(t)\in\mathcal F_{\rm q}
 \quad\Longleftrightarrow\quad
 \gamma(t)\in\mathcal F_{\rm qs}
 \quad\Longleftrightarrow\quad t\in\mathbb Q .
\]
Consequently neither $\mathcal F_{\rm q}$ nor $\mathcal F_{\rm qs}$ is semialgebraic or a relative $G_\delta$ in $\mathcal F_{\rm qa}$.
\end{theorem}
\begin{proof}
For $t=p/d$ in lowest terms use the five projections of sum $tI_d$ constructed in Section~\ref{sec:carry}. Pair them with their transposes on a maximally entangled vector. Permute the five labels on both sides by the same map $x\mapsto ax+b$ on $\mathbb F_5$, averaging over all 20 choices with $a\ne0$. This group acts sharply transitively on ordered distinct pairs. The sum of the five marginal probabilities is $t$, and that of the off-diagonal joint probabilities is $t^2-t$ by expanding the square of the sum. Averaging gives the stated moments. The lift adds a qubit pair and achieves score 140. The mixture can be realized by direct sums in local dimension at most $40d$, with squared amplitudes given by the mixing weights. Continuity now gives the inclusion for every real parameter.

Conversely any normal spatial realization of the full behavior gives the prescribed synchronous correlation by the projection in Theorem~\ref{th:image}. Use projections after local dilation and a pure state after purification. Synchrony gives $P_i\psi=Q_i\psi$ for the two copies of each event. Thus
\[
 \|(\sum_iP_i-tI)\psi\|^2=\sum_{ij}p_{ij}-2t\sum_i p_i+t^2=0.
\]
Each $P_i$ commutes with the reduced density operator by the mirror relation. On each positive eigenspace their sum is $tI$. Such an eigenspace is nonzero finite dimensional for at least one positive eigenvalue. Taking traces proves rationality. Consequently the preimage of each of $\mathcal F_{\rm q}$ and $\mathcal F_{\rm qs}$ along the polynomial curve is $\mathbb Q\cap[2,3]$. In one real variable a semialgebraic set is a finite union of intervals
and points. Moreover, a countable dense subset of $[2,3]$ cannot be a
$G_\delta$ there by the Baire category theorem. Polynomial preimages
preserve semialgebraicity and continuous preimages preserve relative
$G_\delta$ sets, which proves both assertions.
\end{proof}

\subsection{Distance to finite-dimensional behavior}
Use the supremum norm over the 19 Alice and 80 Bob marginal signs and the $19\cdot80$ products. Write $d_D(t)$ for the infimal distance of $\gamma(t)$ to any behavior with both local dimensions at most $D$, and $d_D^*(t)$ when additionally requiring the approximant to have score exactly 140. Define $m_D(t)$ as in Section~\ref{sec:arith}. Let $l_D,r_D$ be the closest rationals to $t$ in $[2,3]$ of reduced denominator at most $D$ from below and above, allowing equality, and put $w_D=(t-l_D)(r_D-t)$.

At $t=\sqrt5$, $w_D$ is the Farey product in the denominator law
of Douglas \cite[Theorem~B1]{douglask5}. The supporting-line argument
below uses the same arithmetic observation. Here the distance is in
all coordinates of the lifted behavior, and $D$ bounds the local
dimensions, including the cost of mixing.

\begin{theorem}\label{th:face-distance}
For $D\ge80$,
\[
 \frac{m_D(t)^2}{6400}\le d_D(t)\le d_D^*(t)
 \le \frac1{10} w_{\lfloor D/80\rfloor},\qquad
 d_D^*(t)\ge w_D/17 .
\]
In particular both distances have order $D^{-4}$ for every fixed badly approximable $t$.
\end{theorem}
\begin{proof}
Fix a strategy in local dimensions at most $D$ whose behavior is at distance $\epsilon$ from $\gamma(t)$. A mixed strategy can be purified on Bob so that the Schmidt rank is still at most $D$, since Alice has local dimension at most $D$. Dilation preserves rank. Write $\delta=140-\langle F\rangle$. Each Bob input contributes three joint coefficients and one Bob marginal coefficient, all of magnitude one, so $\delta\le320\epsilon$. Put
\[
 R_i=(I+W_i)/2,\quad T_i=(I+C_i)/2,\quad
 U_x=\sum_iR_i-xI,\qquad V_y=\sum_iT_i-yI,
\]
with $C_i$ the Bob mirrors from Theorem~\ref{th:image}. By \eqref{eq:mirror},
$e=\sum_i\|(R_i-T_i)\psi\|^2\le\delta/4$.
For $x,y\in[2,3]$, $\langle U_xV_y\rangle$ is affine in the observed coordinates with sum of nonconstant absolute coefficients at most
\[
 (5/2)\cdot5+(1/2)(5+5/2)<17.
\]
Indeed each $C_i$ has coefficient norm two. The value on the curve is $(t-x)(t-y)$ by the projected moments. Using $2U_tV_t=U_t^2+V_t^2-(U_t-V_t)^2$ and
$\|(U_t-V_t)\psi\|^2\le5e$, we obtain
\[
 u^2=\|U_t\psi\|^2\le 2|\langle U_tV_t\rangle|+5e\le434\epsilon .
\]
The weighted trace estimate \eqref{arith:1} now yields
$m_D(t)\le(\sqrt{434}+2\sqrt{800})\sqrt\epsilon\le80\sqrt\epsilon$.

At exact optimality the mirrors act identically on the state. Decompose the reduced state into positive eigenspaces as above. On an eigenspace of dimension $n\le D$, the normalized trace of $\sum_iR_i$ is a rational $z$ with denominator at most $D$. Hence $(z-l_D)(z-r_D)\ge0$. Adding its nonnegative spectral variance gives the same lower bound zero for the normalized trace of $U_{l_D} U_{r_D}$. Thus the full expectation of $U_{l_D}V_{r_D}$ is nonnegative. Its value on the curve is $-w_D$, proving the second lower bound.

For the upper bound take $s=\lfloor D/80\rfloor$. If $l_s=r_s$ use the rational realization. Otherwise interpolate between the two rational realizations with weights giving mean $t$. Direct sums cost at most $80s$ local dimensions and preserve exact maximality. The quadratic term of the interpolant exceeds $t^2$ by $w_s$. Of the auxiliary moments only the off-diagonal sign products change, by $w_s/5$. In the lift a single full entry contains at most one such moment. Indeed, a slot paired with an edge of another slot has coefficient $\sigma/2$ on that moment, since $\tr D=0$ for the qubit sum on the edge. There are $5\cdot4\cdot8=160$ such coordinates. All other entries are unchanged. Thus the interpolation error is at most $w_s/10$.

Finally, for a badly approximable $t$ let $|\beta-t|\ge c/d^2$ for all rationals $\beta$ of denominator $d$. Then $m_D\ge c/D^2$. The distinct neighbors of order $s$ have denominators $d_1,d_2\le s$ with $d_1+d_2>s$ and separation $1/(d_1d_2)$. Indeed adjacent fractions in the initial list $2,3$ have cross determinant one. Between any determinant-one pair all intermediate fractions are positive integer combinations of the pair in numerator-denominator coordinates. The smallest possible denominator is their sum and the mediant realizes it. Inserting these mediants as the denominator threshold increases preserves determinant one. Bad approximation now gives $d_1\ge c d_2$ and $d_2\ge c d_1$, so both are of order $s$, proving $w_s=O_t(s^{-4})$.
\end{proof}

Theorem~\ref{th:curve} concerns the finite tensor and normal spatial parts of this particular maximizing face. Theorem~\ref{th:face-distance} quantifies approximation to its individual points even though a qubit strategy attains the same score. For the full behavior sets, Gao, Ji and Liu already prove nonsemialgebraicity of the finite-dimensional tensor-product set, its closure, and the commuting-operator set with four binary measurements per party \cite[Theorem~1]{GJL}. Our curve argument makes no assertion about semialgebraicity of the entire closed approximate or commuting set.

\section{Catalogue comparisons and conclusions}\label{sec:discussion}

The two integer examples distinguish attainment from the numerical
value of a Bell functional. To compare the constructions with existing
catalogues, a separate question must be answered. Which coefficients
could already occur in those lists up to the usual relabelings?

\subsection{Comparison with facet lists}
We allow positive scaling, changes of outcome labels, permutations
of settings, exchange of parties and addition of unused settings.
For binary outcomes a setting is active precisely when it occurs
with a nonzero coefficient in a one-site or joint sign term.
These coordinates are
independent on deterministic assignments. The facets of
Sections~\ref{sec:finite} and~\ref{sec:face} require at least
$18\times63$ and $10\times32$ active settings, respectively.
They cannot be lifts by unused settings of the small binary
facets in the samples of \cite[Sec.~5.2]{Staufenbiel}.
The triangular-elimination argument concerns a different issue,
the construction used in \cite[Table~1]{AIIS}. Neither test
addresses general substitutions or projections. In particular,
a catalogue of facets need not list an inequality obtained by
combining several of them, as in Section~\ref{sec:phase}.

\subsection{Scope of the archived results}
The catalogues use different conventions. The tripartite list is
due to \'Sliwa \cite{sliwa}. For the four-setting bipartite scenario
see \cite{ZG4422,cope,jesus}. Here we use the ordering of Cope and
Colbeck \cite{cope}. The list studied by Ito, Imai and Avis \cite{iia}
comes from triangular elimination \cite{AIIS}. For the $A$ labels
and earlier numerical optimization see \cite{pvcatalog,hrga}.
We use the convention $A_3=I_{3322}$ of \cite{pvcatalog}.

Table~\ref{tab:historic} describes the two archived editions
\cite{repo1,repo2}. A result is counted at every position where
it occurs, including earlier results and repetitions. The last row
counts each group of identified entries once. The counts record
coverage of those editions and do not assign priority.

\begin{table}[htbp]
\centering\small
\begin{tabular}{@{}lrrrr@{}}
\toprule
Catalogue & Entries & Finite attainment & $I_{3322}$ & Unresolved\\
\midrule
\'Sliwa, three parties &46&46&0&0\\
$(6,3,2,2)$ &7&6&1&0\\
York $(4,4,2,2)$ &175&170&1&4\\
Ito--Imai--Avis &89&79&1&9\\
\midrule
All indexed positions&317&301&3&13\\
After the listed identifications&304&290&1&13\\
\bottomrule
\end{tabular}
\caption{Coverage of the two archived editions. The middle two result columns separate finite attainment from the path characterization of $I_{3322}$. The latter admits a spatial maximizer \cite{i1,i2}.}
\label{tab:historic}
\end{table}

In the $(6,3,2,2)$ catalogue of \cite{repo1}, positivity, CHSH, $I_{3322}$ and the
three $I_{4322}^{(j)}$ in increasing order of $j$ correspond to York
indices $1,2,3,5,6,4$, respectively. The first seven Ito--Imai--Avis
entries correspond to York indices $1,2,3,6,51,9,169$.
These identifications reduce the $317$ positions to $304$ groups.
Of the $317$ indexed positions, $304$ have exact descriptions in
the archives. These account for $291$ of the $304$ groups. For $I_{3322}$ the description is a
limiting variational problem on paths.

The entries left unresolved in those editions are
\[
 \begin{gathered}
 Y_{83},\ Y_{92},\ Y_{125},\ Y_{128},\\
 A_{14},\ A_{21},\ A_{47},\ A_{62},\ A_{64},\ A_{68},\ A_{82},\ A_{84},\ A_{89}.
 \end{gathered}
\]
We do not determine any of these thirteen suprema here.

\paragraph{The case of $I_{3322}$.}
For $I_{3322}$ \cite{CG}, P\'al and V\'ertesi \cite{pv3322}
obtained increasing violations in growing dimension. Connor
\cite{Connor} proposed a variational description in terms of
probability measures. Pauwels \cite{pauwels} and Coladangelo
\cite{i1} analyze nonattainment in finite dimension. For spatial
attainment see \cite{i1,i2,mgh}. Krohn-Grimberghe \cite{kg}
describes the value by an intersection of analytic curves.
Besevic \cite{besevic} gives a separate certificate for a rational
enclosure. The proofs here do not rely on a numerical enclosure of
the $I_{3322}$ supremum.

\subsection{Data and methods}
The ancillary material includes the coefficient tables, rational
deletion models and finite-dimensional strategies. An exact calculation
in a free algebra with projection and reflection relations checks the
cancellations in Section~\ref{sec:grid} and Appendix~\ref{sec:quintic}.
A separate polynomial expansion of the four-dimensional determinant
in Section~\ref{sec:phase} checks its affine dependence on $c^2$ before
any parameters are fixed. The deterministic checks include the decomposition in
Section~\ref{sec:phase} and the identification of $Y_5$ in
Appendix~\ref{sec:time}.
The programs also reconstruct the walks of Sections~\ref{sec:finite}
and~\ref{sec:face} for selected sizes and enumerate the orbits at $r=4$.
For small instances one can also compute the dimension of the classical
face and compare the deletion problem with a linear program.
The numerical examples illustrate the general results, whose proofs use no floating-point tolerances. For Table~\ref{tab:historic} the
scripts check the counts and the stated bipartite identifications.
The original quantum certificates belong to the cited archives.
The supplementary methods statement in \texttt{anc/methods.txt}
forms part of this work. The instructions in \texttt{anc/README.md}
include a check of the coefficient arrays directly from the source of
this article.

\subsection{Conclusions and open questions}

The local maximum and the quantum supremum of each of our two integer
tables are $0$ and $1$. The distinction appears when one asks what a
deficit of at most $\varepsilon$ requires. In the $3\times4$ test,
truncating a geometric sequence loses mass at one boundary. The
matching lower bound for arbitrary strategies gives the minimum
pure Schmidt rank
\[
 D_{\min}(\varepsilon)
   =\frac{2\log(1/\varepsilon)}{\log(5/4)}+O(1).
\]
Indeed, the upper and lower constants in
Theorem~\ref{main} give additive constants after taking logarithms.
In the $11\times12$ test the cost comes from integer traces on
successive spectral subspaces. At $t=\sqrt5$ the minimum rank is
$\Theta(\varepsilon^{-1/4})$ by Theorem~\ref{t:int}. In this case
no normal spatial state attains the bound.
One can ask which other rates can be forced by integer binary
Bell scores of fixed size.

The optimizing face carries information that its maximum score
cannot detect. In Section~\ref{sec:finite} every pure optimizer
has a prescribed maximally entangled factor. In Section~\ref{sec:face}
a qubit pair attains the maximum, while the same face admits a
projection onto an entire synchronous correlation set. Consequently
a rank bound for obtaining the best score can differ from the
dimension required to approximate a specified behavior at that score.

Three more specific questions arise from the proofs.
For $n=2$, what is the common finite-dimensional and normal spatial
supremum of the grid score under the deletion constraints? Does it
coincide with the commuting maximum? Proposition~\ref{prop:n2-gap}
gives a common strict upper bound.

When does the infimum in \eqref{eq:transfer} admit a polynomial
minimizer? For blocks with at most two Alice inputs and algebraic
coefficients, an explicit degree bound would reduce the value problem
to real quantifier elimination. Compactness at any fixed degree gives no
such uniform bound.

Finally, can a binary facet with integer probability coefficients
and local bound zero exhibit the arithmetic nonattainment of
Theorem~\ref{t:int}? The perturbation of Section~\ref{sec:face}
forces the obstruction, but the perturbed inequality no longer
defines a facet. A construction preserving the facet property would
link the arithmetic of the Schmidt spectrum to the affine span of
the classical equality cases.

\appendix

\section{Exact cancellation of fifth-degree terms}\label{sec:quintic}

Sum-of-squares identities permit the design of Bell expressions with
prescribed equality conditions \cite{bp,BSB}. We illustrate
\eqref{eq:transfer} by a polynomial in observables of the other
parties that cancels between two pairs of Bob settings. The
degree-five optimality claim concerns the scalar splitting problem
at $a=\sqrt2$. It implies no lower bound on the degree of general
noncommutative certificates.

\subsection{A pair of biased settings}

We work modulo self-adjoint reflection relations and commutation between distinct parties. A sum of squares (SOS) means a finite sum of \(W^\dagger W\), permitting nonnegative real scalar weights. Consequences used below include closure under addition, congruence and products of SOS with mutually commuting factors from disjoint parties. All scalar multiples of the identity are written as scalars.

Let a Hermitian polynomial \(P\) in the other parties commute with Bob's two reflections \(B_d\), \(d=\pm1\). Take \(a\ge6/5\), \(z=P/(2a)\), and suppose \(9/4-z^2\) has an SOS representation on the other parties. Put
\[
 f_d(z)=a(1+z^2)+d h(z),\qquad
 h(z)=\frac{3z-z^3}{2}+\frac{z(1-z^2)^2}{8},\qquad
 g(z)=1+\frac z2-\frac{z(1+z)^2}{8}.
\]
The identity \(1-h(z)=(1-z)^2g(z)\) and oddness of \(h\) give
\[
 f_d(z)-e(P+d)=(1-ez)^2\big[a-ed\,g(ez)\big],
 \qquad e=\pm1 .
\]
Let \(\Pi_{d,e}=(1+eB_d)/2\). Thus
\begin{align}
 &2a+P^2/(2a)-P(B_++B_-)-B_++B_-\notag\\
 &=\sum_{d,e=\pm1}\Pi_{d,e}(1-ez)^2\big[a-ed\,g(ez)\big]. \label{eq:quintic}
\end{align}
Neither a product of the two Bob answers nor their joint spectral measure is needed. Specifically,
\begin{align*}
 8(a-g(x))&=(3/2+x)(x-1)^2+(5x-1)^2/10+8(a-1)-8/5,\\
 8(a+g(x))&=(3/2-x)(x+2)^2+(x+1)^2/2+8(a+1)-13/2,\\
 3(3/2\pm x)&=(3/2\pm x)^2+(9/4-x^2).
\end{align*}
Both constant remainders are nonnegative. With \(x=ez\), multiply by the squared factor by congruence, and use \(\Pi_{d,e}^2=\Pi_{d,e}\). This proves \eqref{eq:quintic} by polynomial squares even when an individual factor in the certificate for \(9/4-z^2\) does not commute with \(z\). For example a term \(V^\dagger V\) in that certificate, multiplied by a commuting square \(u(z)^2\) at the level of the sum, is implemented by \(u(z)V^\dagger V u(z)\). All factors used for this step commute with Bob.

\paragraph{Minimal transfer degree for the specified scalar splitting at \(a=\sqrt2\).}
Consider two real polynomials \(f_d\) summing to \(2a(1+z^2)\) and satisfying \(f_d(z)\ge |2az+d|\) on the whole interval \([-3/2,3/2]\). By averaging \(f_d(z)\) with \(f_{-d}(-z)\), any degree bound gives a solution with odd transfer \(h\). At \(z=1\) both scalar inequalities must be equalities. Both \(2az+d\) are positive near \(1\). Each difference \(f_d(z)-(2az+d)\) therefore has a local minimum of zero at this interior point, giving \(h(1)=1,\ h'(1)=0\). For degree at most four these force \(h(z)=(3z-z^3)/2\). But then \(f_+(z)-(2az+1)=(1-z)^2(a-1-z/2)\), negative near \(1\) for \(a=\sqrt2\). Since the displayed quintic is feasible, the minimum of \(\max\{\deg f_+,\deg f_-\}\) for this scalar problem at \(a=\sqrt2\) is exactly five. At \(a\ge7/4\) the cubic already works by taking \(g(z)=1+z/2\), since \(a\pm g(z)\) are nonnegative linear combinations of constants and \(3/2\pm z\).

\subsection{Two multipartite families}

For completeness let \(m\ge1\) extra observers each have two binary settings \(C_{\ell0},C_{\ell1}\). Use \(M=2^m,\ a=\sqrt M,\ \alpha=\sqrt{M/2}\), and define
\[
 Z_\ell=\tfrac12(C_{\ell0}+C_{\ell1})+\tfrac i2(C_{\ell0}-C_{\ell1}),\quad
 U+iV=\prod_\ell Z_\ell
\]
by Hermitian parts. Take two copies of Alice's list. The first has \(t\) moving sums \(S_j\), a marked sum \(R_1\), and optional marked sums \(H_{\ell,1}\). Every row uses three distinct signed reflections. Assume column orthogonality of the coefficient matrix and that its squared Frobenius norm is \(4t\). Denote the second copy by \(T_j,R_2,H_{\ell,2}\). Thus
\[
 \sum_j S_j^2+R_1^2+\sum_\ell H_{\ell,1}^2=4t
\]
and likewise for the second copy. The two concrete lists are
\[
\begin{array}{c|l|l|l}
t&S_j&R_1&H_{\ell,1}\\\hline
3&x-c+d,\ x+b-d,\ x-b+c&b+c+d&\text{none}\\
6&g-u+h,\ u-v+h,\ v+h-w,\ v+w-z',&h+w+z'&g+u+v\\
 & v-g+z',\ g-h+z'&&
\end{array}
\]
Here $g$ is a site label and $d$ in the first row denotes a site, distinct from the bias index below.
Let \(P_{1j}=US_j-VT_j\) and \(P_{2j}=VS_j+UT_j\). For separate Bob settings in each indicated position use the score
\[
 \mathcal B_m=\sum_{b=1}^2\left[R_b+(R_b-1)B_{b*}+
 \sum_j\sum_{d=\pm1}(P_{bj}+d)B_{bj,d}\right].
\]

\begin{proposition}\label{prop:multipartite}
For every $m\ge1$, the local maxima of $\mathcal B_m$ are $22$
for $t=3$ and $42$ for $t=6$. In both cases the commuting maximum
is $2+8t\sqrt{2^m}$, attained by a finite tensor strategy.
\end{proposition}

\paragraph{Local maximum.}
For deterministic signs $\prod_\ell Z_\ell$ is a fourth root of
unity, so $(P_{1j},P_{2j})$ is a signed permutation of $(S_j,T_j)$.
Maximizing over the two private Bob answers at an odd sum $p$ gives
$|p-1|+|p+1|=(3+p^2)/2$ for $p\in\{\pm1,\pm3\}$.
The mark contributes $R+|R-1|\le(1+R^2)/2$, with equality unless
$R=-3$. Summing gives at most
$7t+1-\tfrac12\sum_{\ell,b}H_{\ell,b}^2$.
For $t=3$ set all Alice signs to $+1$. For $t=6$ set only $v$
to $-1$ in each copy, making each omitted square one. Both choices
saturate the respective upper bounds.

\paragraph{Polynomial row contraction.}
Write \(D_\ell^+=Z_\ell^\dagger Z_\ell/2,\ D_\ell^-=Z_\ell Z_\ell^\dagger/2\). These sum to one and are squares. Since
\[
 (U^2+V^2)/\alpha^2=\prod_\ell D_\ell^++\prod_\ell D_\ell^- ,
\]
the complementary sum of mixed-sign products certifies \(1-(U^2+V^2)/\alpha^2\) by squares. For \(m=1\) this complementary sum is empty.
Use the row \(E=[U,-V]/\alpha\) or \([V,U]/\alpha\) and the column \(v=[S_j,T_j]^{\mathsf T}\). For \(P=P_{bj}\),
\[
 D_{bj}=\alpha^2(S_j^2+T_j^2)-P^2
 =\alpha^2 v^\dagger\big[(I-E^\dagger E)^2+E^\dagger(1-EE^\dagger)E\big]v .
\]
This is SOS, and so is
\[
 9/4-z^2=\big[D_{bj}+\alpha^2(9-S_j^2)+\alpha^2(9-T_j^2)\big]/(4M).
\]
Indeed \(9-(X_1+X_2+X_3)^2=\sum_{i<j}(X_i-X_j)^2\) for signed reflections, with no within-party commutation.

\paragraph{Full gap.}
Let \(G_{bj}\) denote the right side of \eqref{eq:quintic} with the indicated settings. Define
\[
 W_b=\frac14\sum_{e=\pm1}(1+e B_{b*})(R_b-1-e)^2
     =1+\tfrac12R_b^2-R_b-(R_b-1)B_{b*}.
\]
These terms are SOS as well. Collecting coefficients gives the polynomial identity
\begin{align*}
 2+8ta-\mathcal B_m
 &=\sum_{b,j}\big(G_{bj}+D_{bj}/(2a)\big)\\
 &\quad+\sum_b\left(W_b+\frac{a-1}{2}R_b^2
               +\frac a2\sum_\ell H_{\ell,b}^2\right).
\end{align*}
This proves the claimed upper bound in the universal commuting model. For arbitrary binary effects, separate local ancillas dilate each Hermitian contraction \(A\) to the reflection with diagonal \(A,-A\) and off-diagonal \(\sqrt{1-A^2}\), preserving all multilinear observed terms.

\paragraph{Sharpness.}
Take pairwise anticommuting Hermitian Pauli reflections \(\Gamma_1,\ldots,\Gamma_s,K\) in dimension four, with \(s=3,4\) for the two lists respectively. Use the first \(s+1\) letters from \(X I,Y I,Z X,Z Y,Z Z\), where adjacent letters denote tensor product. A trine on two axes \(A,B\) means \(A,(-A+\sqrt3 B)/2,(-A-\sqrt3 B)/2\). Put \(x=\Gamma_1\) with \(b,c,d\) a trine on axes 2 and 3, or \(g,u,v\) and \(h,w,z'\) trines on axes 1,2 and 3,4 respectively. Write \(G_p\) for the resulting site reflections. Each trine sums to zero. A difference of two members has square \(3I\) and anticommutes with the held reflection on the other axes. Thus \(S_j(G)^2=4I\), so \(L_j=S_j(G)/2\) is a reflection. Alice uses \(G_p,\mathrm iG_pK\) at site \(p\). In an eigenbasis of \(K\) take
\[
 |\psi\rangle=\tfrac12\sum_r |r\rangle_A|\bar r\rangle_B
       |b(r)\rangle^{\otimes m},\qquad K|r\rangle=(-1)^{b(r)}|r\rangle .
\]
The other observers use \((X+Y)/\sqrt2,(X-Y)/\sqrt2\). Bob uses \(-I\) for both residual settings and \(L_j^{\mathsf T},-iL_j^{\mathsf T}K^{\mathsf T}\) for the two respective moving families, independently of \(d\). In the span of the two repetition strings the product of the extra observers' \(Z_\ell\)'s acts as \(a|0^m\rangle\langle1^m|\). To see equality term by term, set $s_r=(-1)^{b(r)}$ and
$|\widehat b\rangle=|b\rangle^{\otimes m}$. Then
$U|\widehat{b(r)}\rangle=(a/2)|\widehat{1-b(r)}\rangle$
and $V|\widehat{b(r)}\rangle=(\mathrm i a s_r/2)|\widehat{1-b(r)}\rangle$.
On the vector with Alice index $r$, the two moving operators therefore
apply $2aL_j$ and $2aiL_jK$, respectively, and flip the repetition
string. Both Alice matrices interchange the two eigenspaces of $K$.
For either unscaled matrix $T=L_j$ or $iL_jK$, reindexing the sum gives
\[
 \sum_r T|r\rangle|\bar r\rangle|\widehat{1-b(r)}\rangle
 =\sum_r |r\rangle T^{\mathsf T}|\bar r\rangle|\widehat{b(r)}\rangle .
\]
In particular $(iL_jK)^{\mathsf T}=-iL_j^{\mathsf T}K^{\mathsf T}$.
Thus $P_{bj}\psi=2aB_{bj,d}\psi$. The two biases for each moving
operator cancel and each residual scores one, giving $2+8ta$.

\section{Two successive measurements with a common preparation}\label{sec:time}

In a sequential experiment the first measurement changes the state
used at the second time. We specify the measurement rule and the
preparation, then use the real Gram matrix of the resulting vectors
to determine the minimum dimension. For the physical setting see
\cite{lg} and for Gram-matrix methods in temporal correlation
problems see \cite{fritz,budroni}.

Fix $k\ge1$. All tests start from the same preparation. At the first time choose \(Z\) or one of \(X_1,\ldots,X_k\). At the second choose \(B_b\) for a sign label \(b\) in a nonempty antipodal set \({\cal B}\subseteq\{-1,1\}^k\) of size \(N\). Thus $b\in{\cal B}$ implies $-b\in{\cal B}$. The observables are Hermitian reflections, with degenerate outcomes allowed. A common intervening unitary may be absorbed into the second observables. Use the L\"uders update for the two projectors of the chosen binary observable. Write \(C(X,B)\) for the average product of the two successive signs. Single-time terms are estimated in separate runs with just that measurement. In particular, \(\langle B_b\rangle\) is measured without an earlier intervention. This choice is essential. We make no statement for arbitrary instruments or for a protocol forcing every observable to be a time translate of a single one.

Let \(w_i>0,\ n>1,\ W=\sum_iw_i^2\), and require
\[
 \sum_{b\in{\cal B}}b_i b_j=N\delta_{ij}.
\]
For \(z=\pm1\) put \(M_z=\max_{x\in\{-1,1\}^k}\sum_b|1+nz+\sum_iw_i b_ix_i|\).
Define $A=(M_+-M_-)/2$ and $C_0=(M_++M_-)/2$.
In fact $A\ge0$. Pairing $b$ and $-b$ replaces the two absolute
values by $2\max\{|1+nz|,|\sum_i w_i b_i x_i|\}$, which for each $x$
is at least as large at $z=1$ as at $z=-1$. Equality can occur,
for instance at $k=1$, $n=2$, $w_1=4$.
Define the temporal score
\[
 J_{\rm time}=\frac14\left[
 \sum_b\Big(\langle B_b\rangle+n C(Z,B_b)+
             \sum_iw_i b_i C(X_i,B_b)\Big)-A\langle Z\rangle-C_0\right].
\]
Any common distribution of preassigned signs, unchanged by the choice of measurement context, satisfies \(J_{\rm time}\le0\). This follows first for a sign assignment by optimizing the second signs and then by convexity. Its classical correlation polytope is the bipartite binary local polytope on the corresponding graph. Thus a facet in those abstract coordinates remains a facet for the corresponding preassigned-sign model. The affine normalization is inherited from the Bell score. It does not turn a separately measured second marginal into a marginal of a sequential pair experiment.

\subsection{An exact formula}
Let \(v_b=(w_1 b_1,\ldots,w_k b_k)^{\mathsf T}\), and set
\[
 {\cal E}=\{G\in\R^{k\times k}:G=G^{\mathsf T}\succeq0,G_{ii}=1,\ v_b^{\mathsf T}Gv_b=W\text{ for all }b\},
 \qquad t=\min_{G\in{\cal E}}\operatorname{rank}G.
\]
The identity matrix belongs to $\mathcal E$, so $1\le t\le k$. Write \([x]_{-1}^1=\max(-1,\min(1,x))\).
\begin{theorem}\label{thm:temporal}
Under the above assumptions, the temporal maximum is attained and equals
\[
 Q_{\rm time}=\frac{N\sqrt{n^2+1+W+2nz_*}-Az_*-C_0}{4},
 \qquad
 z_*=\begin{cases}
 \displaystyle\left[\frac{(nN/A)^2-n^2-1-W}{2n}\right]_{-1}^1,& A>0,\\[6pt]
 1,& A=0.
 \end{cases}
\]
The minimum dimension of a complex Hilbert space for this maximum is
\(1+\lceil t/2\rceil\). Over real Hilbert space it is \(1+t\).
\end{theorem}
\begin{proof}
For a pure preparation \(\psi\), summing the two L\"uders branches gives
\[
 C(X,B)=\sum_{a=\pm1}a\langle P_a B P_a\rangle
       =\tfrac12\langle XB+BX\rangle
       =\operatorname{Re}\langle X\psi,B\psi\rangle,\qquad
 P_a=(I+aX)/2 .
\]
A mixed-state score is an average of pure-state scores with the same measurements. Hence it cannot improve the maximum or lower the minimum attaining dimension. View the Hilbert space as a real inner-product space. Put \(e=\psi,\ z_0=Z\psi,\ x_i=X_i\psi,\ y_b=B_b\psi,\ z=e\cdot z_0\). All these vectors have norm one, and $-1\le z\le1$. With \(u=e+n z_0\), applying Cauchy--Schwarz twice gives
\[
 \sum_b y_b\cdot (u+\textstyle\sum_i w_i b_i x_i)
 \le\sum_b\|u+\textstyle\sum_i w_i b_i x_i\|
 \le N\sqrt{n^2+1+2nz+W}.
\]
The cross terms vanish in the average of the squares by antipodality and coordinate orthogonality. After subtracting \(Az\), the derivative is
\(nN/\sqrt{n^2+1+2nz+W}-A\), strictly decreasing in \(z\).
For \(A>0\) the maximum occurs at the stationary point clipped to
\([-1,1]\). For \(A=0\) this derivative is positive throughout
and the maximum occurs at \(z=1\).

At equality all norms under the first sum of norms coincide, and each \(y_b\) points along its corresponding vector. Subtract the squared norms for \(b,-b\) and use coordinate orthogonality. This gives \(u\perp x_i\) for all \(i\). The remaining norm equations say that the Gram matrix of the \(x_i\)'s belongs to \({\cal E}\). As \(\|u\|\ge n-1>0\), at least \(t+1\) real dimensions are required. In complex dimension \(d\), all vectors used lie in the real hyperplane orthogonal to \(i\psi\), since an expectation of a Hermitian matrix is real. Thus \(2d-1\ge t+1\).

For the reverse direction realize a minimum-rank \(G\) by unit vectors \(x_i\) spanning a real space of dimension \(t\). Choose a unit \(e_0\) perpendicular to this space and a unit \(e_1\) in it. Put \(z=z_*\), \(c=\sqrt{n^2+1+2nz}\), and set
\[
 e=\frac{1+nz}{c}e_0+\frac{n\sqrt{1-z^2}}{c}e_1,\qquad
 z_0=\frac{ce_0-e}{n},\qquad
 y_b=\frac{ce_0+\sum_iw_i b_i x_i}{\sqrt{c^2+W}} .
\]
These are unit vectors, \(e\cdot z_0=z\), and equality holds in both estimates. In complex dimension \(d=1+\lceil t/2\rceil\), embed the resulting real space isometrically into \(\mathbb R\psi\oplus\mathbb C^{d-1}\) with \(e\) sent to \(\psi\). Each target vector \(v\) has \(\langle\psi,v\rangle\) real. The Hermitian reflection
\[
        R_v=I-\frac{2|\psi-v\rangle\langle\psi-v|}{\|\psi-v\|^2}
\]
maps \(\psi\) to \(v\) if \(v\ne\psi\), and one takes \(I\) otherwise. Use this for every first and second setting. The same construction in a real space of dimension \(1+t\) proves the real claim.
\end{proof}

\paragraph{Example.}
Take $k=n=2$, $w_1=w_2=1$ and all four labels. Then $M_+=12$, $M_-=6$ and $z_*=1/36$. The Gram constraints give $G=I_2$, so the exact score $19/48$ requires dimension two over $\C$ and three over $\R$. In the degenerate example $k=1$, $n=2$, $w_1=4$, one has
$M_+=M_-=8$, $N=2$ and $t=1$. The maximum is $1/2$ in dimension
two over either field.

\clearpage
\paragraph{A boundary case in the spatial catalogue.}
For $k=2$ and $w_1=w_2=1$, let $L_n$ denote the coefficient
array of $4J_{\rm time}$ in the abstract sign coordinates,
including its constant. Order the labels as $++,+-,-+,--$.
For $1\le n\le3$ one has $M_+=4(n+1)$ and $M_-=2(n+1)$,
by summing the four absolute values. Thus
\[
 L_n=\begin{pmatrix}
 -3(n+1)&1&1&1&1\\
 -(n+1)&n&n&n&n\\
 0&1&1&-1&-1\\
 0&1&-1&1&-1
 \end{pmatrix},\qquad L_2=\tfrac12(L_1+L_3).
\]
The array $L_1$ represents four times the score of the
catalogued inequality $Y_5$ \cite{CG,repo1}. To see this, drop
the unused Alice setting, substitute $(1+s)/2$ for each designated
event of sign $s$, reverse the second Bob sign and use column order
$1,3,4,2$. In contrast, $L_2$ has a joint coefficient of magnitude
two while all its nonzero Bob marginal coefficients have magnitude
one. It is a nontrivial average of two nonproportional valid
inequalities and does not define a facet. This comparison is only
of coefficients. Theorem~\ref{thm:temporal} assumes $n>1$ and uses
the sequential measurement rule specified above.

\begingroup\small
\phantomsection
\end{document}